\pdfoutput=1
\documentclass[11pt]{article}
\usepackage{graphicx}
\usepackage[utf8]{inputenc}
\usepackage{xcolor}
\usepackage{amsmath}
\usepackage{amsfonts}
\usepackage{amssymb}
\usepackage{mathtools}
\usepackage{amsthm}
\usepackage[authoryear,round]{natbib}
\usepackage[colorlinks=true, linkcolor=blue, citecolor=blue, hypertexnames=false]{hyperref}
\usepackage[margin=1in]{geometry}
\usepackage{setspace}
\usepackage{booktabs}
\usepackage{array}
\usepackage{placeins}
\usepackage{enumitem}
\usepackage{algorithm}
\usepackage{algpseudocode}
\newtheorem{theorem}{Theorem}
\newtheorem{proposition}{Proposition}
\newtheorem{lemma}{Lemma}
\newtheorem{corollary}{Corollary}
\newtheorem{remark}{Remark}
\newtheorem{definition}{Definition}
\newtheorem{assumption}{Assumption}

\newcommand{\tP}{\widetilde{\mathbb{P}}}
\newcommand{\tE}{\widetilde{\mathbb{E}}}
\newcommand{\tZ}{\widetilde{\mathcal{Z}}}
\newcommand{\tZZ}{\widetilde{\mathbf{Z}}}
\newcommand{\hpi}{\hat{\pi}}

\title{Periodic Performance Evaluation, Rebalancing Costs, and Fund Risk Taking}
\author{Shijie Bao\thanks{Department of Systems Engineering and Engineering Management, The Chinese University of Hong Kong (\href{mailto:sjbao@se.cuhk.edu.hk}{\texttt{sjbao@se.cuhk.edu.hk}})} \and Xiaofei Shi\thanks{Department of Statistical Sciences, University of Toronto (\href{mailto:xf.shi@utoronto.ca}{\texttt{xf.shi@utoronto.ca}}). X.\ Shi acknowledges financial support from NSERC Discovery Grant No.~RGPIN-2024-04569 and No.~DGECR-2024-004.} \and Chen Yang\thanks{Department of Systems Engineering and Engineering Management, The Chinese University of Hong Kong (\href{mailto:cyang@se.cuhk.edu.hk}{\texttt{cyang@se.cuhk.edu.hk}}). C.\ Yang acknowledges the support from the Hong Kong Research Grants Council General Research Fund 14207723 and CUHK Direct Grant for Research 4055315.}}
\date{This version: \today}

\begin{document}

\onehalfspacing

\maketitle
\begin{abstract}
    Periodic benchmark-based evaluation can induce fund managers to shift risk, while costly portfolio adjustment links investment decisions across evaluation periods. We study an infinite-horizon portfolio choice problem with nonconcave periodic rewards, portfolio bounds, superlinear rebalancing costs, performance-induced liquidation, and voluntary exit. Because the end-of-period portfolio weight is inherited across evaluation dates, the continuation value is an endogenous function of the carried-over weight rather than a scalar. We prove existence and uniqueness via a constrained viscosity characterization that accommodates degenerate liquidation boundaries without requiring boundary continuity. Near an evaluation date, managers either pre-position toward their preferred next-period starting weights or, under the baseline exit contract when the expected exit penalty grows over time, resign early, so managers with identical performance can make opposite decisions solely from their inherited weights. Numerically, rebalancing costs curb risk shifting when the fund underperforms, whereas portfolio inheritance pulls target exposure toward the next-period starting weight when the fund is ahead, reversing the effect of a higher performance hurdle even after moderate gains. Finally, more generous resignation contracts raise managerial value yet reshape the exit region nonmonotonically, shrinking distressed exit near liquidation while opening a gain-lock-in region above the benchmark.
\end{abstract}
\noindent\textbf{Keywords:} periodic evaluation; nonconcave utility; price impact; constrained viscosity solutions; voluntary exit.

\noindent\textbf{AMS/MSC subject classifications:} 91G10, 93E20, 49L25, 60G40, 65M06.

\noindent\textbf{Running title:} Portfolio Inheritance and Fund Risk Taking

\section{Introduction}
In fund management practice, managers are faced with several intertwining factors. First, for many funds, managers receive payments based on the performance of the fund (for example, evaluated on a yearly basis against a benchmark such as a market index). Furthermore, the dependence of the manager's utility on fund performance can be nonconcave, either because of an S-shaped utility function capturing heterogeneous attitudes toward gains and losses relative to the benchmark, or because of an asymmetric payment scheme such as a lump-sum boost when the fund outperforms the benchmark. The literature \citep[e.g.,][]{hodder2007incentive,panageas2009high,guasoni2016incentives,he2018profit} has well documented that such nonconcave incentive schemes can create local risk-shifting behavior, prompting managers to take excess risk to beat the benchmark, especially when the fund is underperforming.

The addition of trading frictions into the single-period nonconcave utility maximization problem, such as illiquidity, portfolio bounds, and proportional transaction costs, can curb risk shifting in some settings while sustaining or even intensifying it in others. In delegated mutual fund settings, \cite{dai2019illiquidity} show that stock illiquidity, modeled through randomly arriving trading opportunities, curbs the size of year-end risk-shifting bets by mid-year underperforming managers. By contrast, other frictions can sustain or even intensify risky positions. \cite{dai2022nonconcave} show that, in the presence of two-sided portfolio bounds, a manager may choose binding positions that maximize portfolio variance, or even short assets with a positive risk premium. With the softer friction of proportional transaction costs instead of hard portfolio bounds, \cite{qian2026nonconcave} find that an investor may still establish or maintain high leverage when the cost of trading outweighs the benefit of reducing risk exposure.

However, at least two further mechanisms can temper or fundamentally reshape this single-period risk-shifting incentive. The first is repeated evaluation over a long horizon. Beyond current-period performance, the manager must account for employment risk: if the fund severely underperforms in the current period, the manager may be fired outright and forfeit all future payments, creating a survival concern that can either deter or distort risk taking when performance is sufficiently poor. In a periodic-evaluation framework without trading constraints, \cite{tse2023portfolio} show that firing risk discourages risk taking in severely adverse market environments. More recently, \cite{qin2025periodic} extend this periodic framework to stochastic benchmarks, forced liquidation, and general position limits. They show that future compensation curbs risk taking near liquidation when the benchmark is hedgeable, whereas unhedgeable benchmark risk (or a valuable outside option) weakens this discipline and can renew risk taking close to liquidation; position limits restrict aggressive exposure yet can also impede defensive hedging.

In this paper, we introduce a second mechanism: the rebalancing cost of the fund. For a large fund, adjusting the portfolio at a fast rate incurs nonnegligible execution cost that drags down fund value, for instance due to temporary price impact \citep{guasoni2017dynamic,moreau2017trading,caye2020trading,guasoni2020nonlinear}. Intuitively, if the manager adjusts exposure aggressively today, then even upon surviving the current evaluation period the manager carries that position into the next period, where unwinding or rebuilding it is costly. Consequently, adding rebalancing costs to this periodic setting slows within-period risk shifting while introducing forward-looking positioning effects across evaluation dates that can either lower or raise target risk exposure, depending on the preferred next-period starting position. Table~\ref{tab:literature} summarizes how our modeling setup compares with closely related studies in the literature.

Our main contributions are summarized as follows. From a financial perspective, we identify three effects. First, rebalancing costs link consecutive periods through \emph{portfolio inheritance}, that is, the carry-over of the fund's end-of-period portfolio weight into the next evaluation period. As a result, as an evaluation date approaches, value-maximizing weights converge to the set $\Pi^*$ of preferred next-period starting weights (maximizing next-period continuation value), whether the fund is behind or ahead of the benchmark, provided continuation strictly dominates resignation (Proposition~\ref{prop:preeval}).

Second, whereas higher rebalancing costs consistently slow underperformance-induced risk shifting through direct execution drag, their effect on target risk exposure when the fund is ahead has no fixed sign and is governed by that endogenous next-period target. Numerically, a higher cost rate pulls target exposure more strongly toward $\Pi^*$: it lowers large-wealth target exposure when a modest hurdle $\kappa$ keeps $\Pi^*$ moderate, yet \emph{raises} target exposure when a high hurdle pushes $\Pi^*$ above the frictionless target (as well as following moderate late-period gains). A free-reset counterfactual (Corollary~\ref{cor:free_reset} and Section~\ref{sec:num_counterfactual}) separates portfolio inheritance from continuation-level and within-period friction effects, showing that inheritance reverses the sign of the hurdle effect on target exposure across both large-wealth states and moderate ($10\%$--$25\%$) late-period gains. These first two effects reflect the principle of aiming in front of the target \citep{garleanu2013dynamic,dai2023leveraged}. Because rapid adjustment toward a new position is costly, the manager must strike a balance between risk shifting in the current period and the position carried into the next period.

Third, we analyze voluntary exit under both harsh and partial-payout resignation contracts (Proposition~\ref{prop:voluntary_exit} and Section~\ref{sec:num_exit}). Under the baseline liquidation-level contract, early resignation is unnecessary unless the expected exit penalty grows over time, in which case pre-evaluation behavior partitions into three regimes including weight-dependent resignation (Remark~\ref{rem:regime_dichotomy}). More generous partial-payout contracts raise managerial value yet reshape the exit region nonmonotonically, shrinking distressed exit near liquidation while opening a gain-lock-in region above the benchmark.

From a mathematical perspective, inheriting the portfolio weight across resets fundamentally changes the periodic control problem relative to the frictionless benchmark of \cite{qin2025periodic}. Whereas the frictionless problem reduces the infinite-horizon problem to a one-dimensional Hamilton--Jacobi--Bellman (HJB) equation coupled with a scalar continuation fixed point, costly rebalancing elevates the portfolio weight $\pi\in[0,1]$ to a constrained endogenous state variable, coupling a two-dimensional degenerate HJB variational inequality to a \emph{function-valued} fixed point $h^*\in C([0,1])$. Function-valued fixed points also arise with periodic discrete payouts \citep{keppo2021discrete} or exogenous stochastic factors \citep{wang2024optimal}, but here the inherited state is endogenous, constrained to $[0,1]$, and controlled at bounded speed. This introduces two main technical challenges: establishing continuity of the one-period value function so that the contraction operator preserves $C([0,1])$ even when relative-wealth volatility can vanish, and handling degenerate liquidation points on $\{w=b\}$, where bounded trading either cannot sustain an interior hedge or allows boundary continuity to fail. We overcome these challenges by classifying degenerate liquidation boundaries locally and proving a global constrained viscosity comparison principle \citep{soner1986optimal,bouchard2012weak} that requires no prescribed boundary limit at $\{w=b\}$, and we compute the solution via Howard policy iteration.

\begin{table}[htbp!]
    \centering
    \caption{Modeling Comparison with the Literature}\label{tab:literature}
    \vspace{0.25em}
    \scriptsize\setlength{\tabcolsep}{2.6pt}
    \begin{tabular}{@{}ccccccc@{}}
        \toprule
         & Period & \shortstack{Portfolio\\Bounds} & Benchmark & \shortstack{Liquidation\\Risk} & \shortstack{Trading\\Cost} & \shortstack{Voluntary\\Exit} \\ \midrule
         \cite{browne1999reaching} & Single-Period & None & Stochastic & Bankruptcy & None & No \\
         \cite{bian2019utility} & Single-Period & One-Sided & Deterministic & Bankruptcy & None & No \\
         \cite{dai2022nonconcave} & Single-Period & Two-Sided & Deterministic & Extreme Underperformance & None & No \\
         \cite{qian2026nonconcave} & Single-Period & None & Deterministic & Extreme Underperformance & Proportional Cost & No \\
         \cite{tse2023portfolio} & Periodic & None & Deterministic & Bankruptcy & None & No \\
         \cite{qin2025periodic} & Periodic & Two-Sided & Stochastic & Extreme Underperformance & None & No \\
         \midrule
         This Paper & Periodic & Two-Sided & Stochastic & Extreme Underperformance & Superlinear Cost & Yes \\
         \bottomrule
    \end{tabular}
    \par\vspace{0.3em}
    \begin{minipage}{\linewidth}
        \footnotesize\singlespacing
        \emph{Note:} Under ``Liquidation Risk,'' ``Bankruptcy'' denotes termination only at zero wealth, whereas ``Extreme Underperformance'' allows forced liquidation at a strictly positive wealth or relative-wealth threshold.
    \end{minipage}
\end{table}

\section{The Model}
\subsection{Market, Portfolio Constraints, and Rebalancing Costs}
Consider a financial market defined on a filtered probability space $(\Omega,\mathcal{F},\mathbb{F},\mathbb{P})$, where $\mathbb{F}=\{\mathcal{F}_t\}_{t\ge 0}$ is the augmented natural filtration generated by two driving Brownian motions $\mathcal{Z}$ and $\mathcal{Z}^B$, in which a risk-free asset and a risky asset (stock hereafter) are traded. The risk-free asset earns a constant return rate $r>0$, and the risky asset has a price that follows a geometric Brownian motion
\begin{align*}
dS_{t}= \mu S_{t}\,dt + \sigma S_{t}\,d\mathcal{Z}_{t}, \qquad t > 0,
\end{align*}
where the expected return is $\mu\in\mathbb{R}$ and the volatility is $\sigma>0$. The fund's performance is measured against a benchmark (reference) process $B$, whose dynamics between evaluation dates are
\begin{align}\label{eqn:B}
dB_t = \mu_B B_t\,dt + \sigma_B B_t\,d\mathcal{Z}^B_t,
\end{align}
where $\mu_B\in\mathbb{R}$, $\sigma_B\ge 0$, and $d[\mathcal{Z}^B_t,\mathcal{Z}_t]=\rho\,dt$ with correlation $\rho\in[-1,1]$.

The fund is subject to periodic performance evaluation over an infinite horizon $[0,\infty)=\bigcup_{i=1}^\infty [T_{i-1},T_i)$, where $T_i=iT$ for a fixed period length $T>0$. During each evaluation period $t\in(T_{i-1},T_i)$, the fund holds $\theta_t$ shares of the stock, so the portfolio weight (the fraction of the fund value $W_t$ invested in the stock) is given by $\pi_t=\theta_t S_t/W_t$. We assume that the fund faces a two-sided position limit, $\pi_t\in[0,1]$ at all times $t$, corresponding to the standard no-shorting and no-leveraging constraint in practice.\footnote{In practice, mutual fund charters widely prohibit short selling and borrowing on margin \citep{almazan2004why}. See also \cite{dai2011illiquidity} for an analysis of how position limits and illiquidity interact in optimal mutual fund trading under standard concave preferences.} Rebalancing occurs continuously at a share-trading rate $\dot{\theta}_t$, so the fund's portfolio turnover rate is $\varphi_t=\dot{\theta}_t S_t/W_t$.

Rebalancing is costly: as in \cite{guasoni2020nonlinear}, we assume that rebalancing at turnover rate $\varphi_t$ incurs an instantaneous cost at the rate
\begin{align}\label{eqn:cost}
    \lambda|\varphi_t|^{1+\alpha}W_t,
\end{align}
where $\lambda>0$ and $\alpha>0$ (strictly superlinear rebalancing cost). In what follows, we therefore use $\varphi_t$ directly to describe the fund's rebalancing strategy. Under $\varphi_t$, the fund value evolves as
\begin{align}\label{eqn:dW}
    dW_t = \left[ r + (\mu - r)\pi_t - \lambda |\varphi_t|^{1+\alpha} \right] W_t\,dt + \sigma \pi_t W_t\,d\mathcal{Z}_t,
\end{align}
and the portfolio weight evolves as
\begin{align}\label{eqn:dpi}
    d\pi_t = \left[ \pi_t(1-\pi_t)(\mu - r - \sigma^2 \pi_t) + \varphi_t + \lambda \pi_t |\varphi_t|^{1+\alpha} \right] dt + \sigma \pi_t (1-\pi_t)\,d\mathcal{Z}_t.
\end{align}
Economically, \eqref{eqn:dW} subtracts the rebalancing-cost drag $\lambda|\varphi_t|^{1+\alpha}W_t\,dt$ from the standard wealth dynamics, while \eqref{eqn:dpi} shows that the portfolio weight evolves as a state variable driven by passive market movements (the terms proportional to $\pi_t(1-\pi_t)$, which vanish at $\pi_t\in\{0,1\}$), active rebalancing $\varphi_t$, and the positive cost-feedback term $\lambda\pi_t|\varphi_t|^{1+\alpha}$. The last term arises because rebalancing costs are paid out of the risk-free asset, reducing total wealth $W_t$ without reducing the risky holding and thus mechanically pushing $\pi_t$ upward whenever $\pi_t>0$.\footnote{The derivation of \eqref{eqn:dW}--\eqref{eqn:dpi} is given in Appendix~\ref{sec:state_hjb_deriv}.}

\begin{remark}[Temporary price impact interpretation]\label{rem:price_impact}
Following \cite{guasoni2020nonlinear}, \eqref{eqn:cost} arises from trading at the impacted execution price $\widetilde{S}_t = S_t\big(1+\lambda\operatorname{sgn}(\varphi_t)|\varphi_t|^\alpha\big)$, whose deviation from the quoted price $S_t$ generates the instantaneous dollar cost $(\widetilde{S}_t-S_t)\dot{\theta}_t\,dt = \lambda|\varphi_t|^{1+\alpha}W_t\,dt$. Empirically, temporary price impact scales as a power of trade size relative to daily market volume (nesting linear impact for $\alpha=1$ and the square-root law for $\alpha=1/2$); for a large fund whose wealth $W_t$ cointegrates with market capitalization and hence with daily volume, scaling by $W_t$ expresses this impact directly in terms of portfolio turnover $\varphi_t$. Analytically, this wealth scaling keeps the dynamics \eqref{eqn:dW}--\eqref{eqn:dpi} scale-invariant in fund wealth, which enables the dimension reduction from $(W_t,B_t,\pi_t)$ to $(W_t/B_t,\pi_t)$ in Section~\ref{sec:solution}.
\end{remark}

In addition, we assume that the trading speed lies in a bounded domain, $|\varphi_t|\le M<\infty$ for some constant $M>0$. A strategy $\{\varphi_t\}$ is \emph{admissible} if it is progressively measurable, satisfies $|\varphi_t|\le M$, and produces a portfolio weight satisfying $\pi_t\in[0,1]$ for all $t$ almost surely. Because the passive drift and diffusion in \eqref{eqn:dpi} vanish at $\pi_t\in\{0,1\}$, requiring inward drift to keep $\pi_t\in[0,1]$ yields $\varphi_t\ge 0$ at $\pi_t=0$ and $\varphi_t+\lambda|\varphi_t|^{1+\alpha}\le 0$ at $\pi_t=1$ (selling faster than $\lambda^{-1/\alpha}$ allows the cost-feedback term to outweigh the sale). Accordingly, we define the pointwise inward-drift control sets $\mathcal{A}(0)=[0,M]$, $\mathcal{A}(1)=[-\min\{M,\lambda^{-1/\alpha}\},0]$, and $\mathcal{A}(\pi)=[-M,M]$ for $\pi\in(0,1)$.\footnote{Note that $\lambda M^\alpha \le 1$ (equivalently $M \le \lambda^{-1/\alpha}$, so that $\mathcal{A}(1)=[-M,0]$) is also the exact condition for the implied execution price $\widetilde{S}_t$ in Remark~\ref{rem:price_impact} to remain nonnegative for all $|\varphi_t|\le M$. The analysis in Section~\ref{sec:solution} does not require this restriction, though all calibrations in Section~\ref{sec:numerics} satisfy it.}

\begin{remark}[Role of the trading-speed bound]
We impose the boundedness assumption on the trading speed to exclude instantaneous cash disposal, whereby an arbitrarily fast trade dissipates wealth through execution costs while leaving risky holdings virtually unchanged. Indeed, over a short interval $[t,t+\varepsilon]$, a finite amount of wealth can be dissipated through $\int_t^{t+\varepsilon}\lambda|\varphi_s|^{1+\alpha}\,ds$, yet H\"older's inequality gives
\begin{align*}
    \int_{t}^{t+\varepsilon}|\varphi_s|\,ds \le \varepsilon^{\alpha/(1+\alpha)}\left(\int_{t}^{t+\varepsilon} |\varphi_s|^{1+\alpha}\,ds\right)^{1/(1+\alpha)} \to 0 \qquad \text{as }\varepsilon\to 0.
\end{align*}
Without a speed bound, a manager could therefore use a rapid burst of trading, for example right before an evaluation date, to raise the risky weight almost instantaneously from $(W,\pi)$ to $(W',W\pi/W')$ ($W\pi\le W'<W$) by deliberately burning cash (see also Remark~\ref{rem:cash_counterexample}). Imposing $|\varphi_t|\le M$ rules out such artificial cash-burning strategies.
\end{remark}

\subsection{Periodic Performance Evaluation and Benchmark Reset}
At each evaluation date $T_i$, the fund's performance is assessed using the pre-reset fund value $W_{T_i-}$ and benchmark level $B_{T_i-}$. Specifically, the manager receives a utility burst $U(W_{T_i-},B_{T_i-})$, where, to capture both loss aversion and risk seeking, we specify
\begin{align*}
    U(W,B) = B^\beta u(W/B),
\end{align*}
with the S-shaped utility function
\begin{align*}
    u(w)=\begin{cases}
        (w-1)^{\alpha_+}, & w\ge 1,\\
        -\iota (1-w)^{\alpha_-}, & w<1,
    \end{cases}
    \qquad \alpha_\pm\in(0,1],\ \iota>0,\ 0<\beta\le\alpha_+.
\end{align*}
Here $\alpha_+,\alpha_-\in(0,1]$ govern diminishing sensitivity, capturing concavity (risk aversion) over gains above the benchmark ($w\ge 1$) and convexity (risk seeking) over losses below it ($w<1$), while $\iota>0$ (typically $\iota>1$) measures loss aversion by scaling the disutility of underperformance relative to gains. The prefactor $B^\beta$ scales the utility burst with fund size and preserves homogeneity across periods, and the restriction $0<\beta\le\alpha_+$ ensures that $U(W,B)$ is strictly decreasing in the benchmark $B$ for every $W>0$.

Immediately after the evaluation, the benchmark is reset for the next period to the hurdle-adjusted fund value, while both the fund value and the portfolio weight carry over unchanged:
\begin{align}\label{eqn:connection}
    B_{T_i}=\kappa W_{T_i-},\qquad W_{T_i}=W_{T_i-},\qquad \pi_{T_i}=\pi_{T_i-}.
\end{align}
Here $\kappa>0$ (typically $\kappa\ge 1$) represents the hurdle rate of the fund. At the start of the next evaluation period, the relative wealth resets to $W_{T_i}/B_{T_i}=1/\kappa$, so a larger $\kappa$ places the fund at a lower initial level relative to its new benchmark.

\begin{remark}[Return-ratio interpretation]
After a reset ($B_{T_{i-1}}=\kappa W_{T_{i-1}}$), this formulation directly captures a utility burst written in terms of the fund's return over the current evaluation period:
\begin{align*}
    u\!\left(\frac{W_{T_i-}}{B_{T_i-}}\right) = u\!\left(\frac{W_{T_i-}}{W_{T_{i-1}}} \,\middle/\, \left(\frac{\kappa B_{T_i-}}{B_{T_{i-1}}}\right)\right),
\end{align*}
so the total period return of the fund is compared against $\kappa$ times the total return of the benchmark. In particular, under a piecewise-constant benchmark ($\mu_B=\sigma_B=0$), performance is evaluated simply by comparing the fund's total return against the hurdle $\kappa$.
\end{remark}

\subsection{Forced Liquidation, Voluntary Exit, and the Optimization Problem}\label{sec:model_exit}
The fund manager also faces career risk. Starting at time $t\in[0,T)$ with $W_t\ge bB_t$, forced liquidation (fund takeover) occurs whenever relative wealth falls to or below an exogenously given threshold $0<b<\min\{1,1/\kappa\}$, so that every new period starts strictly above $b$. Formally, define the liquidation time $\tau:=\inf\{s\ge t:W_s\le bB_{s-}\}$, with the convention $W_{t-}:=W_t$ and $B_{t-}:=B_t$. Because $W$ is continuous and $B$ jumps only at evaluation dates, this definition checks the pre-reset ratio $W_{T_i-}/B_{T_i-}$ at each evaluation date $T_i$, before the benchmark is reset by \eqref{eqn:connection}; in particular, a fund whose relative wealth hits $b$ exactly at $T_i$ is liquidated. The manager receives a final utility burst $U(W_{\tau-},B_{\tau-})=B_{\tau-}^\beta u(b)$ at the next scheduled evaluation date $T_i$ with $i=\min\{k\ge 1:T_k\ge\tau\}$, and receives no further payments thereafter.

\begin{remark}[Manager replacement and payout timing]
In practice, severe underperformance of a large mutual fund typically results in the current manager being fired and replaced, rather than liquidating and closing the fund itself (which would be costly to investors). Moreover, assuming that the terminal utility burst is paid at the next scheduled evaluation date rather than immediately isolates the cost of firing; paying immediately would introduce a confounding time-value advantage from receiving a payout ahead of schedule.
\end{remark}

Finally, the manager may choose a stopping time $\eta\ge t$
for voluntary exit. If $\eta<\tau$, the manager's tenure ends
immediately, and the utility burst
$G(W_{\eta-},B_{\eta-})=B_{\eta-}^\beta g(W_{\eta-}/B_{\eta-})$
is paid at the first scheduled evaluation date $T_i$ on or after
$\eta$, where $i=\min\{k\ge 1:T_k\ge\eta\}$.
Here $g:[b,\infty)\to\mathbb{R}$ is a continuous, nondecreasing exit utility satisfying $g(b)=u(b)$ (formalized in Assumption~\ref{ass:standing}).
Section~\ref{sec:numerics} considers the parametric family
$g_\zeta(w)=u(b+\zeta(w-b))$, where $\zeta\in[0,1]$ is the
fraction of excess performance retained upon resignation.
This specification ranges from the liquidation-level payoff
$g_0(w)\equiv u(b)$ to full payout $g_1(w)=u(w)$.
Forced liquidation takes priority whenever $\tau\le\eta$;
only if $T_i<\min\{\tau,\eta\}$ does the manager receive the
evaluation reward $U(W_{T_i-},B_{T_i-})$ and continue into
the next period, with the benchmark reset according to
\eqref{eqn:connection} and the portfolio weight carried forward.

Subject to the state dynamics \eqref{eqn:B}, \eqref{eqn:dW}, \eqref{eqn:dpi}, and \eqref{eqn:connection}, the manager's optimization problem for $t\in[0,T)$ is
\begin{align*}
    V(W,B,\pi,t)&=\sup_{\eta,\{\varphi_s\}}\mathbb{E}_t\bigg[\sum_{i=1}^\infty e^{-\delta(T_i-t)}U(W_{T_i-},B_{T_i-})\mathbf{1}_{\{T_i<\tau\land\eta\}}\\
    &\quad+e^{-\delta(\lceil\tau\land\eta\rceil-t)}\left(U(W_{\tau-},B_{\tau-})\mathbf{1}_{\{\tau\le\eta\}}+G(W_{\eta-},B_{\eta-})\mathbf{1}_{\{\eta<\tau\}}\right)\bigg],
\end{align*}
where the supremum is taken over all admissible strategies $\{\varphi_s\}_{s\ge t}$ and $\mathbb{F}$-stopping times $\eta$ taking values in $[t,\infty]$, $\delta$ is the manager's subjective discount rate, $\lceil s\rceil:=\min\{T_i:i\ge 1,\ T_i\ge s\}$ denotes the next scheduled evaluation date at or after $s$ (with the terminal contribution on $\{\tau\wedge\eta=\infty\}$ defined to be zero), and $\mathbb{E}_t$ is taken conditionally on $(W_t,B_t,\pi_t)=(W,B,\pi)$. We collect our standing model assumptions below.

\begin{assumption}[Standing Assumptions]\label{ass:standing}
The parameters satisfy $r,\sigma,\lambda,\alpha,M,T>0$, $\mu,\mu_B\in\mathbb{R}$, $\sigma_B\ge 0$, $\rho\in[-1,1]$, $\alpha_\pm\in(0,1]$, $\iota>0$, $0<\beta\le\alpha_+$, $\kappa>0$, and $0<b<\min\{1,1/\kappa\}$. The exit payoff $g:[b,\infty)\to\mathbb{R}$ is continuous, nondecreasing, $g(b)=u(b)$, and $|g(w)|\le C(1+w^{\alpha_+})$ for some $C>0$. Moreover,
\begin{align*}
    \delta > \nu := \max_{\pi\in[0,1]}\left\{\beta[r+(\mu-r)\pi]+\frac{1}{2}\beta(\beta-1)\sigma^2\pi^2\right\}.
\end{align*}
\end{assumption}
Here $\nu$ is the maximum instantaneous expected growth rate of the fund-size factor $W_s^\beta$ achievable over $\pi\in[0,1]$ in the absence of rebalancing costs. Requiring $\delta>\nu$ is therefore an impatience (transversality) condition: the manager discounts future evaluation periods faster than expected scale-adjusted rewards can grow, ensuring a finite infinite-horizon value and a strict contraction across periods, while $|g(w)|\le C(1+w^{\alpha_+})$ ensures that resignation payoffs grow no faster than the evaluation utility $u(w)$ at large wealth.

\section{Theoretical Analysis}\label{sec:solution}
This section develops the analytical foundation for the periodic control problem. Section~\ref{sec:dpp} reduces the infinite-horizon problem to a one-period HJB variational inequality coupled with a function-valued fixed point; Section~\ref{sec:boundary} classifies degenerate liquidation boundaries and establishes viscosity existence and uniqueness; and Section~\ref{sec:qualitative} derives the pre-evaluation positioning, free-reset, and voluntary-exit properties illustrated numerically in Section~\ref{sec:numerics}.

\subsection{Dynamic Programming Reduction and Variational Inequality}\label{sec:dpp}
Because the market dynamics, the evaluation dates, and the reset rule \eqref{eqn:connection} are invariant under a time shift by $T$, the value function is $T$-periodic in time. Henceforth, $t\in[0,T)$ denotes the time elapsed since the last reset, and $T$ is the next evaluation date. The dynamic programming principle yields the one-period recursion
\begin{align}\label{eqn:DPE}
\begin{split}
V(W, B, \pi, t) &= \sup_{\eta\ge t}\sup_{\{\varphi_s\}_{s \in [t, T]}} \mathbb{E}_t \Big[e^{-\delta(T-t)} \left( U(W_{T-}, B_{T-}) + V(W_{T-}, \kappa W_{T-}, \pi_{T-}, 0) \right) \mathbf{1}_{\{T < \tau\land\eta\}} \\
&\quad + \mathbf{1}_{\{\tau\land\eta \leq T\}} e^{-\delta(T-t)} \left(U(W_{\tau-}, B_{\tau-})\mathbf{1}_{\{\tau \le \eta\}} + G(W_{\eta-}, B_{\eta-})\mathbf{1}_{\{\eta < \tau\}}\right) \Big].
\end{split}
\end{align}
The first term is the evaluation reward plus the value of the next period, which starts from the reset benchmark $\kappa W_{T-}$ and the inherited weight $\pi_{T-}$; the second term is the liquidation or exit payoff.\footnote{Resigning at $\eta=T$ supersedes the evaluation, whereas the restarted value also allows immediate post-reset resignation ($\eta\downarrow T$); both yield the same value because $1/\kappa>b$ (Online Appendix~Lemma~OA.1).}

Set $w=W/B$, $X_s=(w_s,\pi_s)$, $\Delta=T-t$,
and $\xi=\tau\wedge\eta$. By homogeneity,
$V(W,B,\pi,t)=B^\beta v(w,\pi,t)$, where
$v(w,\pi,t)=V(w,1,\pi,t)$.
Since $g(b)=u(b)$, $g$ covers both liquidation
and voluntary exit. To absorb the stochastic
benchmark factor, we introduce the benchmark-adjusted
measure $\widetilde{\mathbb P}$:
\begin{align*}
\frac{d\widetilde{\mathbb P}}{d\mathbb P}
\bigg|_{\mathcal F_s}
&=\exp\left\{
\beta\sigma_B(\mathcal Z_s^B-\mathcal Z_t^B)
-\tfrac12\beta^2\sigma_B^2(s-t)
\right\},\qquad s\in[t,T].
\end{align*}
The effective discount rate is
$\tilde\delta=\delta-\ell$, where
$\ell=\beta\mu_B-\tfrac12\beta(1-\beta)\sigma_B^2$.
Since exit payoffs are fixed at exit but paid at $T$,
the benchmark adjustment applies only until exit
(see Appendix~\ref{sec:state_hjb_deriv}).

For bounded universally measurable $h$ on $[0,1]$, set $F^h(w,\pi)=u(w)+(\kappa w)^\beta h(\pi)$. The one-period value is
\begin{equation}\label{eqn:ScaledDPE}
 v^h(w,\pi,t)=e^{-\delta\Delta}\sup_{\varphi,\eta}\widetilde{\mathbb E}_t
 \big[e^{\ell\Delta}F^h(X_{T-})\mathbf 1_{\{\xi>T\}}
       +e^{\ell(\xi-t)}g(w_{\xi-})\mathbf 1_{\{\xi\le T\}}\big].
\end{equation}
Write $J^h(\varphi,\eta)$ for the discounted objective, $O(w,t)=e^{-\delta\Delta}g(w)$ for the exit value and $\Phi(h)=v^h(1/\kappa,\cdot,0)$ for the reset operator.

\begin{proposition}[Well-Posedness, Contraction, and Dynamic Programming]\label{prop:contraction_dpp}
\leavevmode
\begin{enumerate}[label=(\alph*),nosep]
\item $V(W,B,\pi,t)=B^\beta v(w,\pi,t)$ is finite and $-\iota\le O\le v\le C(1+w^{\alpha_+})$.
\item For any bounded universally measurable functions $h_1,h_2$ on $[0,1]$,
\begin{align*}
|v^{h_1}-v^{h_2}|(w,\pi,t)\le (\kappa w)^\beta e^{-(\delta-\nu)(T-t)}\|h_1-h_2\|_\infty.
\end{align*}
Thus $\Phi$ is a contraction on $C([0,1])$ with modulus $q=e^{-(\delta-\nu)T}<1$.
\item The unique fixed point $h^*\in C([0,1])$ satisfies $v=v^{h^*}$ and $h^*(\pi)=v(1/\kappa,\pi,0)$.
\end{enumerate}
\end{proposition}

Voluntary exit leads to the following HJB
variational inequality
\begin{equation}\label{eq:hjb_2d}
 \min\left\{-v_t+\tilde\delta v-\sup_{\varphi\in\mathcal A(\pi)}\mathcal L^\varphi v,\ v-O\right\}=0,
 \qquad w>b,\quad t<T .
\end{equation}
Under $\widetilde{\mathbb P}$ the no-trade drifts and the variance rate of relative returns are
\begin{align*}
D(\pi)&=r-\mu_B+(1-\beta)\sigma_B^2+\pi[\mu-r-(1-\beta)\rho\sigma\sigma_B],\\
K(\pi)&=\pi(1-\pi)[\mu-r-\sigma^2\pi+\beta\rho\sigma\sigma_B],\\
\sigma_w^2(\pi)&=(\sigma\pi-\rho\sigma_B)^2+\sigma_B^2(1-\rho^2).
\end{align*}
For turnover $\varphi$, the generator is
\begin{align*}
\mathcal{L}^\varphi v&=w D(\pi) v_{w} + K(\pi) v_{\pi} + \frac{1}{2} w^2 \sigma_w^2(\pi) v_{ww}
+ \frac{1}{2} \sigma^2 \pi^2 (1-\pi)^2 v_{\pi\pi} + \pi(1-\pi)w (\sigma^2 \pi - \rho \sigma \sigma_B) v_{w\pi} \\
&\quad + \varphi v_{\pi} - \lambda |\varphi|^{1+\alpha} (w v_{w} - \pi v_{\pi}).
\end{align*}
At smooth continuation points, $m_{\mathrm{c}}=wv_w-\pi v_\pi$ measures the marginal value of cash at fixed risky holdings, scaled by wealth. If $m_{\mathrm{c}}>0$, strict concavity in $\varphi$ gives the optimal speed as the projection onto $\mathcal A(\pi)$ of
\begin{equation}\label{eqn:optimalTurnover}
\hat{\varphi} = \operatorname{sgn}(v_\pi) \left( \frac{|v_\pi|}{\lambda (1+\alpha) (w v_w - \pi v_\pi)} \right)^{\frac{1}{\alpha}}.
\end{equation}
When $wv_w-\pi v_\pi\le 0$, the maximum is attained at an endpoint of $\mathcal{A}(\pi)$.

\begin{remark}[Cash Monotonicity]\label{rem:cash_counterexample}
With $h=0$, adding cash weakly raises value, so $m_{\mathrm{c}}\ge0$ wherever $v^0$ is differentiable (Proposition~\ref{prop:monotone}). With a continuation profile $h\ge0$, however, extra cash dilutes the inherited weight and can reduce value, as shown by an exogenous-$h$ counterexample in Appendix~\ref{sec:direct_proofs}; whether $m_{\mathrm{c}}$ can turn negative at the endogenous fixed point $h^*$ remains open.
\end{remark}

\subsection{Boundary Behavior and Viscosity Characterization}\label{sec:boundary}
At $T$, a surviving manager chooses between continuation and resignation. Liquidation takes priority at $b$, so
\begin{align}\label{eqn:terminal}
v(w,\pi,T-) = \max\left\{u(w) + (\kappa w)^{\beta} v\!\left(\frac{1}{\kappa},\pi,0\right)\mathbf{1}_{\{w>b\}},\; g(w)\right\}.
\end{align}
Write $\Gamma^h=\max\{F^h,g\}$ for $w\ge b$. For continuous $h$, $\Gamma^h$ is continuous up to $w=b$ and gives the terminal limit of $v^h$ as $t\uparrow T$ for every $w>b$. Because forced liquidation pays $u(b)$ at $w=b$, the payoff jumps at the corner $(b,\pi,T)$ by $\Gamma^h(b,\pi)-u(b)=[(\kappa b)^\beta h(\pi)]^+$.

Before $T$, bounded trading speeds preclude an immediate switch to a hedge. If $\sigma_w(\pi_0)>0$, Lemma~OA.4 gives
\begin{align}\label{eqn:BC1}
\lim_{(w,\pi,t)\to(b+,\pi_0,t_0)} v(w,\pi,t)=e^{-\delta(T-t_0)}u(b),\qquad t_0<T.
\end{align}
The same limit holds for $v^h$ with continuous $h$, uniformly in $\pi_0$ under the following condition.
\begin{assumption}[Uniform Relative-Wealth Volatility]\label{ass:UR}
$\sigma_*:=\min_{\pi\in[0,1]}\sigma_w(\pi)>0$.
\end{assumption}

Relative-wealth volatility vanishes only at $\hat\pi=0$ when $\sigma_B=0$, or at $\hat\pi=\sigma_B/\sigma$ when $\rho=1$ and $0<\sigma_B\le\sigma$. At such a hedge, define
\begin{align*}
d_{\hat{\pi}} := r - \mu_B + (\mu - r)\hat{\pi} - \frac{1}{2}\sigma^2 \hat{\pi}(1-\hat{\pi}).
\end{align*}
\begin{proposition}[Classification of Degenerate Liquidation Points]\label{prop:deg_boundary}
Suppose $\sigma_w(\hat\pi)=0$.
\begin{enumerate}[label=(\alph*),nosep]
\item If $d_{\hat\pi}<0$, then for every $t<T$ and $0<\epsilon\le T-t$,
\begin{align*}
\lim_{(w,\pi)\to(b+,\hat{\pi})}\ \sup_{\varphi\ \mathrm{admissible}}\widetilde{\mathbb{P}}_{t,w,\pi}(\tau>t+\epsilon)=0.
\end{align*}
Thus \eqref{eqn:BC1} holds even at $\hat\pi$ for every continuous $h$.
\item If $d_{\hat\pi}\ge0$, holding shares fixed from $(w,\hat\pi)$ gives $w_{t+s}\ge we^{d_{\hat\pi}s}$ for $0\le s\le T-t$ before the reset. This ensures survival for $w>b$, yet $v^h$ need not have a joint limit at $(b,\hat\pi,t)$.
\end{enumerate}
\end{proposition}

For example, whereas a frictionless manager can replicate a traded constant-mix benchmark with $0<\hat\pi<1$ and $\mu_B=r+(\mu-r)\hat\pi$, bounded trading speeds prevent continuous rebalancing back to $\hat\pi$. The resulting volatility drag yields $d_{\hat\pi}=-\tfrac12\sigma^2\hat\pi(1-\hat\pi)<0$, so the boundary limit \eqref{eqn:BC1} still applies (see Remarks~\ref{rem:inward_germs} and~\ref{rem:numBC} for feasible speeds and numerical treatment when $d_{\hat\pi}\ge0$).

Near $(b,\pi,T)$ the manager can forgo a negative continuation premium by resigning. To leading order, the value is $u(b)$ plus the positive part of the premium times the maximal survival probability (Lemma~\ref{lem:corner} and Corollary~\ref{cor:corner}).

Let $Q=(b,\infty)\times[0,1]\times[0,T)$. Removing the portfolio endpoints gives $Q^\circ$, and adjoining $w=b$ to $Q$ gives $\overline Q$. For smooth $\phi$ set $H\phi=\sup_{|\varphi|\le M}\mathcal L^\varphi\phi$.

\begin{definition}[Constrained Viscosity Solutions]\label{def:visc_class}
An upper semicontinuous (u.s.c.) function $\mathcal U$ on $Q$ or $\overline Q$ is a subsolution if every $C^{2,1}$ test function $\phi$ touching it from above relative to that domain satisfies, at contact,
\begin{equation}\label{eqn:BC2}
 \min\{-\phi_t+\tilde\delta\mathcal U-H\phi,\ \mathcal U-O\}\le0 .
\end{equation}
A lower semicontinuous (l.s.c.) function on $Q$ is a supersolution on $Q^\circ$ if the reverse inequality holds for test functions from below there, with one-sided test functions at $t=0$. A continuous subsolution on $Q$ that is a supersolution on $Q^\circ$ is a \emph{constrained viscosity solution}.
\end{definition}

\begin{theorem}[Viscosity Characterization and Uniqueness]\label{thm:main}
The value $v=v^{h^*}$ is continuous on $Q$, satisfies $-C\le v\le C(1+w^{\alpha_+})$, and obeys \eqref{eqn:terminal} for $w>b$ and the corner condition \eqref{eqn:corner} (Lemma~\ref{lem:corner}). In both parts, candidates $f$ are constrained viscosity solutions of polynomial growth with their own reset profile $h_f=f(1/\kappa,\cdot,0)$ and joint terminal limit $\Gamma^{h_f}$ for $w>b$.
\begin{enumerate}[label=(\alph*),nosep]
\item Under Assumption~\ref{ass:UR}, $v$ is the unique such solution satisfying \eqref{eqn:BC1} and the corner condition \eqref{eqn:corner} with $h=h_f$.
\item Under Assumption~\ref{ass:standing} alone, $v$ is the unique such solution whose upper envelope from $Q$ is a subsolution on $\overline Q$ and whose joint upper limit at $(b,\pi,T)$ is at most $\Gamma^{h_f}(b,\pi)$. Uniqueness extends to the lower semicontinuous class $\mathcal G$ of Definition~\ref{def:gen_class}.
\end{enumerate}
\end{theorem}

At $\pi=0,1$, the state constraint requires only the subsolution test over the full range $[-M,M]$. Theorem~\ref{thm:comp} establishes comparison without requiring a prescribed boundary limit at $w=b$; as is standard in this viscosity framework, Theorem~\ref{thm:main} characterizes the value function uniquely without proving existence of an optimal Markov feedback control.

\subsection{Economic Properties: Positioning, Free Reset, and Voluntary Exit}\label{sec:qualitative}
\paragraph{On the target weight before an evaluation date.}
\leavevmode Define the preferred starting weights $\Pi^*=\arg\max_{\pi\in[0,1]}h^*(\pi)$ and the current targets $\Pi(w,t)=\arg\max_{\pi\in[0,1]}v(w,\pi,t)$. Both sets are nonempty by continuity.

\begin{proposition}[Target Weight before an Evaluation Date]\label{prop:preeval}
If $u(w)+(\kappa w)^\beta\max_{\pi}h^*(\pi)>g(w)$ throughout a compact set $\mathcal K\subset(b,\infty)$, then
\[
 \lim_{t\uparrow T}\ \sup_{w\in\mathcal K}\ \sup_{\pi\in\Pi(w,t)}
 \operatorname{dist}(\pi,\Pi^*)=0 .
\]
\end{proposition}

For $g\equiv u(b)$ and $\max h^*\ge0$, this holds for every $w>b$. The targets converge even when bounded trading speeds prevent the fund from reaching them by $T$. At a differentiable interior target in the continuation region with $m_{\mathrm{c}}>0$, \eqref{eqn:optimalTurnover} gives zero trading speed, linking Proposition~\ref{prop:preeval} directly to the target curves in Section~\ref{sec:numerics}.

\begin{corollary}[Free-Reset Counterfactual Ordering]\label{cor:free_reset}
Let $\bar h=\max h^*$ and denote the constant function with value $c$ by $\mathbf c$. The map $\Upsilon(c)=\max_\pi\Phi(\mathbf c)(\pi)$ is a $q$-contraction. Its unique fixed point $c_{\mathrm{cf}}$ satisfies
\begin{align*}
c_{\mathrm{cf}}\ge\bar{h}\qquad\text{and}\qquad v^{h^*}\le v^{\mathbf{\bar{h}}}\le v^{\mathbf{c}_{\mathrm{cf}}}\quad\text{on }Q.
\end{align*}
\end{corollary}
A free reset at the next evaluation replaces $h^*$ by $\bar h$, and free resets at every evaluation replace it by $c_{\mathrm{cf}}$. Although free resetting unambiguously raises managerial value, its effect on target risk exposure can go in either direction (Section~\ref{sec:num_counterfactual}).

\paragraph{On voluntary exit.}
Turning to voluntary exit, a higher benchmark drift $\mu_B$ raises the benchmark growth factor $\ell=\beta\mu_B-\tfrac{1}{2}\beta(1-\beta)\sigma_B^2$ and makes the benchmark harder to beat. Under the liquidation-level contract $g\equiv u(b)<0$, a positive $\ell$ causes the expected benchmark-scaled exit penalty to grow over time, creating an incentive to resign before $T$ rather than wait.

\begin{proposition}[Voluntary Exit]\label{prop:voluntary_exit}
In \textup{(a)} and \textup{(b)}, let $g\equiv c=u(b)<0$ and $h\in C([0,1])$.
\begin{enumerate}[label=(\alph*),nosep]
\item If $\ell\le0$, waiting until $T$ and resigning on survival exactly when $F^h(X_{T-})<c$ weakly dominates early resignation. If $\ell<0$, then $v^h>O$ on $Q$.
\item If $\ell>0$, take any compact $\mathcal K\subset\{(w,\pi)\in(b,\infty)\times[0,1]:F^h(w,\pi)<c\}$. For some $\epsilon_{\mathcal K}>0$, throughout $\mathcal K\times(T-\epsilon_{\mathcal K},T)$ we have $v^h=O$, with $J^h(\varphi,\eta)<O$ whenever $\widetilde{\mathbb P}_t(\eta>t)>0$. Hence whenever an optimal pair $(\varphi^*,\eta^*)$ exists for $v^{h^*}$ or the infinite-horizon problem, it satisfies
\begin{align*}
\mathbb{P}\big(\eta^*=T<\tau,\; F^{h^*}(w_{T-},\pi_{T-})<u(b)\big)=0.
\end{align*}
\item For any admissible exit contracts $g_1\le g_2$, we have $h^*_{g_1}\le h^*_{g_2}$ and $v_{g_1}\le v_{g_2}$. Moreover, $h_g^*(\pi)\ge e^{-\delta T}g(1/\kappa)$. For $g=u$ and $\kappa\le1$, this implies $h_u^*\ge0$ and $v_u$ is nondecreasing in $w$.
\end{enumerate}
\end{proposition}

Since $u(b)\le g_\zeta\le u$, part~(c) orders the corresponding values. A more generous contract also raises the obstacle, so exit regions need not be nested (Section~\ref{sec:num_exit}).

\begin{remark}[Pre-Evaluation Regimes]\label{rem:regime_dichotomy}
For $g\equiv u(b)$, let $\Delta_{\min}$ and $\Delta_{\max}$ be the minimum and maximum of the continuation premium $F^{h^*}(w,\pi)-u(b)$ over $\pi\in[0,1]$ at fixed $w$. In \emph{Regime~I} ($\Delta_{\min}>0$), all weights favor continuation and targets approach $\Pi^*$. Suppose $\ell>0$ in the next two regimes. In \emph{Regime~II} ($\Delta_{\min}<0<\Delta_{\max}$), targets still approach $\Pi^*$, whereas managers with a negative premium resign immediately near $T$ and those with a positive premium continue. In \emph{Regime~III} ($\Delta_{\max}<0$), all managers resign immediately near $T$.

In the high-hurdle case of Section~\ref{sec:num_nonmyopic} ($\kappa=1.05$, $\lambda=0.01$, $\ell=0.0072$), a $4\%$ loss gives $(\Delta_{\min},\Delta_{\max})\approx(-0.0421,0.0356)$. Two managers with that same loss can make opposite exit decisions solely because of their inherited weights. At a $10\%$ loss, $\Delta_{\max}\approx-0.1299$ and both resign.
\end{remark}

\section{Numerical Examples}\label{sec:numerics}
In this section, we illustrate the financial implications of the model numerically. Throughout, the default parameters are
\begin{align*}
&\mu=0.09,~\sigma=0.3,~r=0.03,~\mu_B=0.04,~\sigma_B=0.1,~\rho=0.5,~\iota=1.5,\\
&\alpha_+=\alpha_-=0.25,~\beta=0.2,~\delta=0.08,~T=1,~b=0.5,~\kappa=1,~\alpha=1,~M=25.
\end{align*}
The rebalancing cost rate $\lambda$ and, where varied from their defaults, $\mu_B$, $\kappa$, and $\iota$ are reported in each figure caption. Unless stated otherwise, the exit payoff is the baseline liquidation-level contract $g\equiv u(b)$ from Section~\ref{sec:model_exit} (partial-payout contracts $g_\zeta$ are studied in Section~\ref{sec:num_exit}).\footnote{These calibrations satisfy Assumptions~\ref{ass:standing}--\ref{ass:UR} ($\nu=0.0110<\delta$, $q\approx 0.933$, $\sigma_*\approx 0.087$) and $\lambda M^\alpha\le 0.25\le 1$ (so $\mathcal{A}(1)=[-M,0]$ and execution prices stay positive). Numerical validation and speed-cap diagnostics appear in Appendix~\ref{sec:num_validation} and Online Appendix~OA.5.5.}

Each strategy plot displays, at a fixed time $t$, the optimal trading speed $\varphi^*(w,\pi,t)$ as a heat map over $(w,\pi)$ (red for buying, $\varphi^*>0$; blue for selling, $\varphi^*<0$, clipped to $[-10,10]$), computed via the policy-iteration scheme in Appendix~\ref{appendix:numerical}. The solid black curve marks the stable zero-speed locus ($\varphi^*=0$, buying below and selling above); by \eqref{eqn:optimalTurnover}, for $\pi\in(0,1)$ and $m_{\mathrm{c}}>0$, it identifies a local maximum of $v(w,\cdot,t)$ and serves as the manager's \emph{target risky weight} (analogous to the aim portfolio of \cite{garleanu2013dynamic}).\footnote{Throughout, a lower risky weight $\pi$ refers to lower stock exposure (instantaneous fund volatility $\sigma\pi$), which differs from benchmark-relative volatility $\sigma_w(\pi)$: the latter is minimized at $\rho\sigma_B/\sigma\approx 0.167$, so reducing $\pi$ below $0.167$ raises relative volatility.} The red dashed curve shows the frictionless benchmark weight $\pi_{\mathrm{base}}(w,t)$ \citep{qin2025periodic} without rebalancing costs or voluntary exit, and vertical lines mark the gain--loss threshold $w=1$ (and the post-reset level $w=1/\kappa$ when $\kappa\ne 1$).

\subsection{One-Period Setting}\label{sec:num_onep}
\begin{figure}[htbp!]
    \centering
    \begin{minipage}[t]{0.295\textwidth}
        \centering
        \includegraphics[width=\linewidth]{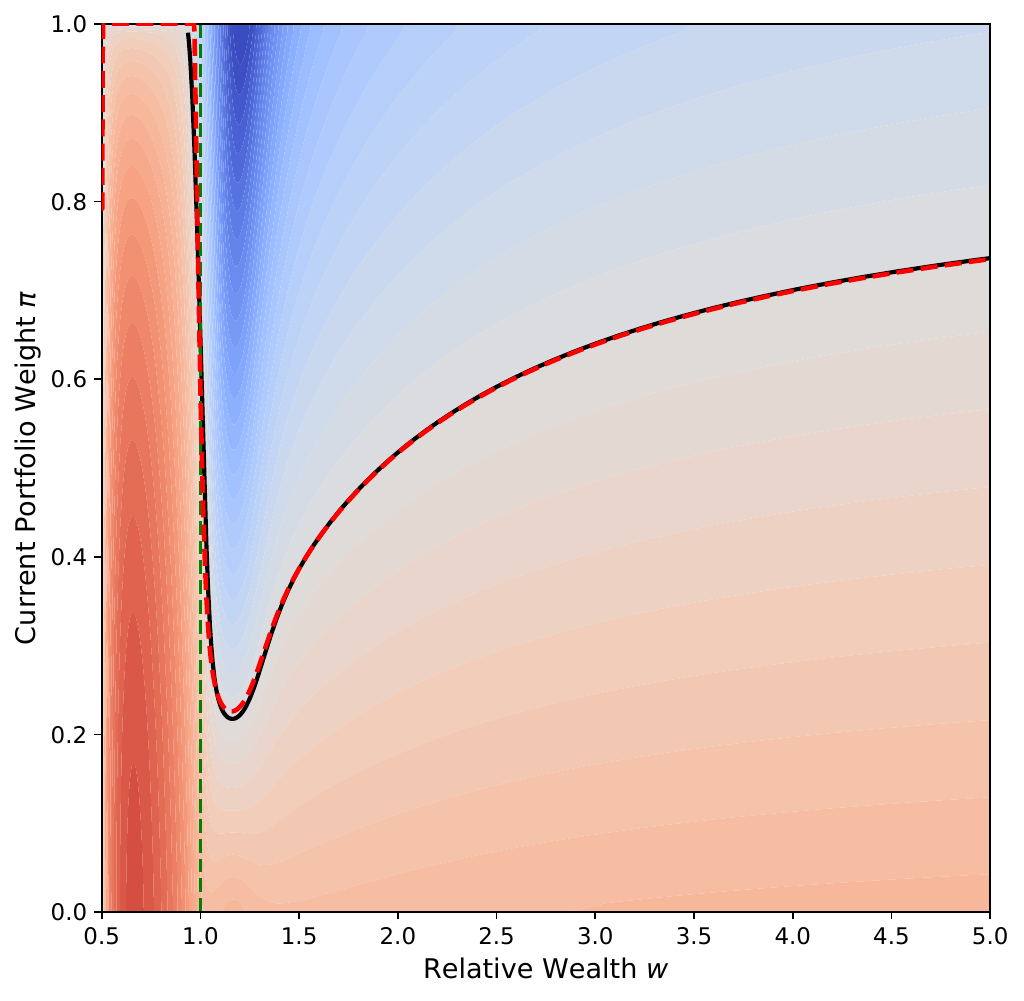}\\[-0.2em]
        {\small (a) $\lambda=0.002$}
    \end{minipage}
    \begin{minipage}[t]{0.358\textwidth}
        \centering
        \includegraphics[width=\linewidth]{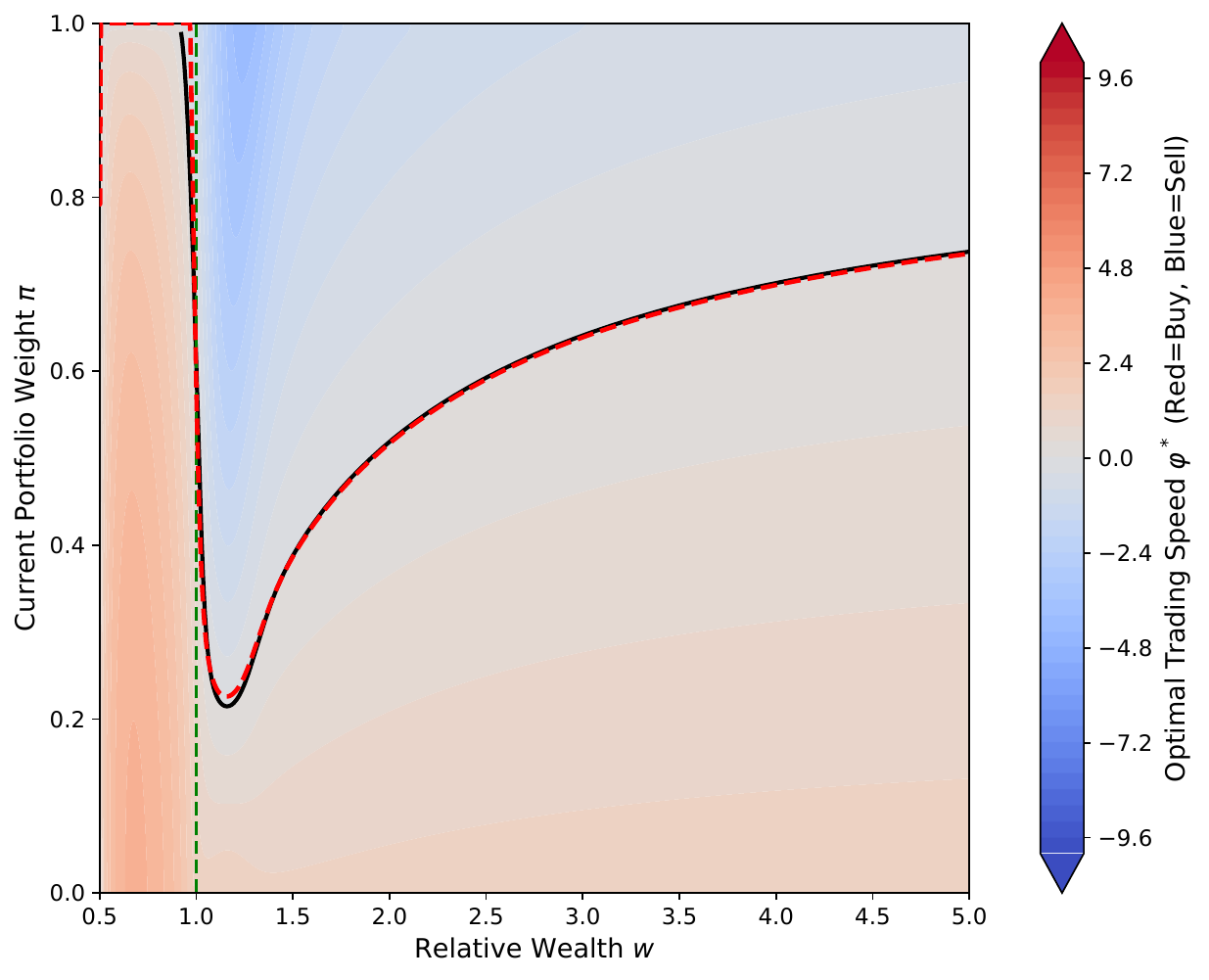}\\[-0.2em]
        {\small (b) $\lambda=0.01$}
    \end{minipage}
    \caption{One-period optimal trading strategies ($h\equiv 0$, $t=0$) for $\lambda\in\{0.002,0.01\}$ under default parameters. Black solid: target risky weight (zero-speed curve); red dashed: frictionless optimal weight $\pi_{\mathrm{base}}$.}\label{fig:one_period_strategies}
\end{figure}

As a baseline, Figure~\ref{fig:one_period_strategies} plots the optimal strategies in the one-period problem ($h\equiv 0$, $t=0$) for $\lambda\in\{0.002,0.01\}$.\footnote{Constant-benchmark plots exhibit the same rebalancing-cost effects and are deferred to Online Appendix~OA.5, where they also illustrate the degenerate boundary $(b,0)$ of Proposition~\ref{prop:deg_boundary}(b) and the $\ell=0$ case of Proposition~\ref{prop:voluntary_exit}(a).} Below the gain--loss threshold $w=1$, the manager targets full risky exposure ($\pi=1$) to gamble back above the benchmark; upon crossing $w=1$, the target risky weight plunges sharply to a minimum near $0.21$ due to local loss aversion, and then rises gradually as relative wealth increases further.

Comparing the two panels with the frictionless benchmark (red dashed) highlights three features of the single-period setting. First, for $w>1$, the black target curve remains almost indistinguishable from the red frictionless optimum even as $\lambda$ increases fivefold from $0.002$ to $0.01$, although the lighter shading shows that higher costs lower absolute turnover speeds. Because there are no future periods, the terminal reward $u(w)$ does not depend on the final portfolio weight $\pi_T$, so there is no forward-looking positioning motive, and a fund well above $w=1$ is unlikely to re-enter the loss region where rapid rebalancing is needed. Second, just below $w=1$, the black curve leaves the upper bound $\pi=1$ slightly earlier (at a lower relative wealth) than the red curve, more noticeably at $\lambda=0.01$: because rebalancing costs prevent an instantaneous drop in exposure once $w$ crosses $1$, the manager begins selling preemptively ahead of $w=1$. Third, near the liquidation boundary $w=b=0.5$, the frictionless weight dips only briefly (to about $0.79$, not to zero), and with rebalancing costs no black de-risking curve appears, with buying speeds only softening slightly near $w=b$. Because the imperfectly correlated stochastic benchmark leaves unhedgeable relative-wealth risk $\sigma_*>0$, cutting stock exposure cannot eliminate liquidation risk; in a single period, where hitting $w=b$ forfeits only the remaining within-period upside, the survival motive near $w=b$ is too weak and localized to justify selling down under rebalancing costs.

\subsection{Multi-Period Setting}\label{sec:num_stoch}
We now turn to the multi-period problem under the default stochastic benchmark and examine how the rebalancing cost rate $\lambda$, the time to evaluation $T-t$, and the hurdle rate $\kappa$ shape the optimal trading strategy, before isolating the role of portfolio inheritance through a free-reset counterfactual.

\subsubsection{Rebalancing Costs Smooth Trades}\label{sec:num_smooth}
\begin{figure}[htbp!]
    \centering
    \includegraphics[width=0.291\textwidth]{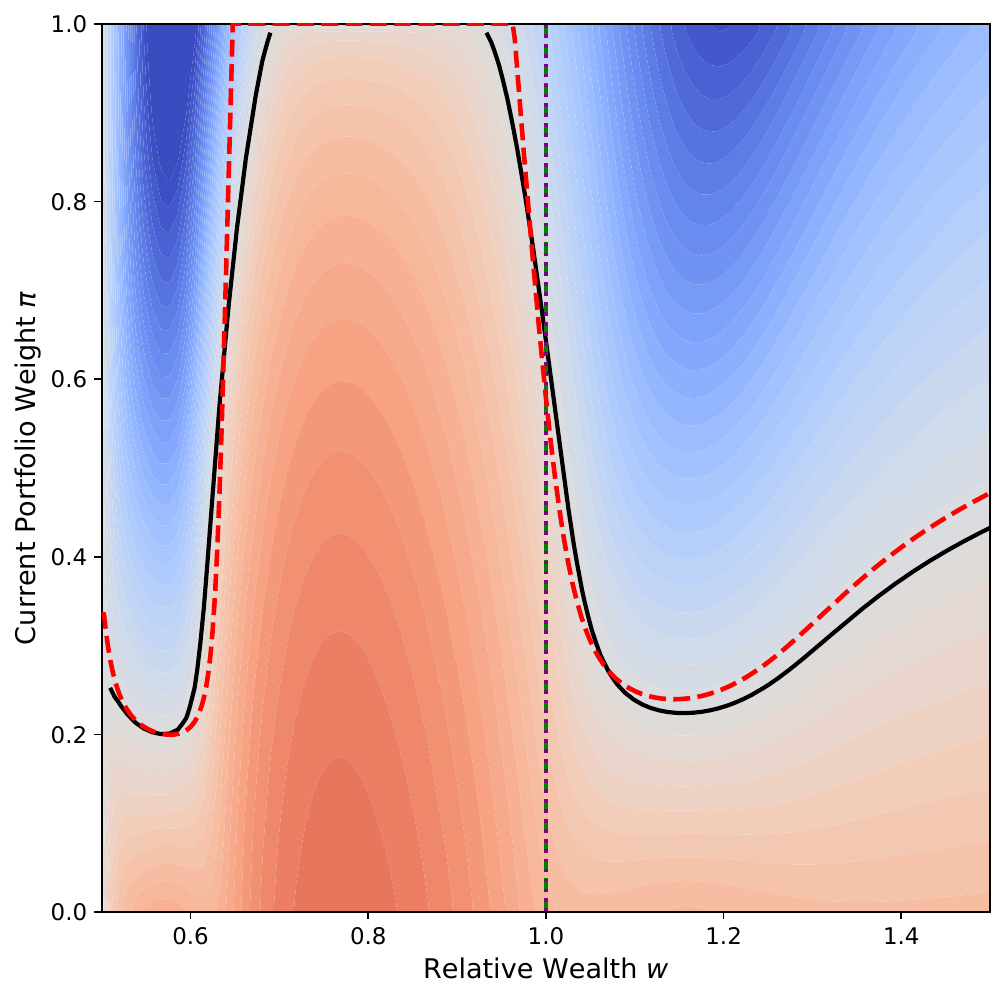}
    \includegraphics[width=0.358\textwidth]{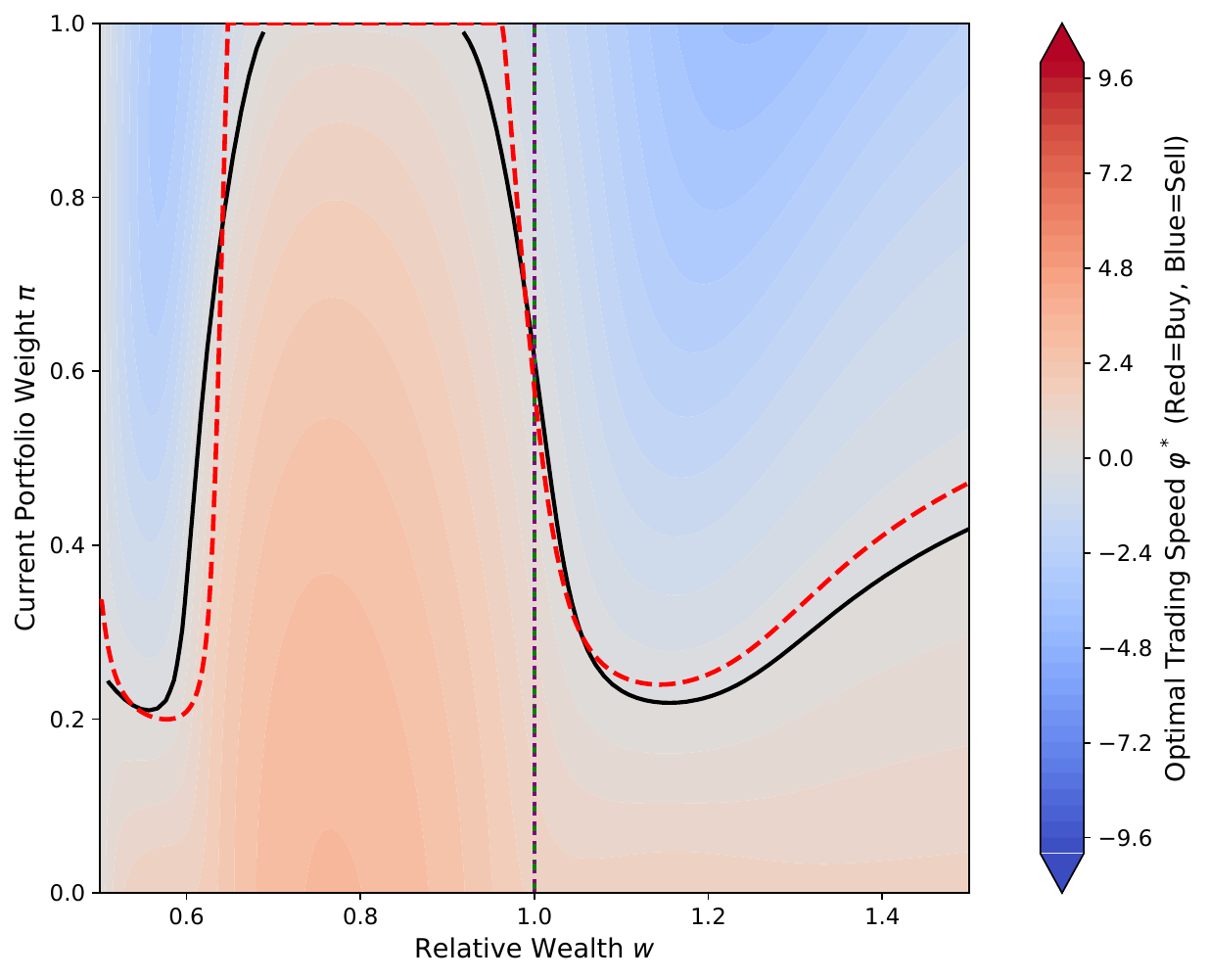}
    \caption{Multi-period optimal trading speed ($t=0$) on $w\in[0.5,1.5]$ for $\lambda=0.002$ (left) and $\lambda=0.01$ (right) under default parameters. Full views ($w\in[0.5,5.0]$) appear in the left panels of Figures~\ref{fig:nonmyopicTt} and~\ref{fig:nonmuopicKappa}.}\label{fig:impactSmoothTrade}
\end{figure}

Figure~\ref{fig:impactSmoothTrade} compares $\lambda=0.002$ and $\lambda=0.01$ on the zoomed region $w\in[0.5,1.5]$. In sharp contrast to the one-period setting of Figure~\ref{fig:one_period_strategies}, a pronounced de-risking region now emerges near the liquidation boundary $w=b=0.5$, pulling the target risky weight down toward $0.20$. Even with the same unhedgeable benchmark risk, forced liquidation in the multi-period problem forfeits the positive future continuation value of surviving into subsequent periods, giving the manager a much stronger incentive to cut risk when liquidation is imminent. Raising $\lambda$ substantially lowers overall absolute trading speeds and widens the preemptive selling region just below $w=1$ (where the target curve leaves $\pi=1$ earlier), while leaving the near-liquidation de-risking curve largely intact. Thus, holding performance incentives and investment opportunities constant, higher rebalancing costs weaken and slow underperformance-induced risk shifting. This is qualitatively consistent with the empirical finding of \cite{andrews2024and} that funds with higher portfolio turnover exhibit more pronounced risk shifting.

\subsubsection{Rebalancing Costs Lead to Non-Myopic Strategies}\label{sec:num_nonmyopic}
Next, we show how rebalancing costs induce forward-looking strategies driven not only by the current state, but also by the upcoming evaluation period, in the spirit of \cite{garleanu2013dynamic}. The mechanism operates through \eqref{eqn:terminal}: because the terminal weight is carried into the next period, its continuation value is $h^*(\pi)=v(1/\kappa,\pi,0)$. By Proposition~\ref{prop:preeval}, value-maximizing weights converge to the next-period target $\Pi^*=\arg\max h^*$ as $t\uparrow T$, both below and above the benchmark, whenever continuation strictly dominates resignation. In the frictionless benchmark, the weight resets costlessly at $T$ and this channel is absent.

\begin{figure}[htbp!]
    \centering
    \includegraphics[width=0.295\textwidth]{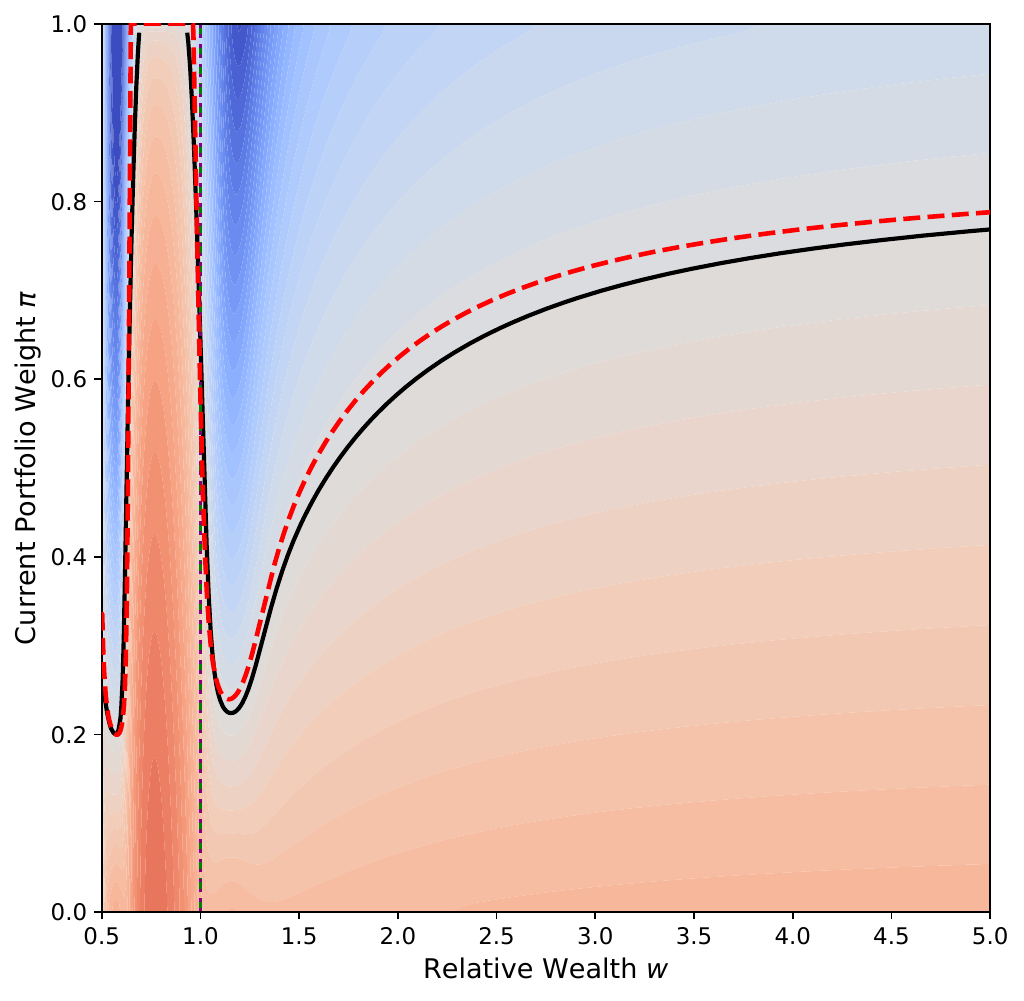}
    \includegraphics[width=0.295\textwidth]{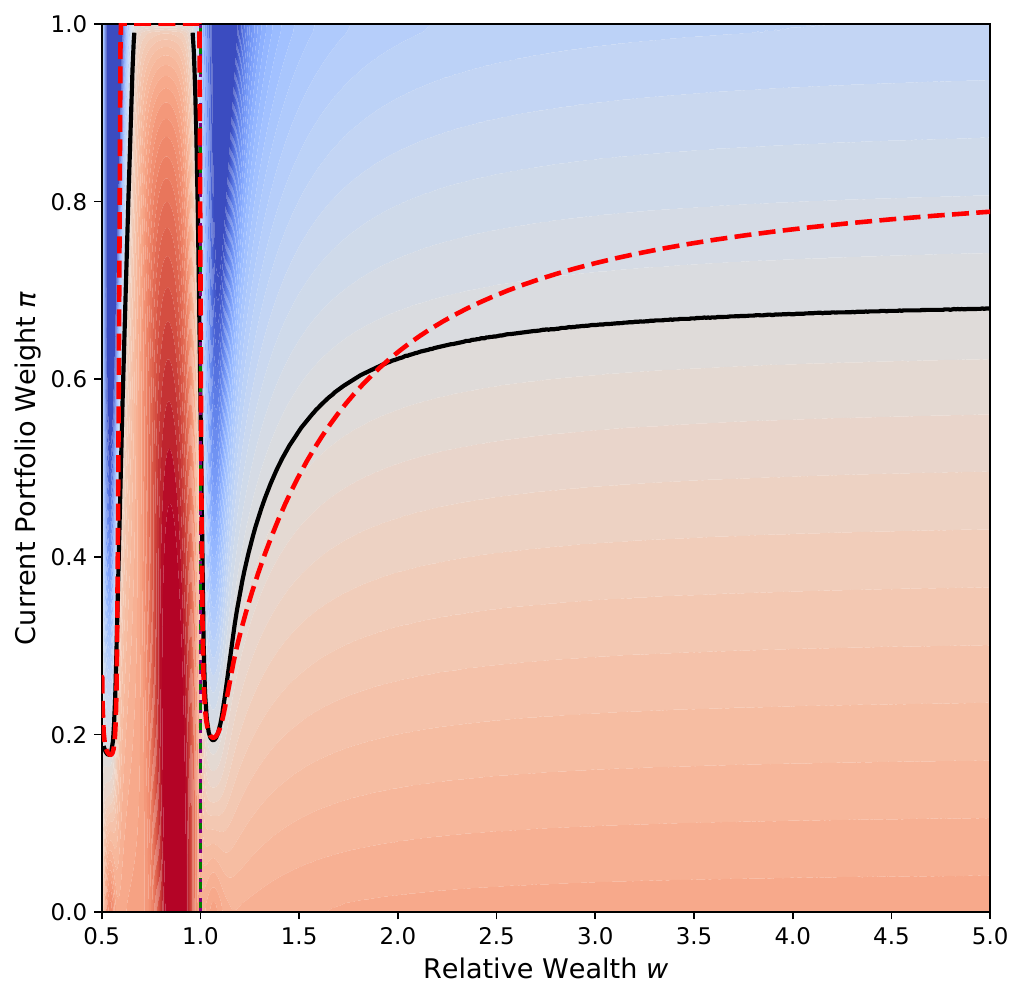}
    \includegraphics[width=0.358\textwidth]{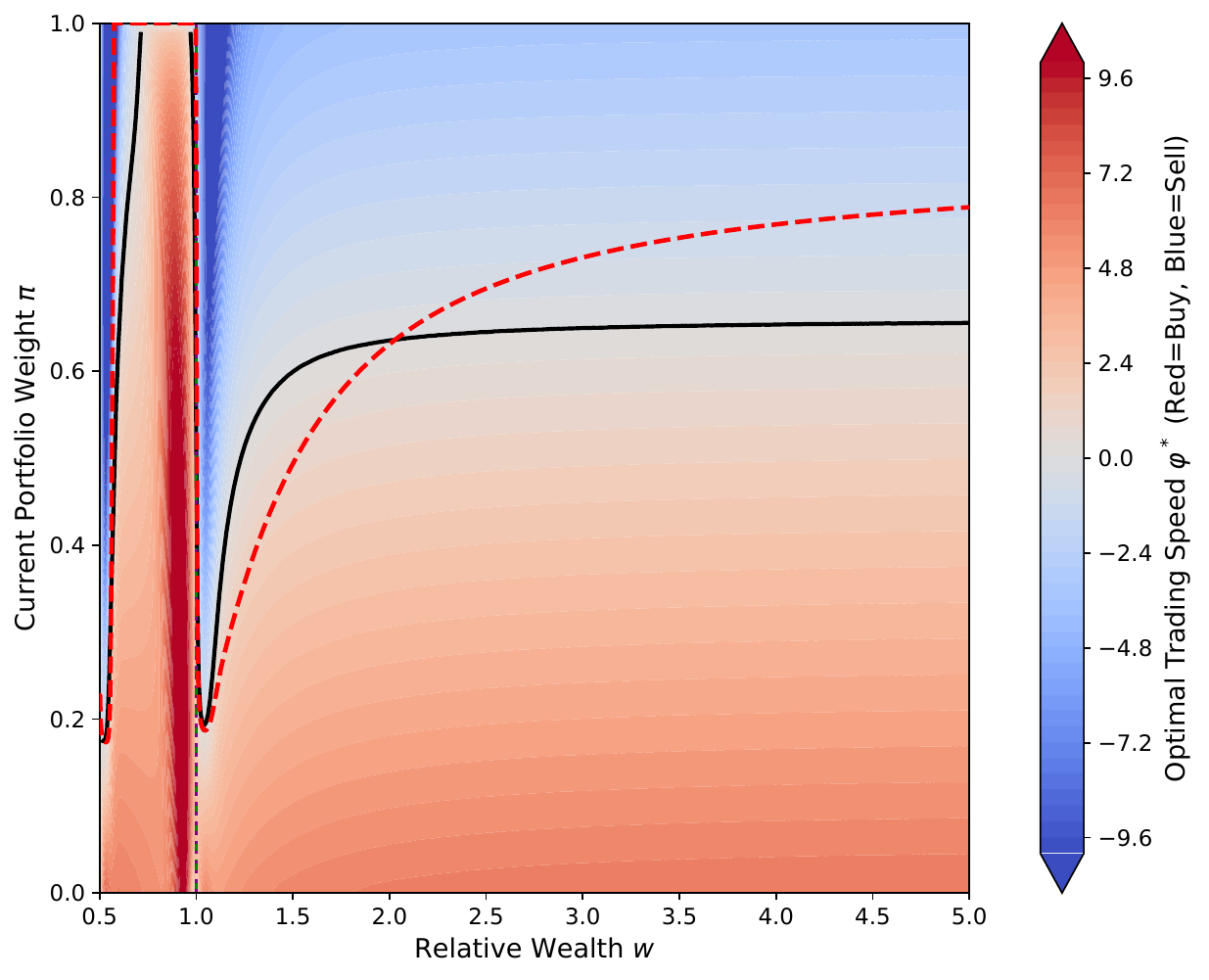}
    \caption{Effect of time to evaluation: $t=0$, $0.8$, and $0.9$ (left to right), with $\lambda=0.002$ under default parameters.}\label{fig:nonmyopicTt}
\vspace{0.6em}
    \includegraphics[width=0.295\textwidth]{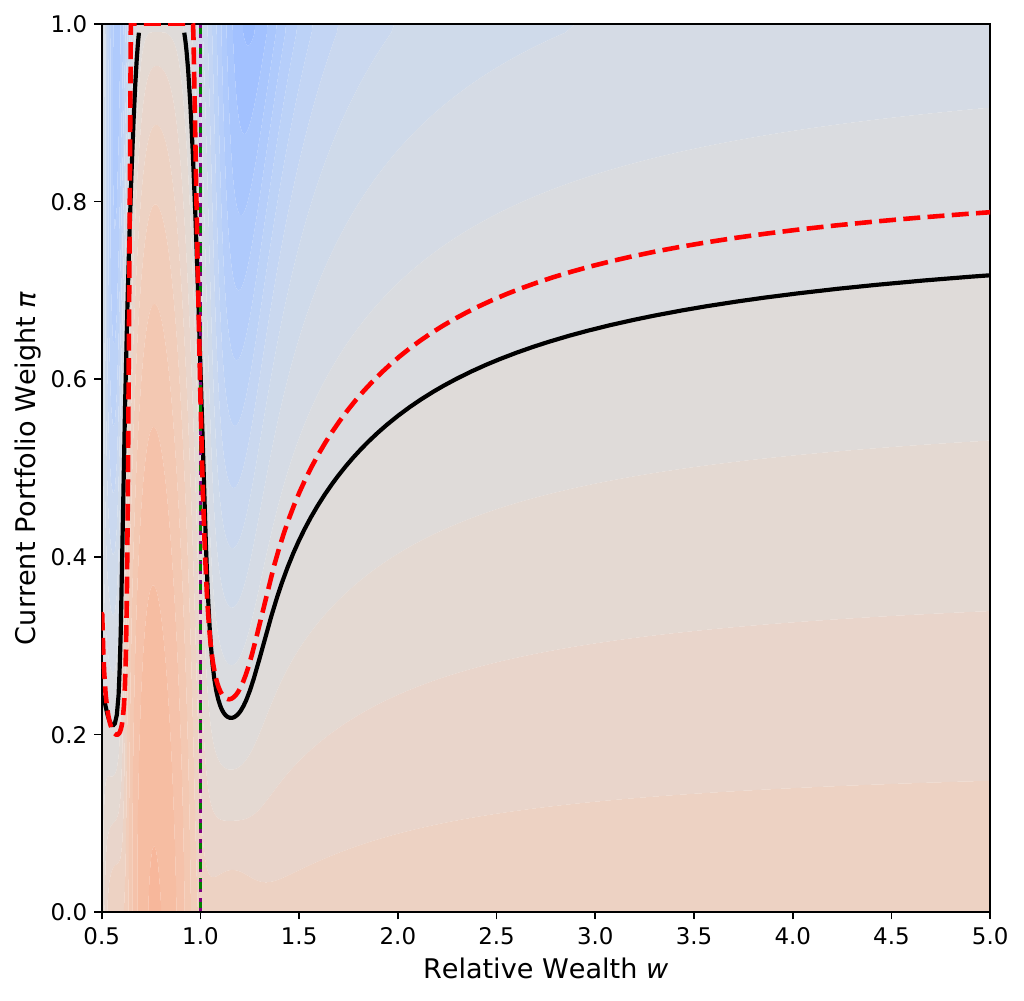}
    \includegraphics[width=0.295\textwidth]{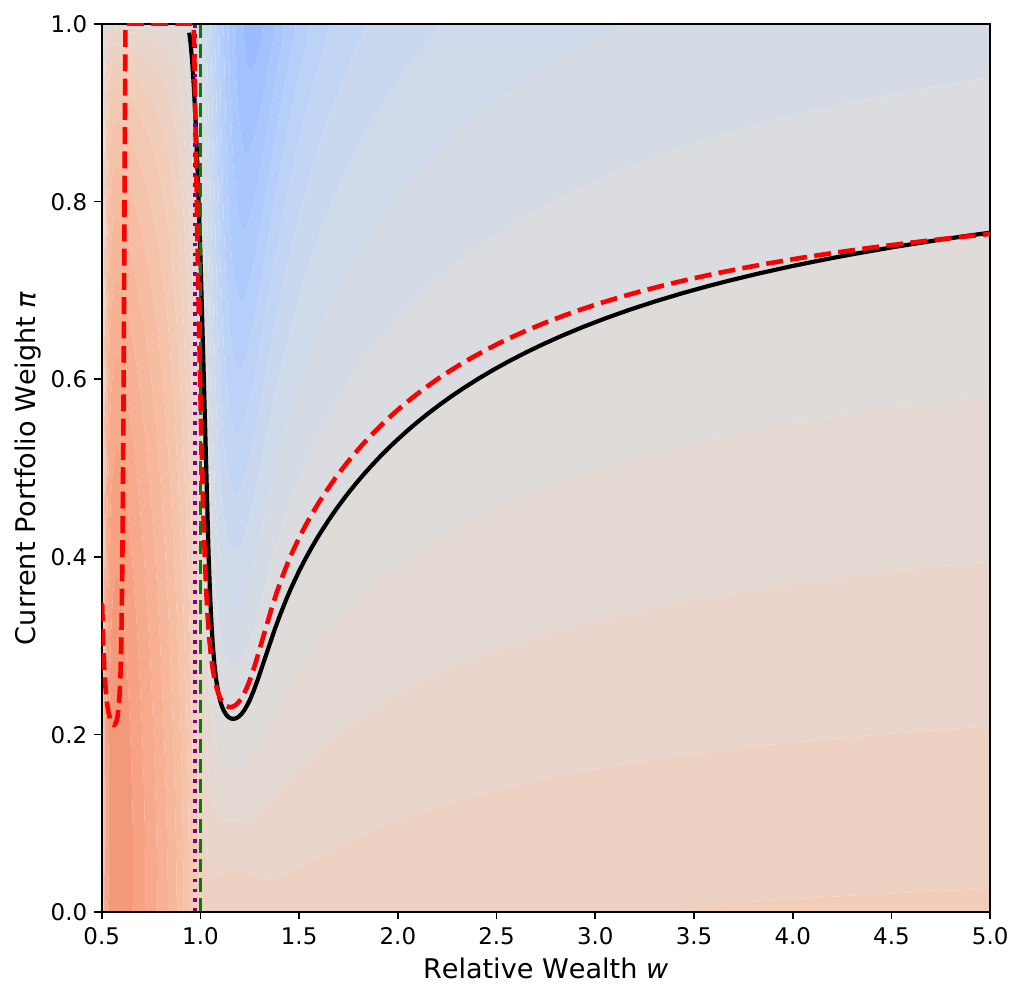}
    \includegraphics[width=0.358\textwidth]{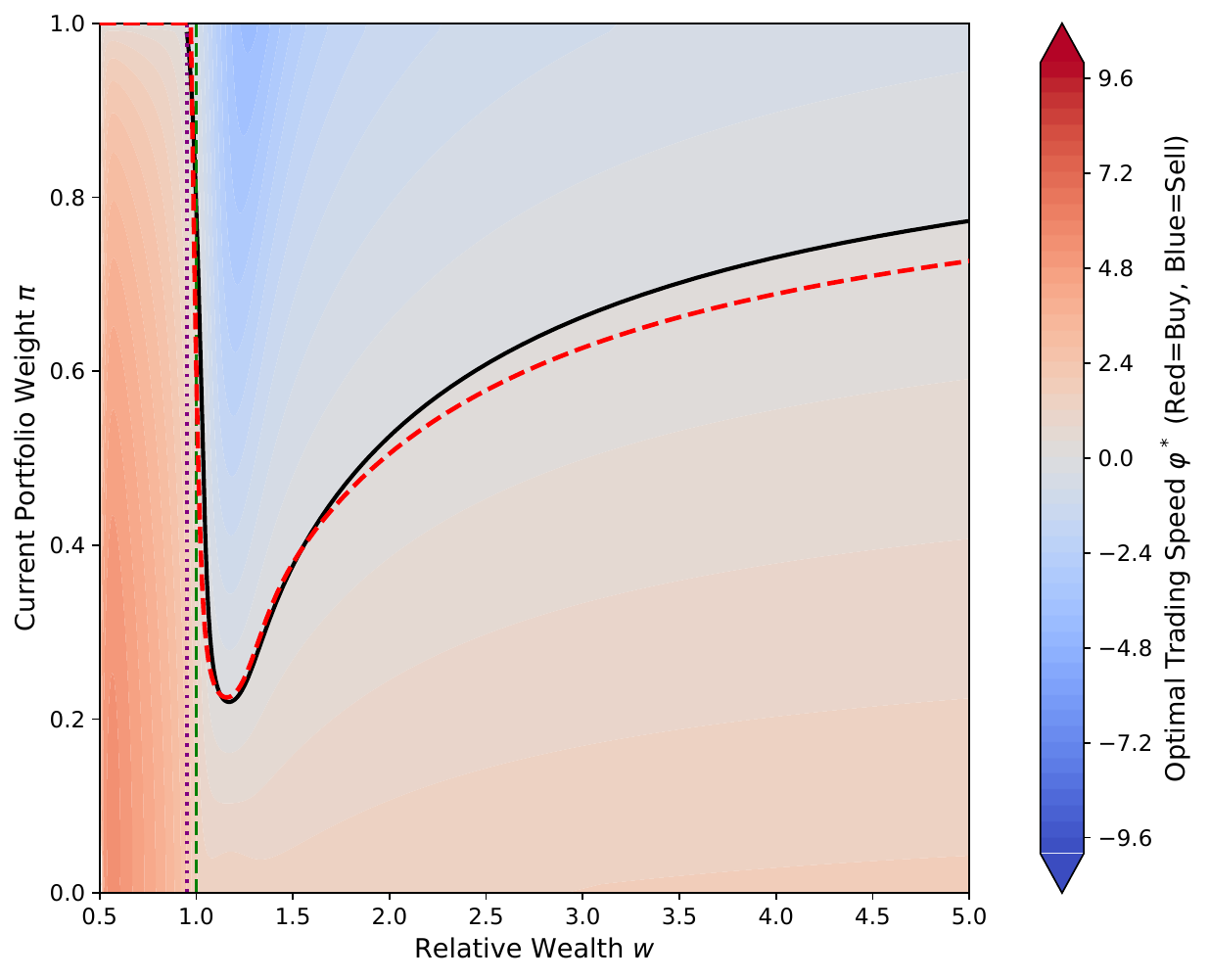}
    \caption{Effect of hurdle rate: $\kappa=1.00$, $1.03$, and $1.05$ (left to right), with $t=0$ and $\lambda=0.01$ under default parameters.}\label{fig:nonmuopicKappa}
\end{figure}

Figure~\ref{fig:nonmyopicTt} illustrates this effect across $t\in\{0,0.8,0.9\}$ at $\lambda=0.002$, $\kappa=1.00$ ($\Pi^*\approx 0.65$). When the fund underperforms, aggressive buying becomes concentrated in a shrinking strip just below $w=1$ as $t\uparrow T$: with little time left, the benefit of pushing up risky exposure to beat the benchmark shrinks while the rebalancing cost remains, so aggressive risk taking pays off only when the deficit is small. Under deeper losses, the target curve is pulled toward $\Pi^*\approx 0.65$, falling below its $t=0$ level around $w=0.7$ (where the earlier target was high) and rising above it around $w=0.6$ (where the earlier target was low), because it is better to begin positioning for the next period once catching up in the current period becomes unlikely. Remarkably, rebalancing costs also make the strategy time-dependent well \emph{above} the benchmark, in stark contrast to the frictionless case: as $t\uparrow T$, the target curve for $w>1$ drifts toward $0.65$, rising above $\pi_{\mathrm{base}}$ on moderate gains ($1<w<2$) and falling below it at large $w$. Pre-evaluation de-risking therefore need not be purely ``locking in gains,'' but can instead reflect anticipatory portfolio adjustment.

\begin{figure}[htbp!]
    \centering
    \begin{minipage}[t]{0.368\textwidth}
        \centering
        \includegraphics[width=\linewidth]{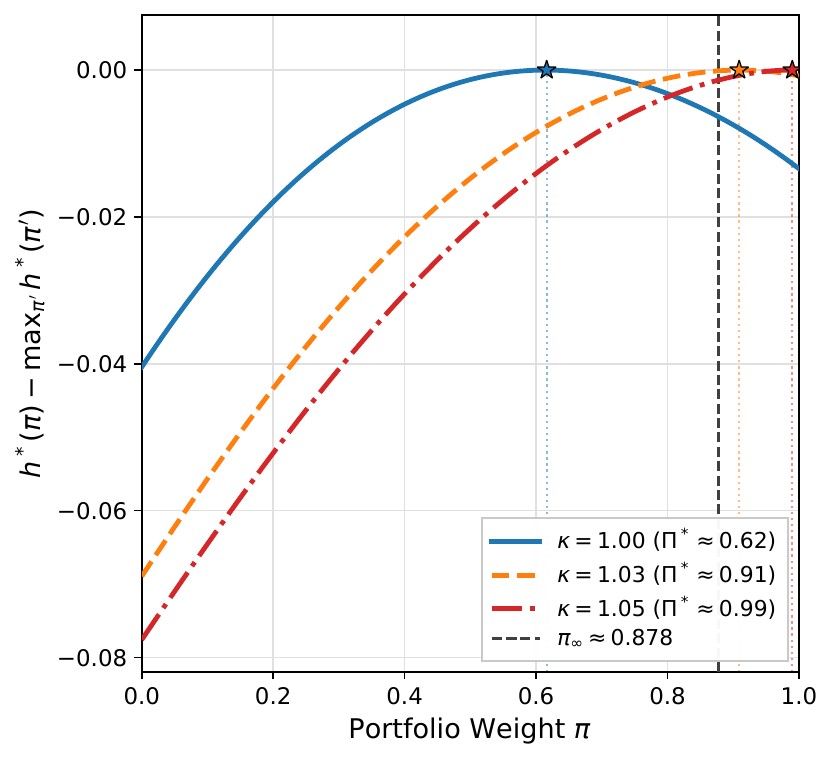}\\[-0.2em]
        {\small (a) Varying $\kappa$ ($\lambda=0.01$)}
    \end{minipage}\hspace{1.5em}%
    \begin{minipage}[t]{0.368\textwidth}
        \centering
        \includegraphics[width=\linewidth]{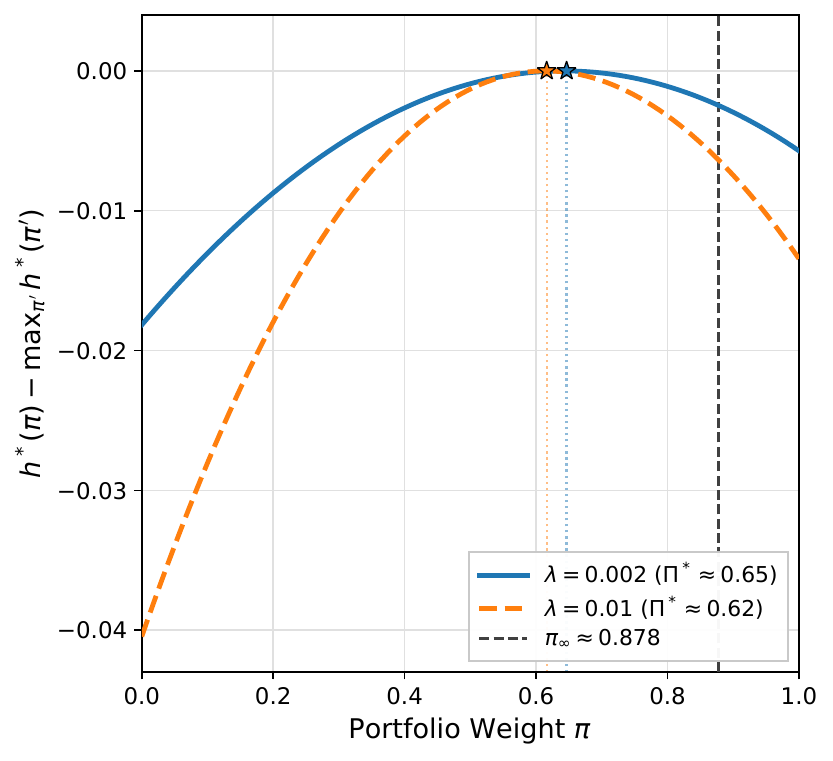}\\[-0.2em]
        {\small (b) Varying $\lambda$ ($\kappa=1.00$)}
    \end{minipage}
    \caption{Centered continuation profile $h^*(\pi)-\max_{\pi'}h^*(\pi')$ under default parameters across (a)~$\kappa\in\{1.00,1.03,1.05\}$ ($\lambda=0.01$) and (b)~$\lambda\in\{0.002,0.01\}$ ($\kappa=1.00$). Stars mark $\Pi^*$; vertical dashed lines mark $\pi_\infty\approx 0.878$.}\label{fig:hstar_profiles}
\end{figure}

Figure~\ref{fig:nonmuopicKappa} examines the hurdle rate $\kappa\in\{1.00,1.03,1.05\}$ at $t=0$ and $\lambda=0.01$. At large $w$, $\kappa=1.00$ produces underexposure relative to $\pi_{\mathrm{base}}$, $\kappa=1.03$ nearly tracks the frictionless curve (crossing it near $w=5$), and $\kappa=1.05$ produces clear overexposure. The intuition is direct: a higher hurdle lowers the next period's starting relative wealth $w=1/\kappa$ further below the benchmark, prompting the manager to prefer a higher initial risky weight $\Pi^*$. Figure~\ref{fig:hstar_profiles}(a) confirms this mechanism directly by plotting the centered continuation profile $h^*(\pi)-\max_{\pi'}h^*(\pi')$ against the large-wealth modified Merton limit $\pi_\infty\approx 0.878$ of $\pi_{\mathrm{base}}$.\footnote{Explicitly, $\pi_\infty:=\rho\sigma_B/\sigma+[\mu-r-(1-\beta)\rho\sigma\sigma_B]/[(1-\alpha_+)\sigma^2]$.} Raising $\kappa$ from $1.00$ to $1.03$ and $1.05$ pushes $\Pi^*$ across $\pi_\infty$ (from $0.62$ to $0.91$ and $0.99$), directly explaining the shift from underexposure to overexposure.

This mechanism also shows that, unlike the underperformance region where higher costs consistently curb risk shifting, raising $\lambda$ has \emph{no fixed sign} on target risk exposure when the fund is ahead. As Figure~\ref{fig:hstar_profiles}(b) shows, increasing $\lambda$ from $0.002$ to $0.01$ more than doubles the peak-to-trough carry-over penalty of $h^*$ (from $0.018$ to $0.040$) while keeping $\Pi^*$ nearly unchanged ($0.65$ vs.\ $0.62$). A higher cost rate therefore pulls the target risky weight more strongly toward $\Pi^*$, lowering exposure when $\Pi^*<\pi_{\mathrm{base}}$ and raising it when $\Pi^*>\pi_{\mathrm{base}}$. Table~\ref{tab:two_by_two} illustrates this sign reversal by comparing the target risky weight $Z_\lambda$ across $(\lambda,\kappa)\in\{0.002,0.01\}\times\{1.00,1.05\}$ via $\Delta_\lambda Z:=Z_{0.01}-Z_{0.002}$. In the large-$w$ states (top block), where $\pi_{\mathrm{base}}$ exceeds $\Pi^*$ under $\kappa=1.00$ ($\Pi^*\approx 0.62$--$0.65$) but falls below $\Pi^*$ under $\kappa=1.05$ ($\Pi^*\approx 0.99$--$1.00$), raising $\lambda$ lowers target exposure under $\kappa=1.00$ ($\Delta_\lambda Z<0$) and raises it under $\kappa=1.05$ ($\Delta_\lambda Z>0$). In ordinary late-period outperformance states (bottom block), where $\pi_{\mathrm{base}}$ sits below $\Pi^*$ under both hurdles, higher rebalancing costs lift target exposure in both cases.

\begin{table}[htbp!]
\centering
\caption{Matched $2\times 2$ cost-rate comparative static $\Delta_\lambda Z:=Z_{0.01}-Z_{0.002}$ under default parameters (differences computed before rounding). For $\lambda=0.002$, $\Pi^*=0.646$ ($\kappa=1.00$) and $1.000$ ($\kappa=1.05$); for $\lambda=0.01$, $\Pi^*=0.616$ and $0.990$. Bold entries highlight opposite signs across hurdles in large-$w$ states.}\label{tab:two_by_two}
\vspace{0.25em}
{\scriptsize\setlength{\tabcolsep}{5pt}
\begin{tabular}{ccccccccc}
\toprule
& \multicolumn{4}{c}{$\kappa=1.00$} & \multicolumn{4}{c}{$\kappa=1.05$} \\
\cmidrule(lr){2-5}\cmidrule(lr){6-9}
$(w,t)$ & $\pi_{\mathrm{base}}$ & $Z_{0.002}$ & $Z_{0.01}$ & $\Delta_\lambda Z$ & $\pi_{\mathrm{base}}$ & $Z_{0.002}$ & $Z_{0.01}$ & $\Delta_\lambda Z$ \\
\midrule
$(5.00,0.00)$ & $0.7878$ & $0.7681$ & $0.7174$ & $\mathbf{-0.0507}$ & $0.7266$ & $0.7172$ & $0.7779$ & $\mathbf{+0.0606}$ \\
$(3.00,0.00)$ & $0.7282$ & $0.6970$ & $0.6559$ & $\mathbf{-0.0410}$ & $0.6268$ & $0.6050$ & $0.6645$ & $\mathbf{+0.0595}$ \\
$(5.00,0.50)$ & $0.7881$ & $0.7384$ & $0.6659$ & $\mathbf{-0.0725}$ & $0.7267$ & $0.7780$ & $0.8897$ & $\mathbf{+0.1117}$ \\
$(5.00,0.80)$ & $0.7884$ & $0.6767$ & $0.6258$ & $\mathbf{-0.0509}$ & $0.7268$ & $0.9295$ & $0.9703$ & $\mathbf{+0.0407}$ \\
\midrule
$(1.25,0.80)$ & $0.3521$ & $0.4096$ & $0.4828$ & $+0.0732$ & $0.2977$ & $0.4333$ & $0.6026$ & $+0.1693$ \\
$(1.50,0.80)$ & $0.4917$ & $0.5434$ & $0.5728$ & $+0.0295$ & $0.3927$ & $0.6277$ & $0.8210$ & $+0.1933$ \\
\bottomrule
\end{tabular}}
\end{table}

\subsubsection{Isolating Portfolio Inheritance via Free Resetting}\label{sec:num_counterfactual}
\begin{figure}[htbp!]
    \centering
    \begin{minipage}[t]{0.35\textwidth}
        \centering
        \includegraphics[width=\linewidth]{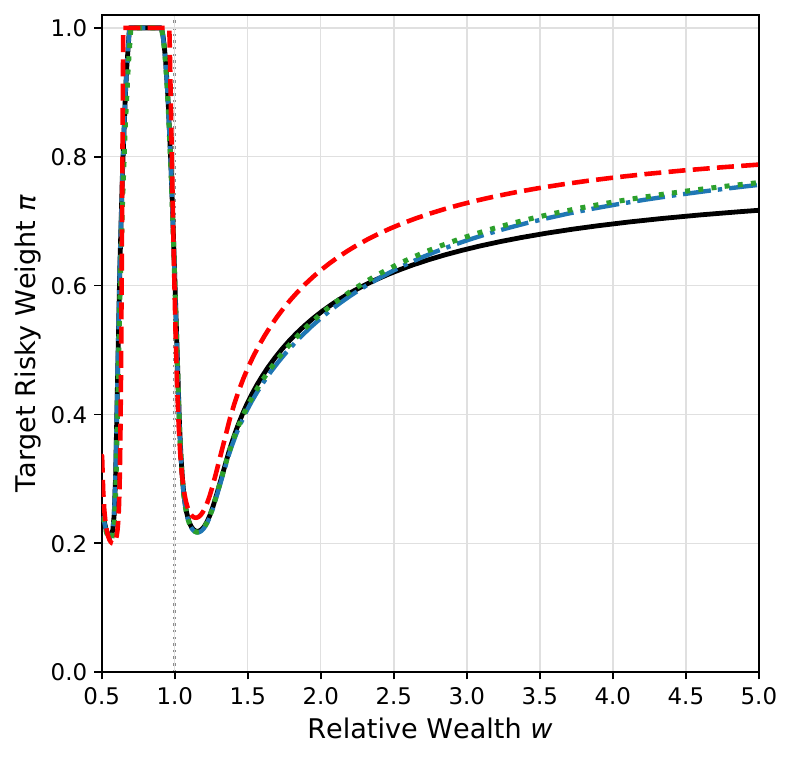}\\[-0.2em]
        {\small (a) $\kappa=1.00$}
    \end{minipage}\hspace{1.8em}%
    \begin{minipage}[t]{0.35\textwidth}
        \centering
        \includegraphics[width=\linewidth]{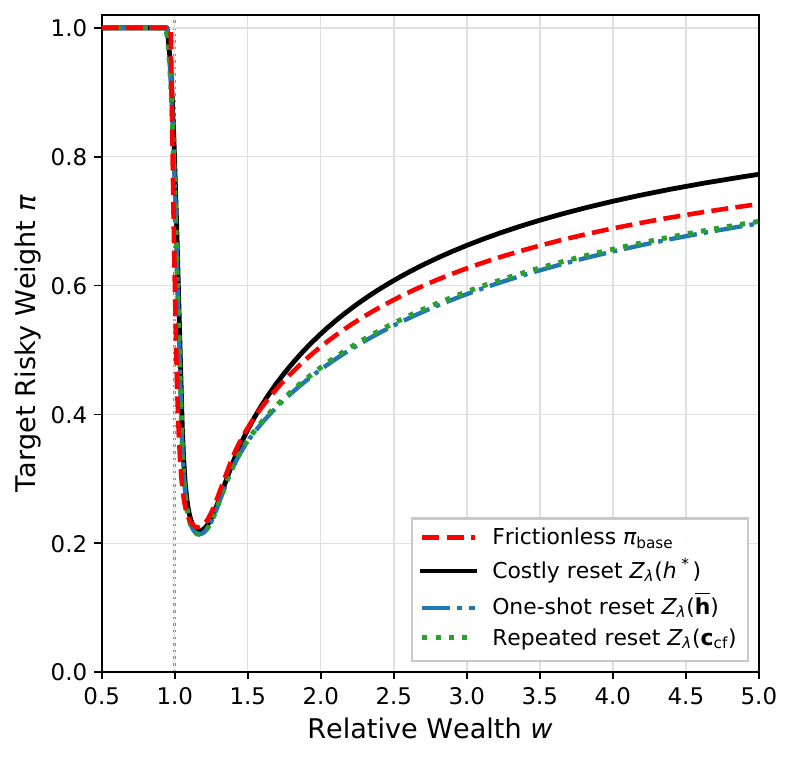}\\[-0.2em]
        {\small (b) $\kappa=1.05$}
    \end{minipage}
    \caption{Free-reset counterfactual target weights at $t=0$ and $\lambda=0.01$ under default parameters for (a)~$\kappa=1.00$ and (b)~$\kappa=1.05$. Red dashed: $\pi_{\mathrm{base}}$; black solid: $Z_\lambda(h^*)$; blue dash-dotted: $Z_\lambda(\mathbf{\bar{h}})$; green dotted: $Z_\lambda(\mathbf{c}_{\mathrm{cf}})$.}\label{fig:counterfactual_free_reset}
\end{figure}

Relative to the frictionless benchmark, rebalancing costs alter optimal risk taking through three channels: they force the manager to carry the end-of-period weight across resets (\emph{portfolio inheritance}, via the weight-dependent continuation $h^*(\pi)$), they reduce the overall level of future continuation value, and they impede trading within the current period. To separate these channels, we evaluate the two free-reset counterfactuals of Corollary~\ref{cor:free_reset} at $\lambda=0.01$ for $\kappa\in\{1.00,1.05\}$, which allow one costless rebalancing at the evaluation date, either \emph{once} (replacing $h^*$ by the constant function $\mathbf{\bar{h}}\equiv\bar{h}=\max h^*$) or \emph{repeatedly} (replacing $h^*$ by $\mathbf{c}_{\mathrm{cf}}\equiv c_{\mathrm{cf}}$). Let $Z_\lambda(h)$ denote the target risky weight under terminal continuation $h$ (so $Z_\lambda(h^*)$ is the baseline target $Z_\lambda$ of Section~\ref{sec:num_nonmyopic}), and let $\mathbf{c}_{\mathrm{fric}}\equiv c_{\mathrm{fric}}$ be the frictionless continuation scalar. We decompose the total gap from $\pi_{\mathrm{base}}$ as\footnote{The third term also absorbs the voluntary-exit option omitted from $\pi_{\mathrm{base}}$; see Appendix~\ref{sec:num_overview} for target-weight extraction details.}
\begin{align}\label{eqn:three_way}
    Z_\lambda(h^*)-\pi_{\mathrm{base}}
    = \underbrace{\big(Z_\lambda(h^*)-Z_\lambda(\mathbf{\bar{h}})\big)}_{\text{portfolio inheritance}}
    + \underbrace{\big(Z_\lambda(\mathbf{\bar{h}})-Z_\lambda(\mathbf{c}_{\mathrm{fric}})\big)}_{\text{continuation level}}
    + \underbrace{\big(Z_\lambda(\mathbf{c}_{\mathrm{fric}})-\pi_{\mathrm{base}}\big)}_{\substack{\text{within-period frictions and}\\\text{remaining model differences}}}.
\end{align}
Figure~\ref{fig:counterfactual_free_reset} plots the $t=0$ target curves for the baseline, the two free-reset counterfactuals $Z_\lambda(\mathbf{\bar{h}})$ and $Z_\lambda(\mathbf{c}_{\mathrm{cf}})$, and $\pi_{\mathrm{base}}$ (omitting $Z_\lambda(\mathbf{c}_{\mathrm{fric}})$, which lies virtually on top of $\pi_{\mathrm{base}}$), while Table~\ref{tab:counterfactual} reports all curves and evaluates \eqref{eqn:three_way} both at the large-wealth state $(5,0)$ and at moderate mid- and late-period outperformance states $(w,t)$ with $w\in\{1.10,1.25,1.50\}$ and $t\in\{0.50,0.80,0.90\}$.

Figure~\ref{fig:counterfactual_free_reset} delivers two immediate visual messages. First, although repeated free resetting raises continuation value strictly above a one-shot free reset ($c_{\mathrm{cf}}>\bar{h}$ in Table~\ref{tab:counterfactual}, Corollary~\ref{cor:free_reset}), the two free-reset curves $Z_\lambda(\mathbf{\bar{h}})$ and $Z_\lambda(\mathbf{c}_{\mathrm{cf}})$ are virtually indistinguishable (agreeing within $0.007$ across all tabulated states). Second, removing portfolio inheritance completely eliminates the large-$w$ overexposure under $\kappa=1.05$: whereas the costly-reset curve $Z_\lambda(h^*)$ rises above $\pi_{\mathrm{base}}$ in panel~(b), both free-reset curves drop cleanly below $\pi_{\mathrm{base}}$, mirroring panel~(a).\footnote{The remaining $-0.03$ gap between $Z_\lambda(\mathbf{\bar{h}})$ and $\pi_{\mathrm{base}}$ at $(5,0)$ stems almost entirely from the lower continuation level ($\bar{h}<c_{\mathrm{fric}}$), which raises local relative risk aversion $-wF''(w)/F'(w)$ of $F(w)=(w-1)^{\alpha_+}+c(\kappa w)^\beta$; the resulting local Merton weight $\pi_{\mathrm{loc}}(5)=\rho\sigma_B/\sigma-[\mu-r-(1-\beta)\rho\sigma\sigma_B]F'(5)/[5\sigma^2 F''(5)]$ equals $0.755$ ($\kappa=1.00$) and $0.694$ ($\kappa=1.05$), matching $Z_\lambda(\mathbf{\bar{h}})$ within $0.004$.} Panel~B of Table~\ref{tab:counterfactual} confirms that this produces a \emph{hurdle-effect sign reversal in every reported state}: raising $\kappa$ from $1.00$ to $1.05$ \emph{lowers} target exposure in both the frictionless benchmark ($\Delta_\kappa\pi_{\mathrm{base}}<0$) and the repeated free-reset counterfactual ($\Delta_\kappa Z_\lambda(\mathbf{c}_{\mathrm{cf}})<0$), but \emph{raises} target exposure once portfolio inheritance is present ($\Delta_\kappa Z_\lambda(h^*)>0$, by $+5.0$ to $+24.1$ percentage points (pp)). Granting free resetting removes $73.8\%$--$100.6\%$ of the hurdle-induced swing in $Z_\lambda(h^*)-\pi_{\mathrm{base}}$ across states (exceeding $100\%$ at $(5,0)$ because the small residual reverses sign).

Table~\ref{tab:counterfactual} also shows that portfolio inheritance is not a tail phenomenon confined to $w=5$. At these moderate mid- and late-period gains, inheritance shifts target exposure upward substantially (by $+6.9$ to $+24.4$~pp under $\kappa=1.00$ and by $+17.2$ to $+51.1$~pp under $\kappa=1.05$), whereas the within-period friction term remains at most $1.2$~pp in magnitude across every reported state.

\begin{table}[htbp!]
\centering
\caption{Exact three-way decomposition \eqref{eqn:three_way} at $\lambda=0.01$ under default parameters (differences computed before rounding) and hurdle-effect sign reversal (Panel~B, $\Delta_\kappa:=\text{value}|_{\kappa=1.05}-\text{value}|_{\kappa=1.00}$). Here $(c_{\mathrm{fric}},\bar{h},c_{\mathrm{cf}})=(+2.2318,+0.4576,+0.5710)$ at $\kappa=1.00$ and $(-0.1498,-0.5540,-0.5237)$ at $\kappa=1.05$. ``Within-per.'' abbreviates within-period frictions and remaining model differences. Bold entries highlight the large-wealth sign flip in Panel~A and the positive hurdle response under portfolio inheritance in Panel~B.}\label{tab:counterfactual}
\vspace{0.25em}
{\setlength{\tabcolsep}{3.2pt}\resizebox{\textwidth}{!}{%
\begin{tabular}{cccccccccc}
\toprule
$\kappa$ & $(w,t)$ & $\pi_{\mathrm{base}}$ & $Z_\lambda(\mathbf{c}_{\mathrm{fric}})$ & $Z_\lambda(\mathbf{\bar{h}})$ & $Z_\lambda(\mathbf{c}_{\mathrm{cf}})$ & $Z_\lambda(h^*)$ & Total gap & Inheritance & Level \,/\, Within-per. \\
\midrule
\multicolumn{10}{l}{\emph{Panel A: Target weights and three-way decomposition \eqref{eqn:three_way}}} \\
\midrule
$1.00$ & $(5.00,0.00)$ & $0.7878$ & $0.7897$ & $0.7582$ & $0.7589$ & $\mathbf{0.7174}$ & $\mathbf{-0.0704}$ & $\mathbf{-0.0408}$ & $-0.0315$ \,/\, $+0.0019$ \\
 & $(1.50,0.50)$ & $0.4856$ & $0.4825$ & $0.4145$ & $0.4215$ & $0.4837$ & $-0.0019$ & $+0.0691$ & $-0.0680$ \,/\, $-0.0031$ \\
 & $(1.25,0.80)$ & $0.3521$ & $0.3476$ & $0.3090$ & $0.3102$ & $0.4828$ & $+0.1307$ & $+0.1739$ & $-0.0386$ \,/\, $-0.0045$ \\
 & $(1.10,0.90)$ & $0.2261$ & $0.2158$ & $0.2089$ & $0.2093$ & $0.3617$ & $+0.1356$ & $+0.1529$ & $-0.0070$ \,/\, $-0.0103$ \\
 & $(1.25,0.90)$ & $0.3571$ & $0.3508$ & $0.3106$ & $0.3131$ & $0.5549$ & $+0.1978$ & $+0.2443$ & $-0.0402$ \,/\, $-0.0063$ \\
\midrule
$1.05$ & $(5.00,0.00)$ & $0.7266$ & $0.7279$ & $0.6969$ & $0.6969$ & $\mathbf{0.7779}$ & $\mathbf{+0.0513}$ & $\mathbf{+0.0810}$ & $-0.0309$ \,/\, $+0.0013$ \\
 & $(1.50,0.50)$ & $0.3885$ & $0.3854$ & $0.3618$ & $0.3629$ & $0.5336$ & $+0.1451$ & $+0.1718$ & $-0.0236$ \,/\, $-0.0031$ \\
 & $(1.25,0.80)$ & $0.2977$ & $0.2920$ & $0.2814$ & $0.2821$ & $0.6026$ & $+0.3049$ & $+0.3212$ & $-0.0107$ \,/\, $-0.0057$ \\
 & $(1.10,0.90)$ & $0.2133$ & $0.2017$ & $0.2011$ & $0.2011$ & $0.4273$ & $+0.2140$ & $+0.2263$ & $-0.0006$ \,/\, $-0.0116$ \\
 & $(1.25,0.90)$ & $0.3012$ & $0.2960$ & $0.2850$ & $0.2861$ & $0.7959$ & $+0.4947$ & $+0.5110$ & $-0.0111$ \,/\, $-0.0052$ \\
\midrule
\multicolumn{10}{l}{\emph{Panel B: Hurdle-effect reversal $\Delta_\kappa$ (percentage points) and share of gap swing removed by repeated free reset}} \\
\midrule
$\Delta_\kappa$ & $(5.00,0.00)$: & $-6.12$ & $-6.19$ & $-6.13$ & $-6.20$ & $\mathbf{+6.05}$ & $+12.17$ & $+12.17$ & Share: $100.6\%$ \\
 & $(1.50,0.50)$: & $-9.71$ & $-9.72$ & $-5.27$ & $-5.85$ & $\mathbf{+4.99}$ & $+14.70$ & $+10.27$ & Share: $73.8\%$ \\
 & $(1.25,0.80)$: & $-5.44$ & $-5.55$ & $-2.76$ & $-2.80$ & $\mathbf{+11.98}$ & $+17.42$ & $+14.74$ & Share: $84.9\%$ \\
 & $(1.10,0.90)$: & $-1.28$ & $-1.41$ & $-0.78$ & $-0.82$ & $\mathbf{+6.56}$ & $+7.84$ & $+7.34$ & Share: $94.2\%$ \\
 & $(1.25,0.90)$: & $-5.58$ & $-5.47$ & $-2.56$ & $-2.71$ & $\mathbf{+24.10}$ & $+29.69$ & $+26.67$ & Share: $90.3\%$ \\
\bottomrule
\end{tabular}}}
\end{table}

Together, these findings show that under periodic evaluation, even substantial outperformance does not eliminate incentive-driven trading. This echoes \cite{basak2014strategic}, who show that portfolio choices remain shaped by chasing and contrarian incentives when a manager is well ahead under fund-flow competition, and aligns with \cite{andrews2024and}, who document that both the best- and worst-performing hedge funds elevate volatility relative to peers (though they explain the former through contrarian strategies). Additional robustness checks (constant and constant-mix benchmarks, square-root impact, and large-wealth asymptotics) appear in Appendix~\ref{sec:num_validation} and Online Appendix~OA.5.

\subsection{Voluntary Exit}\label{sec:num_exit}
\begin{figure}[htbp!]
    \centering
    \includegraphics[width=0.295\textwidth]{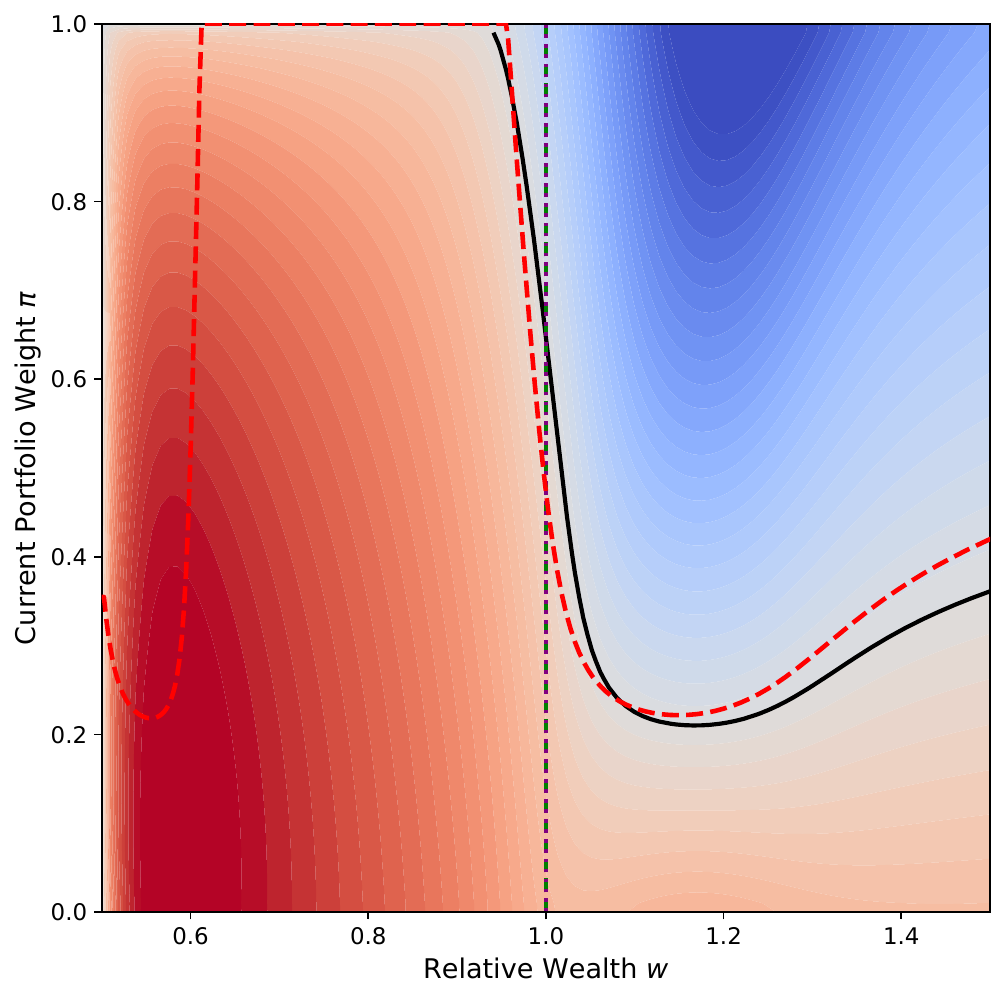}
    \includegraphics[width=0.295\textwidth]{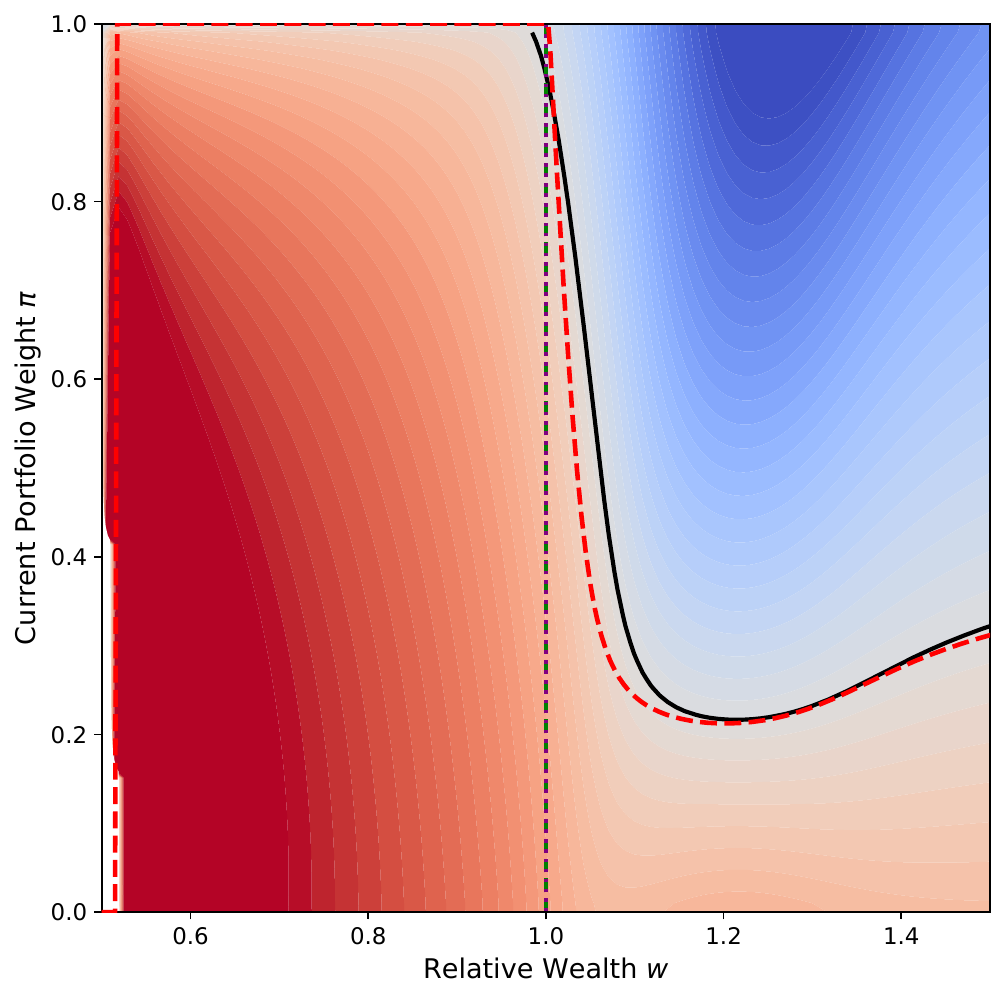}
    \includegraphics[width=0.358\textwidth]{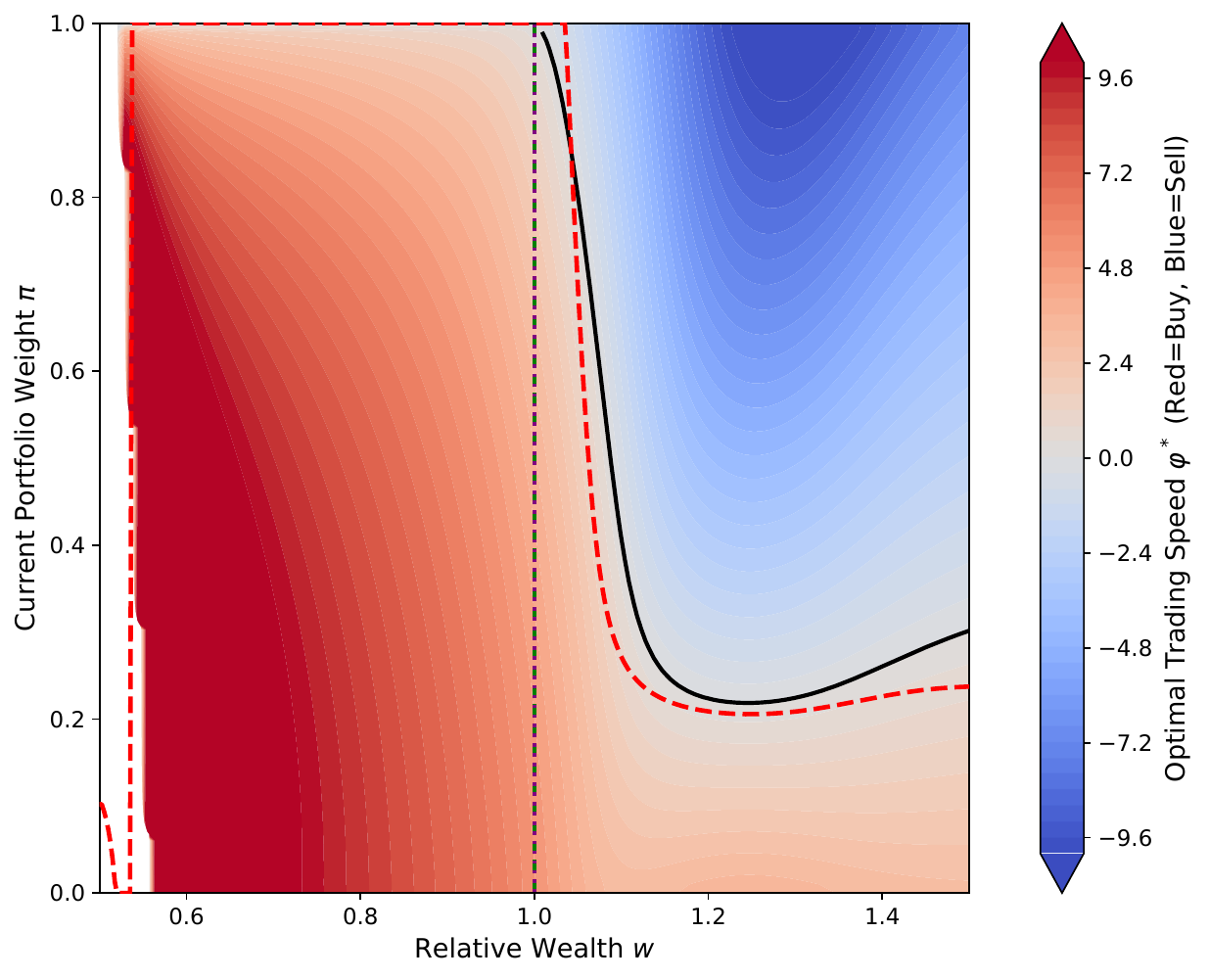}
    \caption{Voluntary exit under $g\equiv u(b)$ for $\mu_B=0.04$, $0.07$, and $0.09$ (left to right), with $t=0$, $\lambda=0.002$, and $\iota=2.25$ (other parameters at defaults). White region marks voluntary exit.}\label{fig:voluntaryExitUb}
\end{figure}

\begin{figure}[htbp!]
    \centering
    \includegraphics[width=0.28\textwidth]{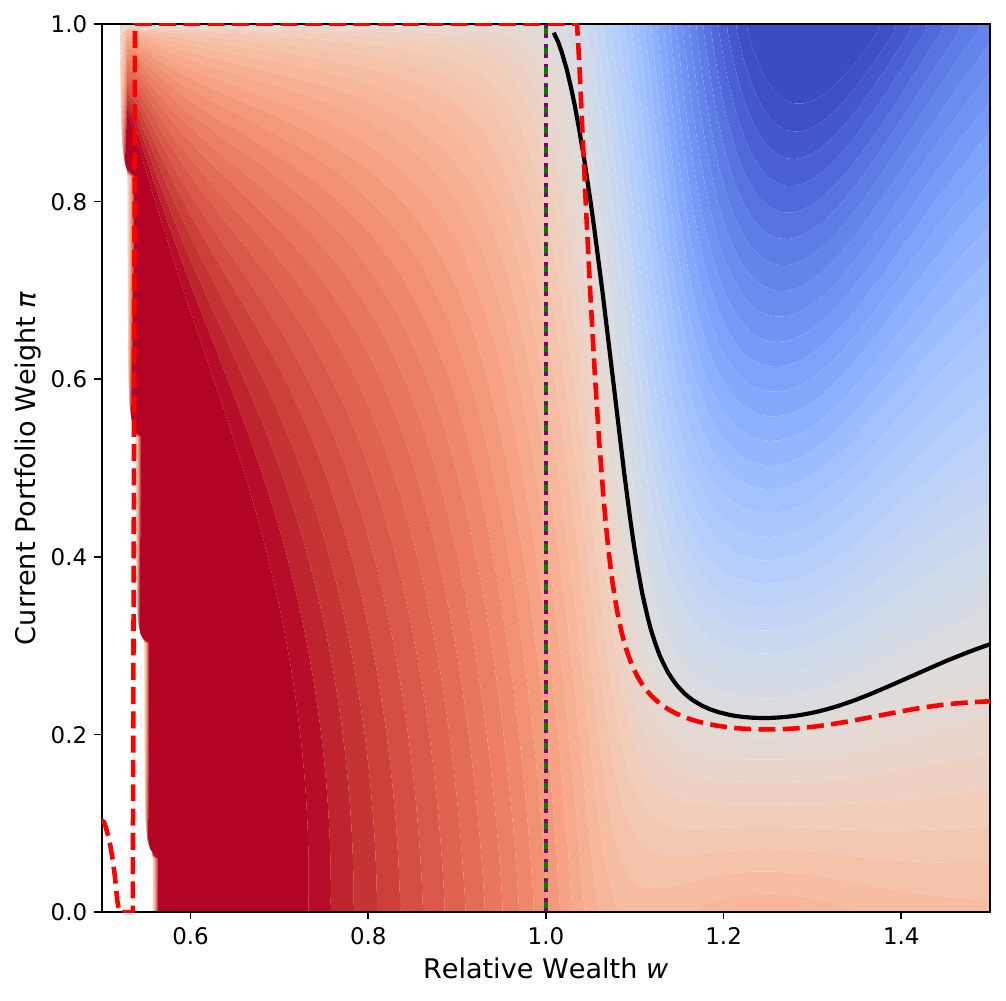}
    \includegraphics[width=0.28\textwidth]{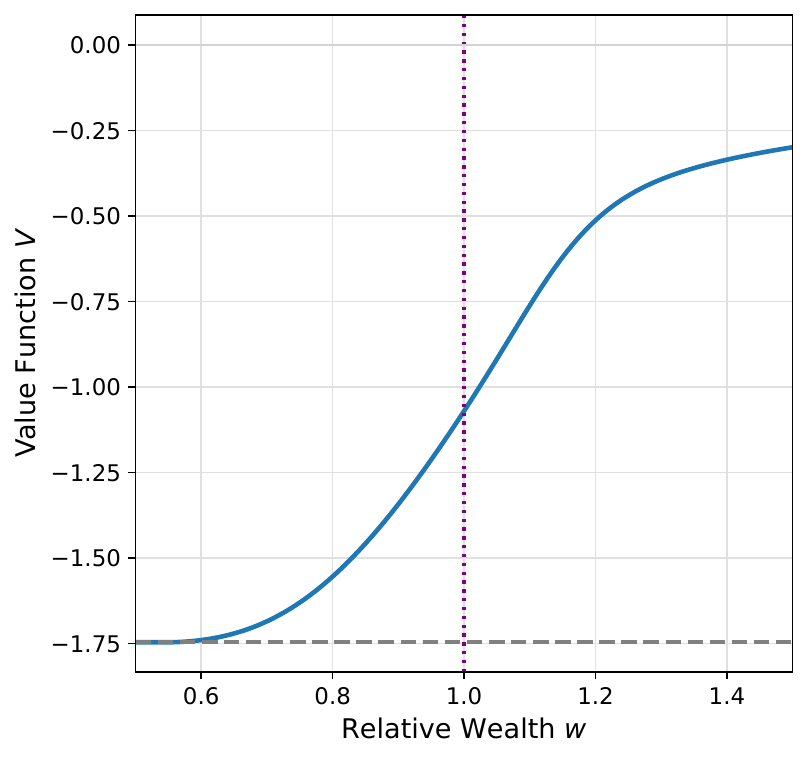}
    \includegraphics[width=0.28\textwidth]{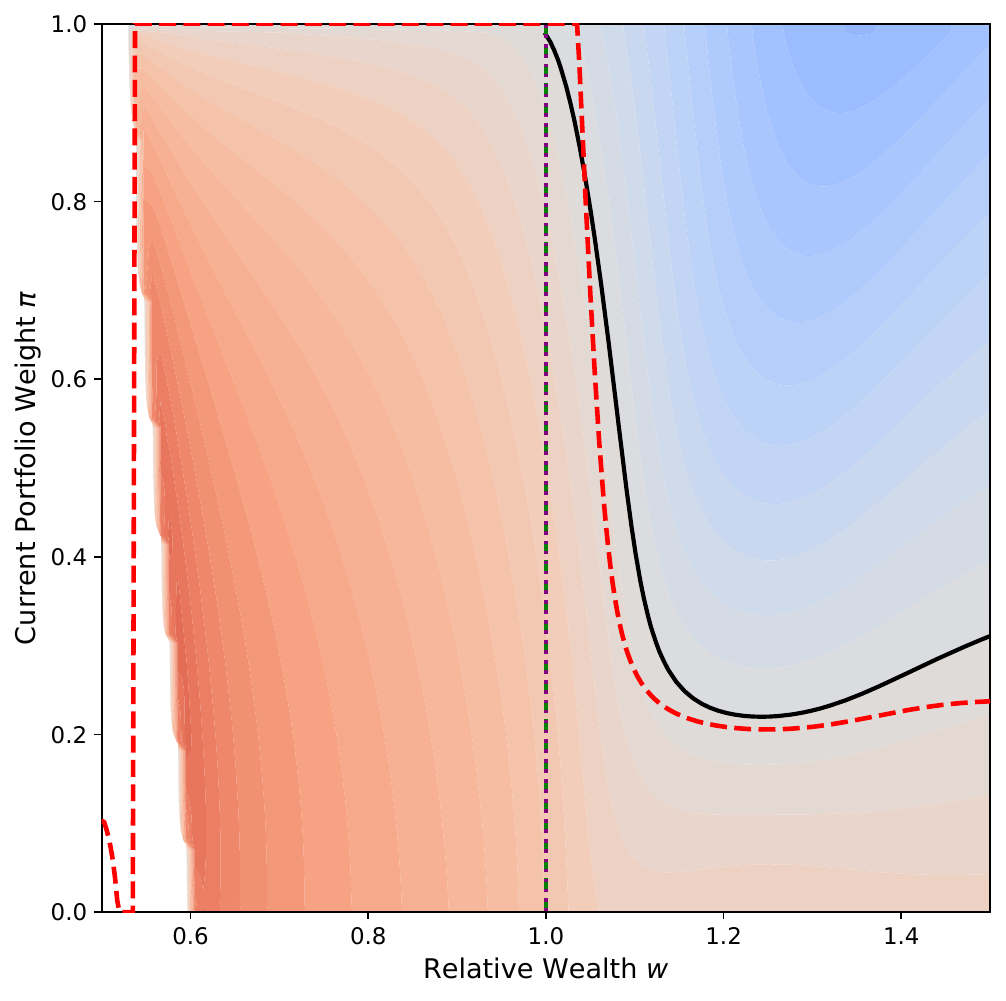}\\[0.25em]
    \includegraphics[width=0.28\textwidth]{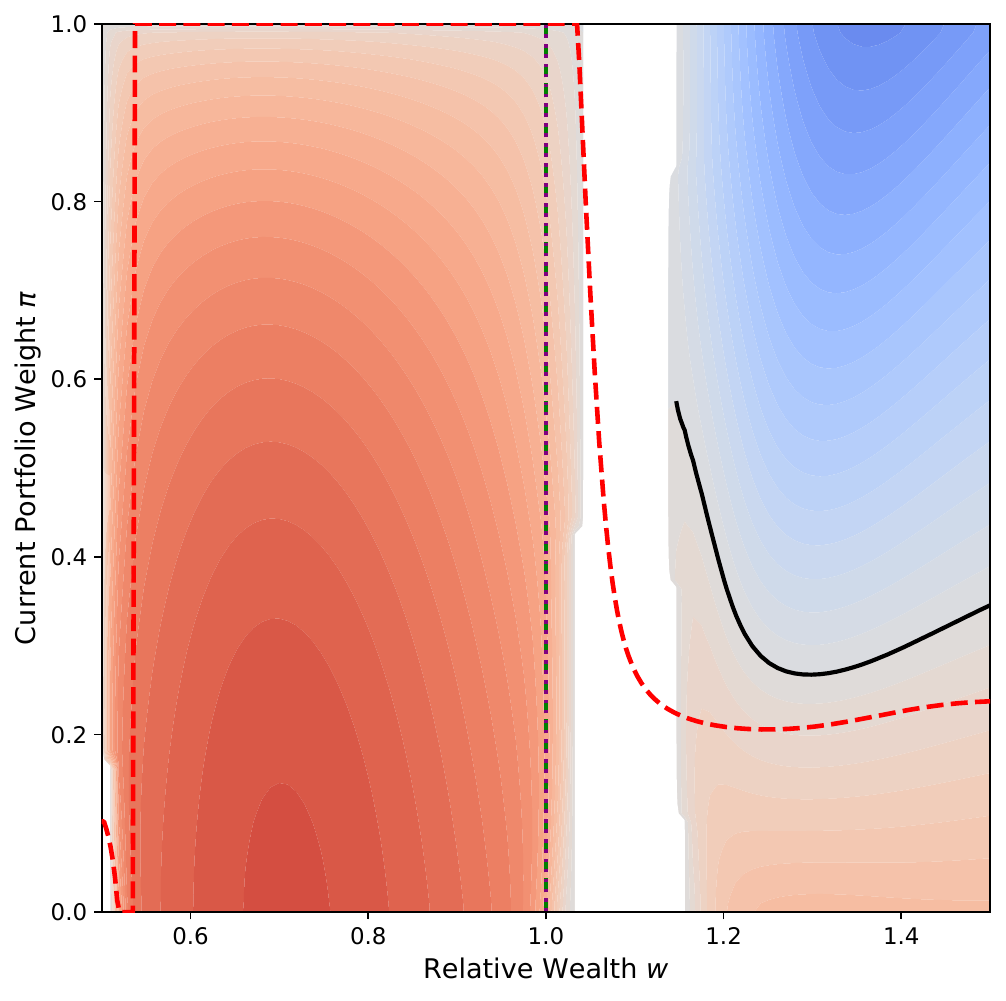}
    \includegraphics[width=0.28\textwidth]{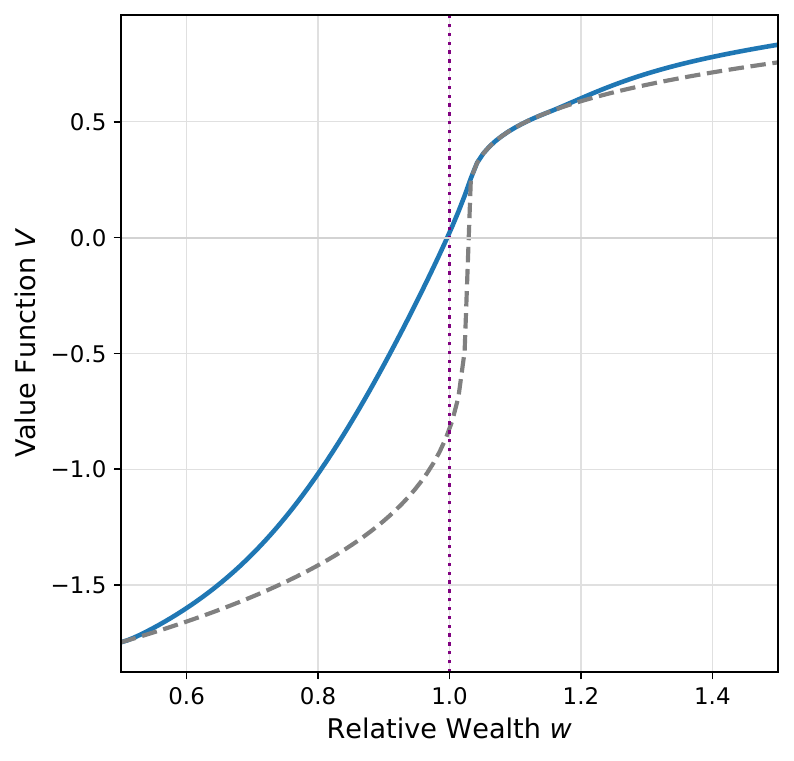}
    \includegraphics[width=0.28\textwidth]{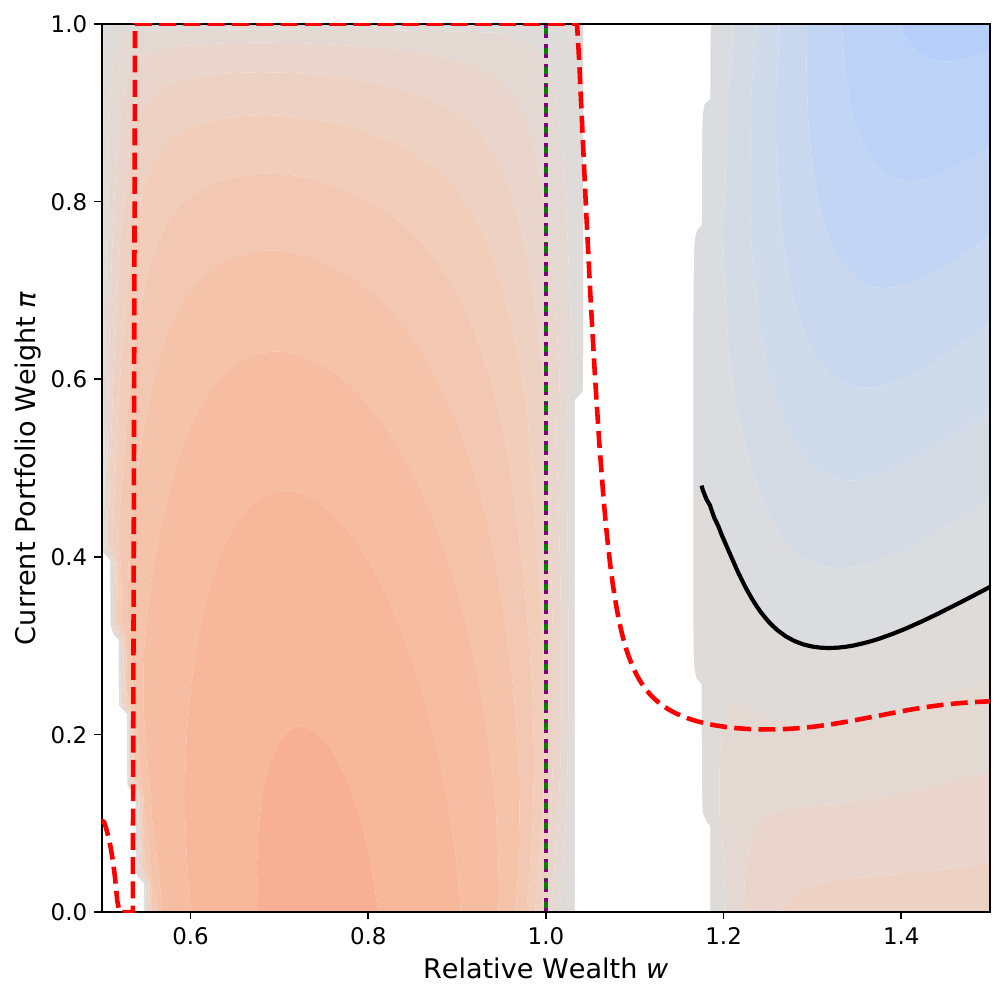}
    \caption{Top row: baseline $g\equiv u(b)$; bottom row: partial-payout $g_{0.95}$. Left: $\lambda=0.002$ strategy; middle: $\lambda=0.002$ value slice $v(w,\pi,0)$ at $\pi\approx 0.2$ (blue solid) vs.\ $e^{-\delta T}g(w)$ (gray dashed); right: $\lambda=0.01$ strategy ($t=0$, $\mu_B=0.09$, $\iota=2.25$; other parameters at defaults).}\label{fig:voluntaryExitUw}
\end{figure}

We now examine the manager's voluntary exit decision numerically. Under the baseline contract $g\equiv u(b)$, Proposition~\ref{prop:voluntary_exit}(a) shows that early resignation before $T$ is weakly dominated whenever $\ell\le 0$ (and strictly suboptimal when $\ell<0$); consistent with this, no voluntary exit region appears under the constant benchmark $\mu_B=\sigma_B=0$ where $\ell=0$ (Online Appendix~OA.5.1). To illustrate early resignation, we consider a high-stress calibration that raises loss aversion to $\iota=2.25$ while keeping the benchmark drift achievable ($\mu_B\le\mu=0.09$), varying $\mu_B\in\{0.04,0.07,0.09\}$ at $\lambda=0.002$ with all other parameters at their defaults (so $\ell>0$ throughout). Raising $\mu_B$ strengthens the resignation incentive through both channels of Section~\ref{sec:qualitative}: it makes the benchmark harder to beat (lowering the continuation value) and raises $\ell$ (making delayed resignation more costly as the expected benchmark-scaled exit penalty grows faster over time). Figure~\ref{fig:voluntaryExitUb} confirms that a distressed voluntary exit region emerges near $w=b$ once $\mu_B$ is sufficiently large: absent at $\mu_B=0.04$, appearing at $\mu_B=0.07$, and expanding at $\mu_B=0.09$.\footnote{In Figures~\ref{fig:voluntaryExitUb} and~\ref{fig:voluntaryExitUw}, white regions mark the computed voluntary exit set $\{v\le e^{-\delta(T-t)}g\}$. Because the red dashed frictionless benchmark omits the voluntary exit option, the gap between the red and black curves reflects both rebalancing costs and the option to resign.}

Fixing $\mu_B=0.09$ (the rightmost panel of Figure~\ref{fig:voluntaryExitUb}), we next turn to a more generous performance-based exit contract from the partial-payout family $g_\zeta(w)=u(b+\zeta(w-b))$ (Section~\ref{sec:model_exit}) with retention parameter $\zeta=0.95$, which imposes a $5\%$ early-exit forfeiture while keeping $g_{0.95}(b)=u(b)$. One might expect a higher exit payoff to enlarge the exit region uniformly. Surprisingly, Figure~\ref{fig:voluntaryExitUw} reveals the opposite near $w=b$: the distressed exit region \emph{shrinks}, while a new bounded exit region opens just above the gain--loss kink $w_{\mathrm{kink}}:=b+(1-b)/0.95\approx 1.026$. The middle value slices confirm this shift directly, as $v$ lifts above the exit obstacle near $w=b$ yet meets it over the upper region above $w_{\mathrm{kink}}$. Across the left and right columns, raising $\lambda$ from $0.002$ to $0.01$ widens both exit regions modestly because higher rebalancing costs reduce continuation value.

Proposition~\ref{prop:voluntary_exit}(c) explains why a more generous exit contract reshapes the exit region nonmonotonically. Because $g_{0.95}\ge u(b)$, switching to $g_{0.95}$ raises both the continuation profile $h^*$ and the value function $v$ (lifting $h^*$ from deeply negative values around $-1.1$ to roughly zero or positive). Under severe underperformance near $w=b$, this higher continuation value makes staying worthwhile for the prospect of future recovery or a better later exit. Once $w>w_{\mathrm{kink}}$, however, $g_{0.95}(w)$ turns positive with an infinite right derivative at $w_{\mathrm{kink}}$, creating a strong incentive to resign and lock in modest gains rather than risk slipping back below the benchmark. This mirrors the gain-realization motive in dynamic realization-utility models with S-shaped utility bursts \citep[e.g.,][]{ingersoll2013realization,dai2026dynamic}, where concavity in gains induces investors to lock in modest gains just above the reference point; unlike those models, however, resignation here ends tenure rather than resetting the reference point for continued trading, so the upper exit region remains bounded once continuing dominates.

Because Figures~\ref{fig:voluntaryExitUb} and~\ref{fig:voluntaryExitUw} show only the $t=0$ slice of the exit region, Table~\ref{tab:mc_exit} quantifies first-period employment outcomes under $\mathbb{P}$ at $\mu_B=0.09$ and $\iota=2.25$, including the full-payout limit $g=u$ ($\zeta=1$, where $w_{\mathrm{kink}}=1$ coincides with the reset point). Under the harsh contract $g\equiv u(b)$, forced liquidation never occurs ($0.00\%$): deeply underperforming managers resign preemptively late in the year ($\mathbb{E}[\eta\mid\mathrm{vol}<T]\approx 0.86$~yr), yielding first-period survival $\mathbb{P}(\mathrm{surv})$ of $59.6\%$ at $\lambda=0.002$ and $53.9\%$ at $\lambda=0.01$ (for $\pi_0=0.5$).\footnote{The gap between $\mathbb{P}(\mathrm{vol}<T)$ and $\mathbb{P}(\mathrm{vol}\le T)$ under $g\equiv u(b)$ reflects the $3.7$-day final step of the uniform $N_t=100$ grid: clustering $200$ time steps near $T$ reduces $\mathbb{P}(\mathrm{vol}=T)$ to $1.2\%$--$1.7\%$ while leaving $\mathbb{P}(\mathrm{surv})$ unchanged within $0.3$~pp, consistent with Proposition~\ref{prop:voluntary_exit}(b) (Online Appendix~OA.5.4).} Under partial-payout contracts, by contrast, virtually all early exits occur in the upper lock-in region $w\ge w_{\mathrm{kink}}$, and even a $5\%$ forfeiture ($g_{0.95}$ vs.\ $g=u$) roughly doubles both first-period survival ($17.9\%$--$18.8\%$ vs.\ $8.0\%$--$9.0\%$) and expected tenure ($0.33$--$0.36$~yr vs.\ $0.17$--$0.18$~yr at $\pi_0=0.5$).

Two contract-design insights follow. First, although the high exit rates ($81\%$--$92\%$) under $g_{0.95}$ and $g=u$ arise in an illustrative stress calibration without base management fees or career-switching costs (where $w_{\mathrm{kink}}\le 1.026$ lies just above $w_0=1$), they underscore why real-world fund contracts rely on substantial forfeiture, deferred vesting, or lock-up provisions: letting a loss-averse manager resign mid-year and collect nearly all accrued gains triggers pervasive early ``lock-in'' exit. Second, a full sweep over $\zeta\in[0,1]$ in Online Appendix~OA.5.4 shows that first-period survival is itself sharply nonmonotone in contract generosity: once $\max h^*$ turns positive between $\zeta=0.90$ and $0.95$, the upper exit region contracts sharply and first-period survival rebounds from $6.5\%$--$8.0\%$ ($\zeta\in\{0.85,0.90\}$) to $17.9\%$--$18.8\%$ at $\zeta=0.95$ before falling again at $\zeta=1$.

\begin{table}[htbp!]
\centering
\caption{First-period exit statistics from $w_0=1$, $\pi_0=0.5$ under $\mathbb{P}$ in the stress calibration $\mu_B=0.09$, $\iota=2.25$ (other parameters at defaults; $N=50{,}000$, $N_t=100$; simulation protocol in Appendix~\ref{sec:num_validation}). Brackets show $[\min,\max]$ across $\pi_0\in\{0.2,0.5,0.8\}$.}\label{tab:mc_exit}
\vspace{0.25em}
{\scriptsize\setlength{\tabcolsep}{3.5pt}
\begin{tabular}{llcccccc}
\toprule
$\lambda$ & Contract & $\mathbb{P}(\mathrm{vol}<T)$ & $\mathbb{P}(\mathrm{vol}\le T)$ {\tiny [rng $\pi_0$]} & $\mathbb{P}(\mathrm{liq})$ & $\mathbb{P}(\mathrm{surv})$ {\tiny [rng $\pi_0$]} & $\mathbb{E}[\tau{\wedge}\eta{\wedge}T]$ & $\mathbb{E}[\eta\mid\mathrm{vol}{<}T]$ \\
\midrule
$0.002$ & $g\equiv u(b)$ & $28.56\%$ & $40.38\%$ {\tiny $[40.2,41.0]$} & $0.00\%$ & $59.62\%$ {\tiny $[59.0,59.8]$} & $0.960$ & $0.859$ \\
 & $g_{0.95}$ ($w_{\mathrm{kink}}{\approx}1.026$) & $81.63\%$ & $81.63\%$ {\tiny $[79.9,81.8]$} & $0.50\%$ & $17.87\%$ {\tiny $[17.7,19.7]$} & $0.331$ & $0.181$ \\
 & $g=u$ ($w_{\mathrm{kink}}{=}1.000$) & $90.93\%$ & $90.93\%$ {\tiny $[89.6,92.2]$} & $0.06\%$ & $9.00\%$ {\tiny $[7.8,10.3]$} & $0.177$ & $0.095$ \\
\midrule
$0.01$ & $g\equiv u(b)$ & $30.21\%$ & $46.15\%$ {\tiny $[45.6,48.3]$} & $0.00\%$ & $53.85\%$ {\tiny $[51.7,54.4]$} & $0.960$ & $0.869$ \\
 & $g_{0.95}$ ($w_{\mathrm{kink}}{\approx}1.026$) & $80.73\%$ & $80.73\%$ {\tiny $[76.7,81.9]$} & $0.52\%$ & $18.76\%$ {\tiny $[17.4,23.0]$} & $0.357$ & $0.204$ \\
 & $g=u$ ($w_{\mathrm{kink}}{=}1.000$) & $91.88\%$ & $91.88\%$ {\tiny $[89.9,92.6]$} & $0.10\%$ & $8.02\%$ {\tiny $[7.3,9.8]$} & $0.169$ & $0.095$ \\
\bottomrule
\end{tabular}}
\end{table}

\FloatBarrier
\section{Conclusion}\label{sec:conclusion}
We studied an infinite-horizon fund management problem combining periodic nonconcave benchmark evaluation, two-sided portfolio bounds, superlinear rebalancing costs, performance-induced liquidation, and voluntary exit. Because portfolio weights cannot be reset costlessly at evaluation dates, the continuation value is an endogenous function $h^*\in C([0,1])$ rather than a scalar. We established existence and uniqueness by combining a contraction fixed point with a local classification of degenerate liquidation boundaries and a global constrained viscosity comparison principle. We also characterized pre-evaluation behavior into three regimes linking anticipatory positioning toward the preferred next-period starting weight $\Pi^*$ with early resignation when the expected exit penalty grows over time.

Economically, rebalancing costs slow and weaken underperformance-induced risk shifting while linking consecutive evaluation dates through portfolio inheritance, which explains why higher costs have no fixed sign on target risk exposure when the fund is ahead. Our free-reset counterfactual and three-way decomposition show that portfolio inheritance reverses the sign of the hurdle effect across both large-wealth states and moderate ($10\%$--$25\%$) gains. Finally, making a resignation contract more generous raises managerial value yet alters early exit and first-period survival nonmonotonically through competing payout and continuation-value channels, underscoring the role of forfeiture or lock-up provisions in deterring early ``lock-in'' exit.

Several directions remain for future work, including determining whether cash monotonicity can fail for the endogenous fixed point $h^*$ itself, developing provably monotone numerical schemes for degenerate benchmarks, and extending portfolio inheritance to multiple risky assets or stochastic investment opportunities.

\FloatBarrier
\bibliographystyle{plainnat}
\bibliography{refs}

\begin{thebibliography}{43}
\providecommand{\natexlab}[1]{#1}
\providecommand{\url}[1]{\texttt{#1}}
\expandafter\ifx\csname urlstyle\endcsname\relax
  \providecommand{\doi}[1]{doi: #1}\else
  \providecommand{\doi}{doi: \begingroup \urlstyle{rm}\Url}\fi

\bibitem[Almazan et~al.(2004)Almazan, Brown, Carlson, and
  Chapman]{almazan2004why}
Andres Almazan, Keith~C Brown, Murray Carlson, and David~A Chapman.
\newblock Why constrain your mutual fund manager?
\newblock \emph{Journal of Financial Economics}, 73\penalty0 (2):\penalty0
  289--321, 2004.

\bibitem[Andrews and Gadgil(2024)]{andrews2024and}
Spencer Andrews and Salil Gadgil.
\newblock The who and how of hedge fund risk shifting.
\newblock \emph{Available at SSRN 5007092}, 2024.

\bibitem[Barles and Souganidis(1991)]{barles1991convergence}
Guy Barles and Panagiotis~E Souganidis.
\newblock Convergence of approximation schemes for fully nonlinear second order
  equations.
\newblock \emph{Asymptotic Analysis}, 4\penalty0 (3):\penalty0 271--283, 1991.

\bibitem[Basak and Makarov(2014)]{basak2014strategic}
Suleyman Basak and Dmitry Makarov.
\newblock Strategic asset allocation in money management.
\newblock \emph{The Journal of Finance}, 69\penalty0 (1):\penalty0 179--217,
  2014.

\bibitem[Bertsekas and Shreve(1978)]{BS}
Dimitri~P. Bertsekas and Steven~E. Shreve.
\newblock \emph{Stochastic Optimal Control: The Discrete-Time Case}.
\newblock Academic Press, 1978.

\bibitem[Bian et~al.(2019)Bian, Chen, and Xu]{bian2019utility}
Baojun Bian, Xinfu Chen, and Zuo~Quan Xu.
\newblock Utility maximization under trading constraints with discontinuous
  utility.
\newblock \emph{SIAM Journal on Financial Mathematics}, 10\penalty0
  (1):\penalty0 243--260, 2019.

\bibitem[Bouchard and Nutz(2012)]{bouchard2012weak}
Bruno Bouchard and Marcel Nutz.
\newblock Weak dynamic programming for generalized state constraints.
\newblock \emph{SIAM Journal on Control and Optimization}, 50\penalty0
  (6):\penalty0 3344--3373, 2012.

\bibitem[Browne(1999)]{browne1999reaching}
Sid Browne.
\newblock Reaching goals by a deadline: Digital options and continuous-time
  active portfolio management.
\newblock \emph{Advances in Applied Probability}, 31\penalty0 (2):\penalty0
  551--577, 1999.

\bibitem[Cay{\'e} et~al.(2020)Cay{\'e}, Herdegen, and
  Muhle-Karbe]{caye2020trading}
Thomas Cay{\'e}, Martin Herdegen, and Johannes Muhle-Karbe.
\newblock Trading with small nonlinear price impact.
\newblock \emph{The Annals of Applied Probability}, 30\penalty0 (2):\penalty0
  706--746, 2020.

\bibitem[Claisse et~al.(2016)Claisse, Talay, and Tan]{CTT}
Julien Claisse, Denis Talay, and Xiaolu Tan.
\newblock A pseudo-{Markov} property for controlled diffusion processes.
\newblock \emph{SIAM Journal on Control and Optimization}, 54\penalty0
  (2):\penalty0 1017--1029, 2016.

\bibitem[Clift and Forsyth(2008)]{clift2008numerical}
Simon~S Clift and Peter~A Forsyth.
\newblock Numerical solution of two asset jump diffusion models for option
  valuation.
\newblock \emph{Applied Numerical Mathematics}, 58\penalty0 (6):\penalty0
  743--782, 2008.

\bibitem[Crandall et~al.(1992)Crandall, Ishii, and Lions]{crandall1992user}
Michael~G Crandall, Hitoshi Ishii, and Pierre-Louis Lions.
\newblock User's guide to viscosity solutions of second order partial
  differential equations.
\newblock \emph{Bulletin of the American Mathematical Society}, 27\penalty0
  (1):\penalty0 1--67, 1992.

\bibitem[Dai and Zhong(2010)]{dai2010penalty}
Min Dai and Yifei Zhong.
\newblock Penalty methods for continuous-time portfolio selection with
  proportional transaction costs.
\newblock \emph{Journal of Computational Finance}, 13\penalty0 (3):\penalty0
  1--31, 2010.

\bibitem[Dai et~al.(2011)Dai, Jin, and Liu]{dai2011illiquidity}
Min Dai, Hanqing Jin, and Hong Liu.
\newblock Illiquidity, position limits, and optimal investment for mutual
  funds.
\newblock \emph{Journal of Economic Theory}, 146\penalty0 (4):\penalty0
  1598--1630, 2011.

\bibitem[Dai et~al.(2019)Dai, Goncalves-Pinto, and Xu]{dai2019illiquidity}
Min Dai, Luis Goncalves-Pinto, and Jing Xu.
\newblock How does illiquidity affect delegated portfolio choice?
\newblock \emph{Journal of Financial and Quantitative Analysis}, 54\penalty0
  (2):\penalty0 539--585, 2019.

\bibitem[Dai et~al.(2022)Dai, Kou, Qian, and Wan]{dai2022nonconcave}
Min Dai, Steven Kou, Shuaijie Qian, and Xiangwei Wan.
\newblock Nonconcave utility maximization with portfolio bounds.
\newblock \emph{Management Science}, 68\penalty0 (11):\penalty0 8368--8385,
  2022.

\bibitem[Dai et~al.(2023)Dai, Kou, Soner, and Yang]{dai2023leveraged}
Min Dai, Steven Kou, H~Mete Soner, and Chen Yang.
\newblock Leveraged exchange-traded funds with market closure and frictions.
\newblock \emph{Management Science}, 69\penalty0 (4):\penalty0 2517--2535,
  2023.

\bibitem[Dai et~al.(2026)Dai, Qin, and Wang]{dai2026dynamic}
Min Dai, Cong Qin, and Neng Wang.
\newblock Dynamic trading with realization utility.
\newblock \emph{The Journal of Finance}, 81\penalty0 (1):\penalty0 189--238,
  2026.

\bibitem[Dellacherie and Meyer(1978)]{DM}
Claude Dellacherie and Paul-Andr{\'e} Meyer.
\newblock \emph{Probabilities and Potential}.
\newblock North-Holland, 1978.

\bibitem[{El Karoui} and Tan(2024)]{EKT}
Nicole {El Karoui} and Xiaolu Tan.
\newblock Capacities, measurable selection and dynamic programming, {Part II}:
  Application in stochastic control problems.
\newblock \emph{arXiv preprint arXiv:1310.3364 (revised 2024)}, 2024.

\bibitem[{El Karoui} et~al.(1987){El Karoui}, {Huu Nguyen}, and
  Jeanblanc-Picqu{\'e}]{EKNPJ}
Nicole {El Karoui}, Du~{Huu Nguyen}, and Monique Jeanblanc-Picqu{\'e}.
\newblock Compactification methods in the control of degenerate diffusions:
  existence of an optimal control.
\newblock \emph{Stochastics}, 20\penalty0 (3):\penalty0 169--219, 1987.

\bibitem[Forsyth and Labahn(2007)]{forsyth2007numerical}
Peter~A Forsyth and George Labahn.
\newblock Numerical methods for controlled {Hamilton--Jacobi--Bellman} {PDEs}
  in finance.
\newblock \emph{Journal of Computational Finance}, 11\penalty0 (2):\penalty0
  1--43, 2007.

\bibitem[G{\^a}rleanu and Pedersen(2013)]{garleanu2013dynamic}
Nicolae G{\^a}rleanu and Lasse~Heje Pedersen.
\newblock Dynamic trading with predictable returns and transaction costs.
\newblock \emph{The Journal of Finance}, 68\penalty0 (6):\penalty0 2309--2340,
  2013.

\bibitem[Guasoni and Ob{\l}{\'o}j(2016)]{guasoni2016incentives}
Paolo Guasoni and Jan Ob{\l}{\'o}j.
\newblock The incentives of hedge fund fees and high-water marks.
\newblock \emph{Mathematical Finance}, 26\penalty0 (2):\penalty0 269--295,
  2016.

\bibitem[Guasoni and Weber(2017)]{guasoni2017dynamic}
Paolo Guasoni and Marko~Hans Weber.
\newblock Dynamic trading volume.
\newblock \emph{Mathematical Finance}, 27\penalty0 (2):\penalty0 313--349,
  2017.

\bibitem[Guasoni and Weber(2020)]{guasoni2020nonlinear}
Paolo Guasoni and Marko~Hans Weber.
\newblock Nonlinear price impact and portfolio choice.
\newblock \emph{Mathematical Finance}, 30\penalty0 (2):\penalty0 341--376,
  2020.

\bibitem[Haussmann and Lepeltier(1990)]{HL}
Ulrich~G. Haussmann and Jean-Pierre Lepeltier.
\newblock On the existence of optimal controls.
\newblock \emph{SIAM Journal on Control and Optimization}, 28\penalty0
  (4):\penalty0 851--902, 1990.

\bibitem[He and Kou(2018)]{he2018profit}
Xue~Dong He and Steven Kou.
\newblock Profit sharing in hedge funds.
\newblock \emph{Mathematical Finance}, 28\penalty0 (1):\penalty0 50--81, 2018.

\bibitem[Hodder and Jackwerth(2007)]{hodder2007incentive}
James~E Hodder and Jens~Carsten Jackwerth.
\newblock Incentive contracts and hedge fund management.
\newblock \emph{Journal of Financial and Quantitative Analysis}, 42\penalty0
  (4):\penalty0 811--826, 2007.

\bibitem[H{\"o}rmander(1967)]{Hormander}
Lars H{\"o}rmander.
\newblock Hypoelliptic second order differential equations.
\newblock \emph{Acta Mathematica}, 119:\penalty0 147--171, 1967.

\bibitem[Ingersoll and Jin(2013)]{ingersoll2013realization}
Jonathan~E Ingersoll and Lawrence~J Jin.
\newblock Realization utility with reference-dependent preferences.
\newblock \emph{Review of Financial Studies}, 26:\penalty0 723--767, 2013.

\bibitem[Keppo et~al.(2021)Keppo, Reppen, and Soner]{keppo2021discrete}
Jussi Keppo, A~Max Reppen, and H~Mete Soner.
\newblock Discrete dividend payments in continuous time.
\newblock \emph{Mathematics of Operations Research}, 46\penalty0 (3):\penalty0
  895--911, 2021.

\bibitem[Kruk et~al.(2007)Kruk, Lehoczky, Ramanan, and Shreve]{KLRS}
{\L}ukasz Kruk, John Lehoczky, Kavita Ramanan, and Steven Shreve.
\newblock An explicit formula for the {Skorokhod} map on $[0,a]$.
\newblock \emph{The Annals of Probability}, 35\penalty0 (5):\penalty0
  1740--1768, 2007.

\bibitem[Moreau et~al.(2017)Moreau, Muhle-Karbe, and Soner]{moreau2017trading}
Ludovic Moreau, Johannes Muhle-Karbe, and H~Mete Soner.
\newblock Trading with small price impact.
\newblock \emph{Mathematical Finance}, 27\penalty0 (2):\penalty0 350--400,
  2017.

\bibitem[Nualart(2006)]{Nu}
David Nualart.
\newblock \emph{The {Malliavin} Calculus and Related Topics}.
\newblock Springer, 2nd edition, 2006.

\bibitem[{\O}ksendal and Sulem(2005)]{oksendal2005applied}
Bernt {\O}ksendal and Agnes Sulem.
\newblock \emph{Applied Stochastic Control of Jump Diffusions}.
\newblock Springer, 2005.

\bibitem[Panageas and Westerfield(2009)]{panageas2009high}
Stavros Panageas and Mark~M Westerfield.
\newblock High-water marks: High risk appetites? convex compensation, long
  horizons, and portfolio choice.
\newblock \emph{The Journal of Finance}, 64\penalty0 (1):\penalty0 1--36, 2009.

\bibitem[Qian and Yang(2026)]{qian2026nonconcave}
Shuaijie Qian and Chen Yang.
\newblock Nonconcave utility maximization with transaction costs.
\newblock \emph{SIAM Journal on Financial Mathematics}, 17\penalty0
  (2):\penalty0 406--449, 2026.

\bibitem[Qin et~al.(2026)Qin, Yang, and Zheng]{qin2025periodic}
Cong Qin, Chen Yang, and Harry Zheng.
\newblock Portfolio choice under periodic evaluation and nonconcave utility.
\newblock \emph{Available at SSRN 5305617 (revised November 2026)}, 2026.

\bibitem[Soner(1986)]{soner1986optimal}
H~Mete Soner.
\newblock Optimal control with state-space constraint {I}.
\newblock \emph{SIAM Journal on Control and Optimization}, 24\penalty0
  (3):\penalty0 552--561, 1986.

\bibitem[Tse and Zheng(2023)]{tse2023portfolio}
Alex~SL Tse and Harry Zheng.
\newblock Portfolio selection, periodic evaluations and risk taking.
\newblock \emph{Operations Research}, 71\penalty0 (6):\penalty0 2078--2091,
  2023.

\bibitem[Walker and Ni(2011)]{walker2011anderson}
Homer~F Walker and Peng Ni.
\newblock Anderson acceleration for fixed-point iterations.
\newblock \emph{SIAM Journal on Numerical Analysis}, 49\penalty0 (4):\penalty0
  1715--1735, 2011.

\bibitem[Wang et~al.(2024)Wang, Yan, and Yu]{wang2024optimal}
Wenyuan Wang, Kaixin Yan, and Xiang Yu.
\newblock Optimal portfolio under ratio-type periodic evaluation in incomplete
  markets with stochastic factors.
\newblock \emph{arXiv preprint arXiv:2401.14672}, 2024.

\end{thebibliography}

\clearpage
\appendix
\numberwithin{theorem}{section}
\numberwithin{proposition}{section}
\numberwithin{lemma}{section}
\numberwithin{definition}{section}
\numberwithin{remark}{section}
\numberwithin{corollary}{section}
\numberwithin{algorithm}{section}
\numberwithin{equation}{section}

\begin{center}
\Large\bf Appendices
\end{center}

\section{Proofs of the Main Results}\label{sec:main_proofs}

\subsection{Proof Roadmap and Auxiliary Results}
We combine comparison and contraction using the estimates and dynamic programming principle of Online Appendix~OA.1--OA.4.

\paragraph{Proof ideas for one-period continuity (Theorems~OA.1--OA.2).}
\leavevmode Strict survival is open under uniform convergence, so control transfer gives lower semicontinuity (Lemma~OA.3). For upper semicontinuity, limiting paths may touch $b$. Lemmas~OA.12 and OA.8(a) control the error under Assumption~\ref{ass:UR}. In general, Theorem~OA.1 permits contact under relaxed controls and recovers the original value by a measure change, hypoellipticity and a vanishing-cost round-trip perturbation near a hedging endpoint (Lemmas~OA.6--OA.11).

\subsection{Reduced Dynamics and Measure Change}\label{sec:state_hjb_deriv}
For $R=\theta S$, summing $dR=\theta\,dS+\varphi W\,dt$ and $d(W-R)=r(W-R)\,dt-\widetilde S\,d\theta$ gives \eqref{eqn:dW}. Since $d[R,W]=d[W,W]$, It\^o's formula for $R/W$ yields \eqref{eqn:dpi}. At $\pi=0,1$ the diffusion vanishes, so the drift must point inward or vanish.

For $L_s=\exp\{\beta\sigma_B(\mathcal Z_s^B-\mathcal Z_t^B)-\tfrac12\beta^2\sigma_B^2(s-t)\}$, \eqref{eqn:B} gives
\begin{align}\label{eqn:CM}
e^{-\delta(s-t)}\left(\frac{B_s}{B_t}\right)^\beta = L_s e^{-\tilde{\delta}(s-t)},
\qquad \tilde{\delta} = \delta - \beta\mu_B + \tfrac{1}{2}\beta(1-\beta)\sigma_B^2.
\end{align}
Apply \eqref{eqn:CM} at $\xi\wedge T$ before any reset, discounting to the payment date $T$. This gives \eqref{eqn:ScaledDPE} under $d\widetilde{\mathbb P}=L_T\,d\mathbb P$. By Girsanov, $d(\mathcal Z,\mathcal Z^B)=d(\widetilde{\mathcal Z},\widetilde{\mathcal Z}^B)+\beta\sigma_B(\rho,1)\,ds$, with correlation unchanged. It\^o's formula and \eqref{eqn:dpi} yield
\begin{align*}
\frac{dw_s}{w_s}&=\big[D(\pi_s)-\lambda|\varphi_s|^{1+\alpha}\big]\,ds+\sigma\pi_s\,d\widetilde{\mathcal{Z}}_s-\sigma_B\,d\widetilde{\mathcal{Z}}_s^B,\\
d\pi_s&=\big[K(\pi_s)+\varphi_s+\lambda\pi_s|\varphi_s|^{1+\alpha}\big]\,ds+\sigma\pi_s(1-\pi_s)\,d\widetilde{\mathcal{Z}}_s,
\end{align*}
where $D,K$ are as in Section~\ref{sec:dpp}. The covariation of $w$ and $\pi$ gives the mixed term in $\mathcal L^\varphi$.

\subsection{Global Lower-Semicontinuous Comparison Principle}\label{sec:comp_proof}
Use subscript $\log$ for domains in $x=\log w$, with $x_b=\log b$. The drift $\widehat{\boldsymbol\mu}=(a,k)^\top$ and the rows $\mathbf s^\top,(\varsigma,0)$ of $\widehat\Sigma$ are given by
\begin{align*}
a(\pi,\varphi) &= D(\pi) - \lambda|\varphi|^{1+\alpha} - \tfrac{1}{2}\sigma_w^2(\pi), &
\mathbf{s}(\pi) &= \big(\sigma\pi-\rho\sigma_B,\;-\sigma_B\sqrt{1-\rho^2}\big)^\top,\\
k(\pi,\varphi) &= K(\pi) + \varphi + \lambda\pi|\varphi|^{1+\alpha}, &
\varsigma(\pi) &= \sigma\pi(1-\pi).
\end{align*}
The coefficients are independent of $x$ and uniformly bounded and Lipschitz in $\pi$. Set $A=\sup|a|$, $\bar\sigma=\max\sigma_w$ and $\widehat O(x,t)=O(\max\{e^x,b\},t)$. Define
\begin{align*}
\widehat{H}(\pi,\mathbf{p},X) := \sup_{|\varphi|\le M}\left\{\widehat{\boldsymbol{\mu}}(\pi,\varphi)\cdot\mathbf{p} + \tfrac{1}{2}\operatorname{tr}\!\big(\widehat{\Sigma}(\pi)\widehat{\Sigma}(\pi)^\top X\big)\right\}.
\end{align*}

\begin{definition}[Portfolio-Boundary Accessibility and Generalized Solution Class]\label{def:gen_class}
\leavevmode
\begin{enumerate}[label=(\arabic*),nosep]
\item An l.s.c.\ $f$ on $Q$ satisfies \emph{portfolio-boundary accessibility} \textup{(PA)} if each $z=(w,p,t)$ with $p\in\{0,1\}$ admits $z_j=(w_j,p_j,t+s_j)\in Q^\circ$ tending to $z$ with $s_j\downarrow0$, $p_j=p+(1-2p)c_zs_j+o(s_j)$ for some $c_z>0$, and $f(z_j)\to f(z)$. Continuity suffices.
\item Let $\mathcal G$ comprise the finite l.s.c.\ functions $f$ on $Q$ satisfying (i)--(iv), with $\star$ above or below denoting the upper or lower spatial envelope.
\begin{enumerate}[label=(\roman*),itemsep=1pt,topsep=2pt]
\item $|f|\le C(1+w^m)$ for some $C,m>0$, $f\ge O$, and $\tilde h=f(1/\kappa,\cdot,0)$ is bounded.
\item $\overline f(z)=\limsup_{Q\ni z'\to z}f(z')$ is a viscosity subsolution of \eqref{eq:hjb_2d} on $\overline Q$.
\item $f$ is a viscosity supersolution of \eqref{eq:hjb_2d} on $Q^\circ$ and satisfies \textup{(PA)}.
\item At $T$ the joint upper limit of $f$ from $Q$ is at most $\Gamma^{\tilde h,\star}$ for $w\ge b$, and its joint lower limit is at least $\Gamma^{\tilde h}_\star$ for $w>b$.
\end{enumerate}
\end{enumerate}
\end{definition}

\begin{theorem}[Global comparison without nondegeneracy]\label{thm:comp}
Let $\mathcal U,\mathcal V$ be finite l.s.c.\ functions on $\mathcal Q_{\log}$ and $\widehat G$ continuous on $[x_b,\infty)\times[0,1]$, all of polynomial growth in $e^x$. Assume the following.
\begin{enumerate}[label=(\alph*),nosep]
\item The upper envelope $\overline{\mathcal U}$ from $\mathcal Q_{\log}$ satisfies, in the viscosity sense on $\overline{\mathcal Q}_{\log}$,
\begin{align}\label{eqn:gen_sub}
\min\big\{-\phi_t + \tilde{\delta}\overline{\mathcal{U}} - \widehat{H}(\pi,\nabla\phi,\nabla^2\phi),\; \overline{\mathcal{U}} - \widehat{O}\big\} \le 0.
\end{align}
\item $\mathcal V$ dominates $\widehat O$, satisfies \textup{(PA)} and is a supersolution on $\mathcal Q_{\log}^\circ$.
\item At $T$ the joint upper limit of $\mathcal U$ is at most $\widehat G$ for $x\ge x_b$, and the joint lower limit of $\mathcal V$ is at least $\widehat G$ for $x>x_b$.
\end{enumerate}
Then $\mathcal{U}\le \mathcal{V}$ on $\mathcal{Q}_{\log}$.
\end{theorem}

\begin{remark}[Scope of the Comparison Principle]\label{rem:comp_class}
In Theorem~\ref{thm:comp}, lower semicontinuity allows removing the wealth shift at the end of the proof, while property~\textup{(PA)} allows testing $\mathcal V$ at interior portfolio weights near the endpoints $\pi\in\{0,1\}$.
\end{remark}

\begin{proof}
Multiplying both functions and the data by $e^{ct}$ replaces $\tilde\delta$ by $\tilde\delta+c$ and preserves \textup{(PA)}. We may thus assume $\tilde\delta>0$.

\emph{Step 1. Shift the supersolution.}
For $0<\epsilon<1$, set $\mathcal V^\epsilon(x,\pi,t)=\mathcal V(x+\epsilon,\pi,t)$ on $x>x_b-\epsilon$. The coefficients are translation invariant and $\widehat O$ is nondecreasing. Thus $\mathcal V^\epsilon$ dominates $\widehat O$, inherits \textup{(PA)} and remains a supersolution at interior weights, now including $x=x_b$.

Choose $\bar m>0$ above both growth exponents. For $K_0>1+A\bar m+\tfrac12\bar\sigma^2\bar m^2$, the barrier $\psi=e^{\bar m x+K_0(T-t)}$ satisfies $-\psi_t+\tilde\delta\psi-\widehat H(\pi,\nabla\psi,\nabla^2\psi)\ge\psi\ge b^{\bar m}$. Given $\epsilon_2>0$, choose $R$ so that $\overline{\mathcal U}-\epsilon_2\psi<\mathcal V^\epsilon$ for $x>R$ uniformly in $\epsilon$. Set
\[
 k_\epsilon=\max_{[x_b,R+1]\times[0,1]}|\widehat G(x+\epsilon,\pi)-\widehat G(x,\pi)|,
 \qquad \mathcal W=\overline{\mathcal U}-\epsilon_2\psi-k_\epsilon .
\]
Where $\mathcal W>\widehat O$, sublinearity of $\widehat H$ bounds the differential term of \eqref{eqn:gen_sub} by $-\epsilon_2 b^{\bar m}$. The correction $k_\epsilon$ rules out a positive limiting gap at $T$. Thus if $\theta=\sup_{\overline{\mathcal Q}_{\log}}(\mathcal W-\mathcal V^\epsilon)>0$, it is attained at $\bar z=(\bar x,\bar\pi,\bar t)$ with $\bar x\le R$ and $\bar t<T$.

\emph{Step 2. Double the variables.}
Fix $\epsilon_1>0$. At a portfolio endpoint take the sequence $\bar z+\ell_j$ from \textup{(PA)} for $\mathcal V^\epsilon$ and set $r_j=|\ell_{j,\pi}|$, $N_j=\epsilon_1^2/r_j^2$. Otherwise take $\ell_j=0$ and $N_j=j$. On compact relative neighborhoods of $\bar z$ in the two domains, maximize
\[
 \mathcal W(z)-\mathcal V^\epsilon(z')-\tfrac12N_j|z'-z-\ell_j|^2-|z-\bar z|^4 .
\]
Comparison with $(\bar z,\bar z+\ell_j)$, semicontinuity and the quartic penalty force the maximizers $z_j,z'_j$ to converge to $\bar z$, with $\mathcal W(z_j)-\mathcal V^\epsilon(z'_j)\to\theta$ and $\sqrt{N_j}|z'_j-z_j-\ell_j|\to0$. At an endpoint $\pi'_j-\pi_j=\ell_{j,\pi}+o(r_j)$ points inward. Thus $\pi'_j\in(0,1)$ eventually and $\sqrt{N_j}|\pi'_j-\pi_j|\le\epsilon_1+o(1)$ in either case.

\emph{Step 3. Compare the viscosity inequalities.}
Apply the theorem of sums \citep[Theorem~3.2 and Remark~8.1]{crandall1992user} in $(x,\pi,t)$ relative to the domains, including $t=0$. Dropping second derivatives involving time gives closed parabolic jets $(q_j,\mathbf p_j,X_j)$ from above and $(q'_j,\mathbf p'_j,Y_j)$ from below. The penalties give $q_j-q'_j=o(1)$, $\mathbf p_j-\mathbf p'_j=o(1)$, $|\mathbf p_j|=o(\sqrt{N_j})$, and
\begin{align*}
\begin{pmatrix} X_j & 0 \\ 0 & -Y_j \end{pmatrix}
\le 3N_j\begin{pmatrix} I_2 & -I_2 \\ -I_2 & I_2 \end{pmatrix} + o(1)I_4.
\end{align*}
Since $\mathcal V^\epsilon\ge\widehat O$, the gap forces $\mathcal W(z_j)>\widehat O(z_j)$ for large $j$. Subtract the viscosity inequalities. For a common Lipschitz constant $L$, the drift error is at most $L|\pi_j-\pi'_j||\mathbf p_j|+o(1)=o(1)$. Applying the matrix bound to the diffusion columns gives
\[
 \tilde\delta\theta
 \le-\epsilon_2 b^{\bar m}+
 \tfrac32\limsup_j N_j\|\widehat\Sigma(\pi_j)-\widehat\Sigma(\pi'_j)\|_F^2
 \le-\epsilon_2 b^{\bar m}+\tfrac32 L^2\epsilon_1^2 .
\]
Choosing $\epsilon_1$ sufficiently small gives a contradiction. Hence
\begin{align}\label{eqn:shiftcomp}
\overline{\mathcal{U}}(x,\pi,t) - \epsilon_2\psi(x,t) - k_\epsilon \le \mathcal{V}(x+\epsilon,\pi,t) \qquad\text{on }\overline{\mathcal{Q}}_{\log}.
\end{align}

\emph{Step 4. Remove the shift.}
Apply \eqref{eqn:shiftcomp} at $x-\epsilon>x_b$. Since $k_\epsilon\to0$, lower semicontinuity yields $\mathcal U(x,\pi,t)\le\mathcal V(x,\pi,t)+\epsilon_2\psi(x,t)$ as $\epsilon\downarrow0$. Let $\epsilon_2\downarrow0$ and undo the rescaling.
\end{proof}

\subsection{Direct Proofs of the Main Theoretical Results}\label{sec:direct_proofs}

\begin{proof}[Proof of Proposition~\ref{prop:contraction_dpp}]
\emph{(a)} Scaling $(W,B)$ by $k>0$ scales payoffs by $k^\beta$ without changing admissibility. Immediate exit gives $v\ge O\ge-\iota$. By Lemma~OA.1 and the growth of $u,g$, expected absolute payments are bounded by $C(B^\beta+B^{\beta-\alpha_+}W^{\alpha_+})$ initially and $CW_{T_{i-1}}^\beta$ conditionally at each reset. Since $e^{-\nu s}W_s^\beta$ is a nonnegative supermartingale by \eqref{eqn:dW}, the discounted tail has expected absolute sum at most $CW^\beta e^{-\delta T}\sum_{i\ge2}e^{-(\delta-\nu)(T_{i-1}-t)}$. Divide by $B^\beta$ and use $\delta>\nu$, $\beta\le\alpha_+$.

\emph{(b)} The objectives differ only on survival. By \eqref{eqn:CM}, $|J^{h_1}-J^{h_2}|\le e^{-\delta\Delta}\kappa^\beta B_t^{-\beta}\mathbb E_t[W_{T-}^\beta]\|h_1-h_2\|_\infty$. Apply the supermartingale bound and take suprema to obtain (b), with factor $q$ at reset. The same bound holds for bounded universally measurable (in particular upper-semianalytic) functions $h_1,h_2$. By Theorems~OA.1--OA.2, $\Phi$ preserves continuity.

\emph{(c)} By Proposition~OA.1 the infinite-horizon reset value is a bounded upper-semianalytic fixed point. By (b) it equals the continuous uniform limit $h^*=\lim_n\Phi^n(0)$. Now \eqref{eqn:DPE} gives $v=v^{h^*}$.
\end{proof}

\begin{proof}[Proof of Proposition~\ref{prop:deg_boundary}]
\emph{(a)} Write $p=\hat\pi$, $Z_s=\mathcal Z_{t+s}-\mathcal Z_t$ and $Z_s^*=\sup_{r\le s}|Z_r|$. For the dynamics continued from $(b,p)$ without liquidation, Lemma~OA.5 gives the pathwise expansion
\[
 \log(w_{t+s}/b)
 =d_p s-\lambda\int_t^{t+s}|\varphi_r|^{1+\alpha}\,dr
  +\tfrac12\sigma^2p(1-p)Z_s^2+R_s ,
 \qquad |R_s|\le C(sZ_s^*+s^2+|Z_s|^3).
\]
This local estimate is uniform over controls. For $0<p<1$, subtracting the divergence $p\log(p/\pi)+(1-p)\log((1-p)/(1-\pi))$ from $\log(w/b)$ cancels the Brownian term. Lemma~OA.5 uses a logistic transformation at the endpoints.

For $d_p<0$ the expansion is negative at arbitrarily small positive zeros of $Z$, since $R_s=o(s)$ almost surely. Choose one before $\epsilon$. By Lemma~OA.5 this holds for all controls on a random neighborhood of $(b,p)$ containing a ball of radius $r$ with probability tending to one as $r\downarrow0$. This proves the survival bound. Lemma~OA.4(b) gives the boundary limit.

\emph{(b)} Without trading, the weighted arithmetic--geometric mean inequality cancels the benchmark shock $p\sigma Z_s$ and gives the pre-reset bound
\begin{equation}\label{eqn:notrade_exact}
 \frac{w_{t+s}}{w_t}
 =\frac{(1-p)e^{rs}+p S_{t+s}/S_t}{B_{t+s}/B_t}
 \ge\frac{e^{(1-p)rs}(S_{t+s}/S_t)^p}{B_{t+s}/B_t}
 =e^{d_ps}\ge1 .
\end{equation}
To see why a joint limit can fail, take $\sigma_B=\mu_B=0$ and $h\equiv H>0$. At $\pi=0$, holding cash gives a limiting payoff $e^{-\delta\Delta}\{u(be^{r\Delta})+(\kappa be^{r\Delta})^\beta H\}>O(b,t)$. At each fixed $\pi>0$ the limit is $O(b,t)$ by \eqref{eqn:BC1}. A diagonal sequence with $\pi\downarrow0$ proves the claim.
\end{proof}

\begin{remark}[Inward Boundary Trading Speeds at Degenerate Points]\label{rem:inward_germs}
For $d_{\hat\pi}\ge0$, start at $(b,\hat\pi)$ and suspend liquidation. The initial speeds $a=\lim_{s\downarrow0}\varphi_{t+s}$ that keep $w\ge b$ and $\pi\in[0,1]$ for a positive random time form the set
\begin{align*}
\mathcal{A}_b(\hat{\pi})=\left\{a\in\mathcal{A}(\hat{\pi}):\lambda|a|^{1+\alpha}\le d_{\hat{\pi}}\right\}.
\end{align*}
Feasibility requires $a\in\mathcal A(\hat\pi)$. At Brownian zeros the expansion excludes $\lambda|a|^{1+\alpha}>d_{\hat\pi}$. If $\lambda|a|^{1+\alpha}<d_{\hat\pi}$, constant speed works locally. At equality take zero speed if $d_{\hat\pi}=0$. Otherwise choose $\varphi_{t+s}=a(1-s^\gamma)$, $0<\gamma<1/2$. The integrated drift net of costs is asymptotic to $\frac{(1+\alpha)d_{\hat\pi}}{1+\gamma}s^{1+\gamma}$, while $R_s=o(s^{1+\gamma})$ almost surely by the law of the iterated logarithm.
\end{remark}

\begin{lemma}[Corner Limiting Condition]\label{lem:corner}
Let $p_{\min}(w,\pi,t)=\inf_\varphi\widetilde{\mathbb P}_{t,w,\pi}(\tau\le T)$ over admissible controls. For $h\in C([0,1])$ and $\pi_0\in[0,1]$,
\begin{align}\label{eqn:corner}
\lim_{(w,\pi,t)\to(b+,\pi_0,T-)}\left\{v^{h}(w,\pi,t)-u(b)-[(\kappa b)^\beta h(\pi_0)]^+ \big(1-p_{\min}(w,\pi,t)\big)\right\}=0.
\end{align}
\end{lemma}

\begin{proof}[Proof of Lemma~\ref{lem:corner}]
For $z_n=(w_n,\pi_n,t_n)\to(b+,\pi_0,T-)$ partition paths into survival $\{T<\tau\wedge\eta\}$, liquidation $\{\tau\le\eta,\ \tau\le T\}$ and resignation $\{\eta<\tau,\ \eta\le T\}$. Lemma~OA.1 gives uniform convergence in probability of pre-reset paths to $(b,\pi_0)$ and uniform integrability of payoffs. As $g(b)=u(b)$, \eqref{eqn:ScaledDPE} yields
\[
 J^h(z_n;\varphi,\eta)=u(b)+(\kappa b)^\beta h(\pi_0)\,\widetilde{\mathbb P}_{z_n}(T<\tau\wedge\eta)+o(1)
\]
uniformly in $(\varphi,\eta)$. For $h(\pi_0)>0$ set $\eta=\infty$ and maximize survival. Otherwise resign immediately.
\end{proof}

\begin{corollary}[Explicit Corner Layer]\label{cor:corner}
Under Assumptions~\ref{ass:standing} and~\ref{ass:UR}, as $(w,\pi,t)\to(b+,\pi_0,T-)$,
\begin{align*}
p_{\min}(w,\pi,t) = 2\mathcal{N}\!\left(-\frac{\log(w/b)}{\sigma_w(\pi_0)\sqrt{T-t}}\right) + o(1),
\end{align*}
uniformly in $\pi_0$, where $\mathcal N$ is the standard normal cdf. Thus for continuous $h$, $v^h=\Psi^h+o(1)$ at the corner, with
\begin{align*}
\Psi^h(w,\pi,t) := u(b) + [(\kappa b)^\beta h(\pi)]^+\left(2\mathcal{N}\!\left(\frac{\log(w/b)}{\sigma_w(\pi)\sqrt{T-t}}\right)-1\right).
\end{align*}
The possible limits fill $[u(b),u(b)+[(\kappa b)^\beta h(\pi_0)]^+]$ as $\log(w/b)/\sqrt{T-t}$ varies.
\end{corollary}

\begin{proof}
Write $s=T-t$ and $X_r^s=s^{-1/2}\log(w_{t+sr}/b)$ for $0\le r\le1$, using $w_{T-}$ at $r=1$. Freezing $\mathbf s(\pi)$ at $\pi_0$ gives $Y_r^s=X_0^s+\sigma_w(\pi_0)Z_r$, where $Z$ is the rescaled Brownian motion projected onto $\mathbf s(\pi_0)/\sigma_w(\pi_0)$. Doob's inequality and Lemma~OA.1 yield
\[
 \sup_\varphi\widetilde{\mathbb E}_t\sup_{0\le r\le1}|X_r^s-Y_r^s|^2
 \le C(s+|\pi-\pi_0|^2).
\]
By reflection, $\min Y^s$ has the stated crossing probability and a density bounded by $\sqrt{2/\pi}/\sigma_*$. The crossing probabilities thus differ by at most $C(s+|\pi-\pi_0|^2)/\epsilon^2+C\epsilon$. Pass to the limit, then let $\epsilon\downarrow0$. Setting $\pi_0=\pi$ in the uniform estimate gives the profile by \eqref{eqn:corner}.
\end{proof}

\begin{proof}[Proof of Theorem~\ref{thm:main}]
\emph{Existence in part (b).}
For continuous $h$, $v^h$ is continuous by Theorems~OA.1--OA.2, satisfies \textup{(PA)} and dominates $O$. Lemma~OA.4(a) and Lemma~\ref{lem:corner} give the terminal bounds, including the upper bound at $b$.

At a lower contact in $Q^\circ$, trade at speed $a\in[-M,M]$ until leaving a small interior ball or reaching $t+s$. Proposition~OA.1 and It\^o's formula for the discounted test give $-\phi_t+\tilde\delta v^h-\mathcal L^a\phi\ge0$ after division by $s$ and passage to the limit, since the exit probability vanishes. This holds for every $a$.

Suppose an upper test $\phi$ for $\overline{v^h}$ at $z_0\in\overline Q$ violates \eqref{eqn:BC2}. Locally $\phi\ge\overline{v^h}$ and both $\phi-O$ and $-\phi_t+\tilde\delta\phi-H\phi$ exceed some $\eta_0>0$. Take $z_k\in Q$ with $z_k\to z_0$ and $v^h(z_k)\to\phi(z_0)$, and choose $1/k$-optimal pairs $(\varphi^k,\eta^k)$. Let $\theta_k$ be the first exit of the unabsorbed process from a small spatial ball about the contact point, capped at $t_k+s_0<T$. Set $\sigma_k=\theta_k\wedge\tau\wedge\eta^k$. Dynamic programming at $\theta_k$, It\^o's formula up to $\sigma_k$ and $g(b)=u(b)$ give
\begin{align*}
v^h(z_k)-k^{-1}\le \phi(z_k)-\eta_0 e^{-|\tilde{\delta}|T}\widetilde{\mathbb{E}}_{z_k}\!\left[(\sigma_k-t_k)+\mathbf{1}_{\{\tau\wedge\eta^k\le\theta_k\}}\right].
\end{align*}
For fixed small $s_0$ and large $k$, Lemma~OA.1 gives $\widetilde{\mathbb P}_{z_k}(\theta_k=t_k+s_0)\ge1/2$. On this event the bracket is at least $\min(s_0,1)$, a contradiction as $k\to\infty$. Proposition~\ref{prop:contraction_dpp} now gives $v=v^{h^*}\in\mathcal G$.

\emph{Uniqueness in part (b).}
For $f\in\mathcal G$ let $\tilde h=f(1/\kappa,\cdot,0)$ and $d=\|\tilde h-h^*\|_\infty$. Both spatial envelopes of $\Gamma^{\tilde h}$ lie between the continuous functions $\Gamma^{h^*-d}$ and $\Gamma^{h^*+d}$. Log coordinates preserve \textup{(PA)}, the viscosity inequalities and terminal bounds. Two applications of Theorem~\ref{thm:comp} give $v^{h^*-d}\le f\le v^{h^*+d}$. At reset, Proposition~\ref{prop:contraction_dpp}(b) yields $d\le qd$, so $d=0$ and $f=v$.

A continuous candidate in (b) must dominate $O$. Otherwise $f<O$ on some closed ball about $z_0$ in $Q^\circ$. Minimizing $f(z)+k|z-z_0|^2$ there for large $k$ yields an interior lower test contradicting the supersolution inequality. Continuity and the terminal bounds now give \textup{(PA)} and Definition~\ref{def:gen_class}(2)(iv), hence $f\in\mathcal G$.

\emph{Part (a).}
Under Assumption~\ref{ass:UR}, Lemma~OA.4(b) gives \eqref{eqn:BC1} everywhere on $w=b$ before $T$. There \eqref{eqn:BC1} forces the upper envelope of any candidate in (a) to equal $O$, so \eqref{eqn:BC2} holds. The corner condition \eqref{eqn:corner} gives the terminal upper bound, and (b) gives uniqueness.
\end{proof}

\begin{proposition}[Monotonicity and Cash Derivative]\label{prop:monotone}
\leavevmode
\begin{enumerate}[label=(\alph*),nosep]
\item If $h\ge 0$, then $w\mapsto v^h(w,\pi,t)$ is nondecreasing on $(b,\infty)$.
\item For $h=0$, adding cash at fixed risky holdings gives $v^0(w+d,\pi w/(w+d),t)\ge v^0(w,\pi,t)$ for $d\ge0$. Hence $wv^0_w-\pi v^0_\pi\ge0$ at interior differentiability points and $w\phi_w-\pi\phi_\pi\ge0$ for every smooth upper test $\phi$ at contact relative to the feasible domain.
\end{enumerate}
\end{proposition}

\begin{proof}[Proof of Proposition~\ref{prop:monotone}]
\emph{(a)} At fixed turnover, scaling wealth by $k>1$ preserves $\pi$ and gives $\tau'\ge\tau$. Taking $\eta'=\eta\wedge\tau$ weakly improves the payoff since $g(kb)\ge u(b)$ and $g,F^h$ are nondecreasing in $w$.

\emph{(b)} Add $D=d\,B_t$ in cash and follow the same share process. The wealth gap $A_s=W'_s-W_s$ satisfies
\[
 dA_s=\big[rA_s+\lambda|\dot\theta_s S_s|^{1+\alpha}
       (W_s^{-\alpha}-(W'_s)^{-\alpha})\big]\,ds .
\]
Comparison gives $A_s\ge De^{r(s-t)}$. Hence $|\varphi'_s|\le|\varphi_s|$, $0\le\pi'_s\le\pi_s$ and $\tau'\ge\tau$. The same stopping rule proves the claim for $h=0$. Differentiation along the cash increment at $d=0$ gives the derivative and upper-test inequalities.
\end{proof}

\paragraph{Counterexample for Remark~\ref{rem:cash_counterexample}.}
Take $g\equiv u(b)$, $\kappa=1$, $\alpha_+=1/2$, $\beta=0.3$, and $h(\pi)=10\pi\ge 0$.
At $w\pi=1$, $F^h=\sqrt{w-1}+10w^{-0.7}>g$ for $w>1$, yet falls from $7.15572$ to $7.13926$ as $w$ rises from $2$ to $2.01$. The terminal limit preserves this reversal just before $T$.

\begin{proof}[Proof of Proposition~\ref{prop:preeval}]
By Lemma~OA.4(a), $v(\cdot,\cdot,t)\to\Gamma^{h^*}$ uniformly on $\mathcal K\times[0,1]$. The strict inequality makes $\Pi^*$ the terminal maximizing set at each $w\in\mathcal K$. Thus any limit of $\pi_n\in\Pi(w_n,t_n)$ with $w_n\in\mathcal K$ and $t_n\uparrow T$ lies in $\Pi^*$ after passing to a subsequence with $w_n$ convergent. Compactness proves the claim.
\end{proof}

\begin{proof}[Proof of Corollary~\ref{cor:free_reset}]
Taking maxima is nonexpansive, so Proposition~\ref{prop:contraction_dpp}(b) gives contraction. By monotonicity, $\Upsilon(\bar h)\ge\max_\pi\Phi(h^*)(\pi)=\bar h$, hence $\Upsilon^n(\bar h)\uparrow c_{\mathrm{cf}}$. Monotonicity also orders the values.
\end{proof}

\begin{proof}[Proof of Proposition~\ref{prop:voluntary_exit}]
\emph{(a)} For $g\equiv c=u(b)$, let $\theta=(\tau\wedge\eta\wedge T)-t$. 
By \eqref{eqn:ScaledDPE},
\begin{align}\label{eqn:exit_id}
e^{\delta\Delta}J^h(\varphi,\eta)=\widetilde{\mathbb{E}}_t\!\left[c\,e^{\ell\theta}+e^{\ell\Delta}\big(F^h(w_{T-},\pi_{T-})-c\big)\mathbf{1}_{\{T<\tau\wedge\eta\}}\right].
\end{align}
Keep the trading strategy and defer voluntary exit until $T$. For $\ell\le0$ this weakly increases $ce^{\ell\theta}$, and choosing the better payoff on survival replaces the premium by its positive part. For $\ell<0$ waiting strictly improves on immediate resignation since $\theta>0$ almost surely.

\emph{(b)} For $\ell>0$ choose a relatively open $U\supset\mathcal K$ with compact closure in $\{w>b,F^h<c\}$. Let $S=\theta$ and $\rho_U$ be the elapsed time to exit $U$ ($+\infty$ if no exit by $T$). Since $c<0$ and $e^{\ell S}-1\ge\ell S$,
\begin{align*}
e^{\delta\Delta}J^h(\varphi,\eta)-c \le c\ell\,\widetilde{\mathbb{E}}_t[S] + e^{\ell\Delta}\,\widetilde{\mathbb{E}}_t\!\left[\big(F^h(w_{T-},\pi_{T-})-c\big)\mathbf{1}_{\{T<\tau\wedge\eta\}}\right].
\end{align*}
A positive surviving premium requires $\rho_U\le S$, an event measurable at $(t+\rho_U)\wedge T$ on which relative wealth is bounded at that time. Conditioning there and using Lemma~OA.1 with $(F^h-c)^+\le C(1+w^{\alpha_+})$ bounds the second term by $C\widetilde{\mathbb P}_t(\rho_U\le S)$.

In coordinates $Y=(\log w,\pi)$ the coefficients are bounded and $\mathcal K$ is a positive distance from $U^c$. Markov's inequality and the fourth-moment Burkholder--Davis--Gundy inequality give
\[
 \widetilde{\mathbb P}_t(\rho_U\le S)
 \le C_{\mathcal K}\widetilde{\mathbb E}_t\sup_{0\le r\le S}|Y_{t+r}-Y_t|^4
 \le C'_{\mathcal K}\widetilde{\mathbb E}_t[S^4+S^2]
 \le C''_{\mathcal K}\Delta\,\widetilde{\mathbb E}_t S .
\]
Consequently $e^{\delta\Delta}J^h-c\le(c\ell+C\Delta)\widetilde{\mathbb E}_t S$. The coefficient is strictly negative for small $\Delta$, uniformly over $\mathcal K$.
Since $w>b$, any delay with positive probability gives $\widetilde{\mathbb E}_t S>0$.

Cover $\{w>b,F^{h^*}<c\}$ by the relative interiors of countably many such $\mathcal K_m$. By path continuity, $\{\eta^*=T<\tau,F^{h^*}(X_{T-})<c\}$ lies in the union of $\mathcal F_r$-events $\{r<\tau\wedge\eta^*,X_r\in\mathcal K_m\}$ over $m$ and rational $r\in[t,T)$ with $T-r<\epsilon_{\mathcal K_m}$. Each is null, since otherwise resigning there at $r$ strictly improves the payoff. Equivalence transfers the result to $\mathbb P$. By \eqref{eqn:DPE} an infinite-horizon optimum must attain $v^{h^*}$ in the first period.

\emph{(c)} Monotonicity in $(g,h)$ gives $\Phi_{g_2}(h_{g_1}^*)\ge h_{g_1}^*$. Iteration and contraction yield $\Phi_{g_2}^n(h_{g_1}^*)\uparrow h_{g_2}^*$ and hence $v_{g_1}\le v_{g_2}$. Immediate exit at reset gives the lower bound. For $g=u$ and $\kappa\le1$, $g(1/\kappa)\ge0$, so Proposition~\ref{prop:monotone}(a) applies.
\end{proof}

\section{Numerical Method and Validation}\label{appendix:numerical}

\subsection{Exact-Upwind Howard Policy-Iteration Scheme}\label{sec:num_overview}
Our default grid on $[b,w_{\max}]\times[0,1]\times[0,T]$ has $(N_w,N_\pi,N_t)=(1000,100,100)$ equally spaced nodes including endpoints, with $w_{\max}=10$ and $M=25$. Set $O_i^n=O(w_i,t_n)$ and $\mathcal A_{i,j}=\mathcal A(\pi_j)$. At $\pi=0,1$ the portfolio and mixed diffusion terms vanish. At $w_{\max}$ we impose $wv_{ww}+(1-\alpha_+)v_w=0$ by backward differences.

\begin{remark}[Numerical Boundary Condition at Degenerate Points]\label{rem:numBC}
In the terminal payoff of Algorithm~\ref{alg:periodic}, use $\chi_{i,j}=\mathbf1_{\{i>0\}}$ for continuation and \eqref{eqn:BC1} at regular liquidation nodes. If $\sigma_B=0$ and $r\ge\mu_B$, approximate the limit along $\pi=0$ as $w\downarrow b$ with $\chi_{0,0}=1$ and the interior equation at $(b,0)$ using $\mathcal A_b(0)$ (Remark~\ref{rem:inward_germs} and OA.5.1).
\end{remark}

We use first-order upwinding for drifts and centered pure second differences \citep{oksendal2005applied,clift2008numerical,dai2010penalty}. Denote the coefficient of $v_{ab}$ by $D_{ab}$ and set $\delta_{p,q}V=V_{i+p,j+q}+V_{i-p,j-q}-2V_{i,j}$. For $s=\operatorname{sgn}(D_{w\pi})\ne0$ the seven-point stencil uses
\[
 v_{w\pi}\ \approx\ \frac{s}{2\Delta w\,\Delta\pi}
 \big(\delta_{1,s}V-\delta_{1,0}V-\delta_{0,1}V\big).
\]
For the seven-point stencil to have nonnegative off-diagonal weights requires $|D_{w\pi}|/(2D_{\pi\pi})\le\Delta w/\Delta\pi\le2D_{ww}/|D_{w\pi}|$, whose lower bound diverges as $\pi\to0$ or $1$. Because global monotonicity in the sense of \cite{barles1991convergence} therefore fails near the portfolio boundaries, we validate accuracy through grid refinement and forward simulation in Section~\ref{sec:num_validation}.

At each time step $t_n$, we solve the unpenalized discrete variational inequality
\begin{align}\label{eqn:disc_vi}
\min\Big\{\tfrac{1}{\Delta t_n}(V^n_{i,j}-V^{n+1}_{i,j})-\max_{\varphi\in\mathcal{A}_{i,j}}\big((\mathcal{L}_h^\varphi-\tilde{\delta}I)V^n\big)_{i,j},\; V^n_{i,j}-O^n_i\Big\}=0
\end{align}
by Howard iteration with sparse LU solves \citep{forsyth2007numerical}. On each upwind sign combination, compare feasible endpoints, zero, drift roots and the interior maximizer \eqref{eqn:optimalTurnover} when applicable. Use the corresponding one-sided derivatives and evaluate the candidate only for $m_{\mathrm{c}}=w_iV_w-\pi_jV_\pi>0$ and $|V_\pi|<\lambda(1+\alpha)m_{\mathrm{c}}M^\alpha$. Algorithm~\ref{alg:periodic} uses Anderson acceleration for the reset \citep{walker2011anderson}.

\begin{algorithm}[htbp!]
\caption{Howard iteration with exact upwinding and Anderson acceleration}\label{alg:periodic}
\small\singlespacing
\begin{algorithmic}[1]
\Require Grids, $O^n$, $\varepsilon_{\mathrm{in}}=10^{-7}$, $\varepsilon_{\mathrm{out}}=10^{-4}$, $K_{\mathrm{in}}=80$, $K_{\mathrm{out}}=120$ and Anderson depth $3$.
\State Initialize $h^{(0)}$ (e.g., $0$)
\For{$m=0,1,\dots,K_{\mathrm{out}}-1$}
    \State $V^{N_t-1}_{i,j}\gets\max\{u(w_i)+(\kappa w_i)^\beta h^{(m)}(\pi_j)\chi_{i,j},\,g(w_i)\}$
    \For{$n=N_t-2,\dots,0$}
        \State $\Delta t_n\gets t_{n+1}-t_n$, $V^{n,0}\gets V^{n+1}$, $\mathcal{E}^{n,-1}\gets\emptyset$
        \For{$k=0,1,\dots,K_{\mathrm{in}}-1$}
            \State At all decision nodes, including stopping nodes, take $\varphi^{n,k}_{i,j}\in\arg\max_{a\in\mathcal A_{i,j}}(\mathcal L_h^a V^{n,k})_{i,j}$.
            \State Set $A^{n,k}_{i,j}\gets (V^{n,k}_{i,j}-V^{n+1}_{i,j})-\Delta t_n((\mathcal{L}_h^{\varphi^{n,k}}-\tilde{\delta}I)V^{n,k})_{i,j}$
            \State Set $\mathcal E^{n,k}\gets\{(i,j):V^{n,k}_{i,j}-O^n_i<A^{n,k}_{i,j}\}$ on decision nodes.
            \State Solve $[I-\Delta t_n(\mathbf L_h^{\varphi^{n,k}}-\tilde\delta I)]\mathbf V^{n,k+1}=\mathbf V^{n+1}$ with the boundary rows prescribed above and $V^{n,k+1}_{i,j}=O_i^n$ on $\mathcal E^{n,k}$.
            \If{$\|V^{n,k+1}-V^{n,k}\|_\infty\le\varepsilon_{\mathrm{in}}$ and $\mathcal{E}^{n,k}=\mathcal{E}^{n,k-1}$} \textbf{break} \EndIf
        \EndFor
        \State $V^n\gets V^{n,k+1}$, $\varphi^n\gets\varphi^{n,k}$
    \EndFor
    \State Store $V^{0,(m)}=V^0$ and interpolate linearly in $w$ at $1/\kappa$ to obtain $h_{\mathrm{new}}$.
    \State Set $h_{\mathrm{err}}=\|h_{\mathrm{new}}-h^{(m)}\|_\infty$.
    \State $v_{\mathrm{err}}\gets\|V^{0,(m)}-V^{0,(m-1)}\|_\infty$ (if $m\ge 1$, else $+\infty$)
    \If{$h_{\mathrm{err}}\le\varepsilon_{\mathrm{out}}$ and ($v_{\mathrm{err}}\le\varepsilon_{\mathrm{out}}$ or ($m=0$ and $h_{\mathrm{err}}\le 10^{-5}$))} \textbf{stop} \EndIf
    \State Set $h^{(m+1)}=h_{\mathrm{AA}}$ if $h_{\mathrm{err}}>\varepsilon_{\mathrm{out}}/2$ and $\|h_{\mathrm{AA}}-h^{(m)}\|_\infty\le3$, else use $h_{\mathrm{new}}$.
\EndFor
\end{algorithmic}
\end{algorithm}

We optimize at all $0<i<N_w-1$ and also at $(0,0)$ in the exceptional case of Remark~\ref{rem:numBC}. The frictionless solver uses implicit upwinding on a $3801\times401$ grid with relative tolerance $10^{-7}$. It compares the projected stationary point with both endpoints and upwinds at $b$ if liquidation is avoidable.

Whereas Algorithm~\ref{alg:periodic} updates $\mathcal{E}^{n,k}$ with zero tolerance, plots reconstruct \eqref{eqn:optimalTurnover} via centered differences for graphical display only and mask nodal stopping points with $V^n_{i,j}-O^n_i\le10^{-5}$ (above $\varepsilon_{\mathrm{in}}=10^{-7}$); the same nodal threshold identifies the $t=0$ exit boundaries $w_{\mathrm{dist}}$ and $[w_L,w_R]$ in Table~\ref{tab:grid_ref_compact} and Online Appendix~Table~OA.1. For Tables~\ref{tab:two_by_two} and~\ref{tab:counterfactual}, we interpolate speeds in $w$ at the nearest time node and omit stopping nodes. We take the largest downward zero crossing in $\pi$ by linear interpolation, or $1$ ($0$) for uniformly positive (negative) speeds. An all-stopping slice has no target. At all ten states in Table~\ref{tab:counterfactual}, the crossing $Z_\lambda(h^*)$ is unique, within $0.0034$ of a discrete maximizer and costs at most $5.6\times10^{-6}$ in value.

\subsection{Grid Refinement and Independent Validation}\label{sec:num_validation}
\begin{enumerate}[label=(\roman*),leftmargin=1.8em,itemsep=2pt,topsep=3pt]
\item \emph{Grid refinement and truncation.} Table~\ref{tab:grid_ref_compact} reports the centered profile error $\delta_c=\|h_N^c-h_{\rm ref}^c\|_\infty$ for $h^c=h^*-\max h^*$. In Case~I, grid refinement shifts the level of $h^*$ more than its shape; under the high hurdle, moving from $N_w=1000$ to the kink-aligned grid $(1084,100,100)$ ($\Delta w=1/114$, which places nodes directly on $w=1$ and $w_{\mathrm{kink}}=39/38$) changes the target at $(1.25,0.90)$ by $0.0004$. Doubling $w_{\max}$ from $10$ to $20$ at this spacing changes $h^*$ by at most $1.9\times10^{-14}$.
\item \emph{Forward Monte Carlo consistency.} Tables~\ref{tab:mc_exit} and~\ref{tab:val_compact} use substep liquidation checks and PDE-date resignation checks ($V^n-O^n\le10^{-4}$, slightly looser than the $10^{-5}$ nodal mask to allow for bilinear interpolation error). All six $g\equiv u(b)$ runs agree with the PDE within $2.44$ standard errors. For $g_{0.95}$ both gaps fall within two standard errors on the $(1084,100,400)$ grid or with $\max(0,V-O)\le10^{-4}$ tested every substep (Online Appendix~OA.5.5).
\item \emph{Discrete residuals.} All inner solves converged. The control loss $R^{\rm ctrl}$ relative to the discrete maximum and the absolute residual $|R^{\rm VI}|$ of \eqref{eqn:disc_vi} are below $10^{-7}$ (Table~\ref{tab:val_compact}).
\item \emph{Robustness to the speed cap.} The cap binds only outside the baseline, mostly at $t_n\ge0.91$ ($79\%$--$100\%$ of binding nodes). Raising $M$ from $25$ to $100$ barely affects initial targets or values ($\max|\Delta h^*|\le5.8\times10^{-9}$; Online Appendix~OA.5.5).
\end{enumerate}

Finally, the large-wealth comparisons in Section~\ref{sec:num_stoch} pertain to large \emph{finite} wealth. When $\beta<\alpha_+$, Proposition~\ref{prop:contraction_dpp}(b) gives $|v^{h^*}-v^0|/w^{\alpha_+}=O(w^{\beta-\alpha_+})\to 0$ as $w\to\infty$; thus the relative value effect of continuation vanishes asymptotically without implying policy convergence, and Proposition~\ref{prop:preeval} holds uniformly only on compact wealth sets. Additional robustness checks (constant and constant-mix benchmarks, square-root impact, and supplementary exit and validation diagnostics) appear in Online Appendix~OA.5.

\begin{table}[htbp!]
\centering\singlespacing\setlength{\abovecaptionskip}{3pt}\setlength{\belowcaptionskip}{1pt}\vspace{-0.4em}
\caption{Grid refinement at $\lambda=0.01$. The starred grid is the reference. In Cases I and II, the last row compares $w_{\max}=10$ and $20$ at fixed $\Delta w=1/114$.}\label{tab:grid_ref_compact}
\vspace{0.15em}
{\renewcommand{\arraystretch}{0.88}\setlength{\tabcolsep}{3.2pt}\resizebox{\textwidth}{!}{%
\begin{tabular}{lccccccc}
\toprule
Case / Grid $(N_w,N_\pi,N_t)$ & $\min h^*$ & $\max h^*$ & $\delta_c$ & Target 1 & Target 2 & Target 3 & Exit / Note \\
\midrule
\multicolumn{8}{l}{\footnotesize\emph{Case I ($\kappa=1.00$, $\mu_B=0.04$, $\iota=1.5$); Targets: $\pi^*(2,0)$, $\pi^*(5,0)$, $w_b(0.5)$}} \\
$(500,50,50)$ & $+0.2947$ & $+0.3371$ & $0.00190$ & $0.5498$ & $0.7145$ & $0.6036$ & $\Pi^*=0.633$ \\
$(750,75,75)$ & $+0.3771$ & $+0.4182$ & $0.00060$ & $0.5528$ & $0.7164$ & $0.6100$ & $\Pi^*=0.622$ \\
$\mathbf{(1000,100,100)^*}$ & $\mathbf{+0.4172}$ & $\mathbf{+0.4576}$ & $\mathbf{0}$ & $\mathbf{0.5543}$ & $\mathbf{0.7174}$ & $\mathbf{0.6117}$ & $\Pi^*=0.616$ \\
$(1084,100,100)$ / $(2224,100,100)_{w_{\max}=20}$ & $+0.4205$ & $+0.4609$ & $0.00003$ & $0.5544$ & $0.7174$ & $0.6118$ & $\max|\Delta h^*|=1.9\times 10^{-14}$ \\
\cmidrule(lr){1-8}
\multicolumn{8}{l}{\footnotesize\emph{High-hurdle ($\kappa=1.05$, $\mu_B=0.04$, $\iota=1.5$); Targets: $\pi^*(5,0)$, $\pi^*(1.25,0.80)$, $\pi^*(1.25,0.90)$}} \\
$(500,50,50)$ & $-0.6473$ & $-0.5687$ & $0.00119$ & $0.7835$ & $0.6012$ & $0.7946$ & $\Pi^*=1.000$ \\
$(750,75,75)$ & $-0.6367$ & $-0.5587$ & $0.00039$ & $0.7821$ & $0.6053$ & $0.8126$ & $\Pi^*=0.986$ \\
$\mathbf{(1000,100,100)^*}$ & $\mathbf{-0.6316}$ & $\mathbf{-0.5540}$ & $\mathbf{0}$ & $\mathbf{0.7779}$ & $\mathbf{0.6026}$ & $\mathbf{0.7959}$ & $\Pi^*=0.990$ \\
$(1084,100,100)$ {\tiny (kink-aligned)} & $-0.6313$ & $-0.5537$ & $0.00002$ & $0.7779$ & $0.6023$ & $0.7955$ & $\Pi^*=0.990$ \\
\cmidrule(lr){1-8}
\multicolumn{8}{l}{\footnotesize\emph{Case II ($g_{0.95}$, $\kappa=1.00$, $\mu_B=0.09$, $\iota=2.25$); Targets: $\pi^*(1.5,0)$, $w_{\mathrm{dist}}(0.2)$, $[w_L,w_R](0.2)$}} \\
$(500,50,50)$ & $-0.0750$ & $+0.0696$ & $0.00934$ & $0.3673$ & $0.5190$ & $[1.033,1.185]$ & $[1.033,1.166]_{0.5}$ \\
$(750,75,75)$ & $-0.0759$ & $+0.0739$ & $0.00414$ & $0.3630$ & $0.5254$ & $[1.033,1.185]$ & $[1.033,1.172]_{0.5}$ \\
$\mathbf{(1000,100,100)^*}$ & $\mathbf{-0.0762}$ & $\mathbf{+0.0777}$ & $\mathbf{0}$ & $\mathbf{0.3623}$ & $\mathbf{0.5285}$ & $\mathbf{[1.033,1.175]}$ & $[1.033,1.166]_{0.5}$ \\
$(1084,100,100)$ / $(2224,100,100)_{w_{\max}=20}$ & $-0.0792$ & $+0.0766$ & $0.00396$ & $0.3628$ & $0.5263$ & $[1.035,1.175]$ & $\max|\Delta h^*|=1.5\times 10^{-16}$ \\
\bottomrule
\end{tabular}}}
\par\smallskip
\begin{minipage}{\linewidth}\footnotesize
At $t=0$, $w_b(0.5)$ is the zero-speed crossing near liquidation at $\pi=0.5$, $w_{\rm dist}(\pi)$ is the highest distressed exit node, and $[w_L,w_R](\pi)$ is the exit interval above $w=1$. The subscript $0.5$ indicates $\pi=0.5$.
\end{minipage}
\par\medskip
\caption{Forward policy values and maximum discrete residuals on the reference grid.}\label{tab:val_compact}
\vspace{0.15em}
{\renewcommand{\arraystretch}{0.88}\setlength{\tabcolsep}{3.2pt}\resizebox{\textwidth}{!}{%
\begin{tabular}{lccccccc}
\toprule
Case & $h^*_{\mathrm{PDE}}(0.2)$ & $\Delta(0.2)\pm\mathrm{SE}$ & $h^*_{\mathrm{PDE}}(0.5)$ & $\Delta(0.5)\pm\mathrm{SE}$ & Avg.\ in.\ it. & $\max R^{\mathrm{ctrl}}$ & $\max |R^{\mathrm{VI}}|$ \\
\midrule
Baseline ($\lambda=0.002,\kappa=1.00$) & $+1.1429$ & $+0.0020\pm 0.0029$ & $+1.1507$ & $+0.0019\pm 0.0029$ & $3.25$ & $7.0\times 10^{-10}$ & $7.0\times 10^{-10}$ \\
Baseline ($\lambda=0.01,\kappa=1.00$) & $+0.4396$ & $+0.0015\pm 0.0028$ & $+0.4563$ & $+0.0031\pm 0.0029$ & $3.23$ & $5.4\times 10^{-10}$ & $5.4\times 10^{-10}$ \\
High hurdle ($\lambda=0.002,\kappa=1.05$) & $-0.4647$ & $+0.0021\pm 0.0027$ & $-0.4504$ & $-0.0001\pm 0.0027$ & $9.27$ & $3.4\times 10^{-8}$ & $3.4\times 10^{-8}$ \\
High hurdle ($\lambda=0.01,\kappa=1.05$) & $-0.6062$ & $+0.0048\pm 0.0025$ & $-0.5756$ & $+0.0043\pm 0.0025$ & $7.25$ & $5.3\times 10^{-11}$ & $1.5\times 10^{-9}$ \\
Exit $g\equiv u(b)$ ($\lambda=0.002,\mu_B=0.09,\iota=2.25$) & $-1.0705$ & $+0.0068\pm 0.0028$ & $-1.0556$ & $+0.0045\pm 0.0028$ & $9.46$ & $1.7\times 10^{-11}$ & $1.7\times 10^{-11}$ \\
Exit $g\equiv u(b)$ ($\lambda=0.01,\mu_B=0.09,\iota=2.25$) & $-1.2022$ & $+0.0040\pm 0.0026$ & $-1.1707$ & $+0.0059\pm 0.0026$ & $6.89$ & $7.5\times 10^{-9}$ & $6.3\times 10^{-8}$ \\
Exit $g_{0.95}$ ($\lambda=0.01,\mu_B=0.09,\iota=2.25$) & $-0.0329$ & $-0.0186\pm 0.0031$ & $+0.0269$ & $-0.0147\pm 0.0030$ & $4.22$ & $3.4\times 10^{-9}$ & $4.9\times 10^{-9}$ \\
\bottomrule
\end{tabular}}}
\par\smallskip
\begin{minipage}{\linewidth}\footnotesize
We compute $\Delta=\widehat J_{\rm MC}-h^*_{\rm PDE}$ using $50{,}000$ paths under $\mathbb P$ from $w_0=1/\kappa$ with a common seed and $\Delta t_{\rm MC}\le0.002$. The iteration count is the mean over inner solves. Residual maxima cover all interior nodes before $T$. Unlisted parameters are at their Section~\ref{sec:numerics} defaults ($\mu_B=0.04$, $\iota=1.5$, $\kappa=1.00$).
\end{minipage}
\end{table}

\FloatBarrier
\clearpage
\setcounter{section}{0}
\setcounter{equation}{0}
\setcounter{theorem}{0}
\setcounter{proposition}{0}
\setcounter{lemma}{0}
\setcounter{remark}{0}
\setcounter{figure}{0}
\setcounter{table}{0}
\counterwithout{theorem}{section}
\counterwithout{proposition}{section}
\counterwithout{lemma}{section}
\counterwithout{remark}{section}
\counterwithout{equation}{section}
\renewcommand{\thesection}{OA.\arabic{section}}
\renewcommand{\theequation}{OA.\arabic{equation}}
\renewcommand{\thetheorem}{OA.\arabic{theorem}}
\renewcommand{\theproposition}{OA.\arabic{proposition}}
\renewcommand{\thelemma}{OA.\arabic{lemma}}
\renewcommand{\theremark}{OA.\arabic{remark}}
\renewcommand{\thefigure}{OA.\arabic{figure}}
\renewcommand{\thetable}{OA.\arabic{table}}
\setlist{leftmargin=1.5em,itemsep=1pt,topsep=3pt}

\begin{center}
\Large\bf Online Appendix
\end{center}

We prove dynamic programming and continuity of the one-period value even when relative-wealth volatility vanishes at a hedge. Numerical experiments vary the benchmark, trading costs, exit contract, and time grid, and we report additional validation diagnostics.

\paragraph{Guide.} References without the prefix OA refer to the main paper.
\begin{center}\singlespacing\small\renewcommand{\arraystretch}{1.12}
\begin{tabular}{@{}>{\raggedright\arraybackslash}p{0.1\textwidth}>{\raggedright\arraybackslash}p{0.5\textwidth}>{\raggedright\arraybackslash}p{0.34\textwidth}@{}}
\toprule
Section & Results and experiments & Main paper\\
\midrule
\ref{sec:oa_dpp} & Moment bounds and dynamic programming & Equation~(6), Proposition~1\\
\ref{sec:oa_reg} & Control transfer, boundary limits, and the expansion at a degenerate hedge & Theorem~1, Proposition~2\\
\ref{sec:oa_cont} & Continuity via relaxed controls & Theorem~1(b)\\
\ref{sec:oa_contUR} & Direct continuity proof under Assumption~2 & Theorem~1(a)\\
\ref{sec:oa_extra_num} & Alternative specifications, time-grid refinement, and validation diagnostics & Section~4, Appendix~B\\
\bottomrule
\end{tabular}
\end{center}
Under Assumption~2, Section~\ref{sec:oa_contUR} needs only Lemma~\ref{lem:oa_atoms}(a) from Section~\ref{sec:oa_cont}. Lemma~\ref{lem:oa_degexp} supplies the expansion for Proposition~2.

\section*{Notation}
We maintain Assumption~1 and invoke Assumption~2 ($\sigma_*=\min_{[0,1]}\sigma_w>0$) explicitly.
\begin{itemize}
    \item \emph{State.} Write $X_s=(w_s,\pi_s)$ before reset, $x_s=\log w_s$, $x_b=\log b$, and $Q=(b,\infty)\times[0,1]\times[0,T)$. Its log-wealth counterpart is $\mathcal D=\mathcal Q_{\log}$ in Appendix~A.3. A superscript $\circ$ restricts $\pi$ to $(0,1)$, and a bar includes $w=b$.
    \item \emph{Dynamics.} Under $\tP$ from~(A.1), $\tZZ=(\tZ,\tZ^\perp)^\top$ is standard Brownian motion and
    \begin{align*}
        dx_s &= a(\pi_s,\varphi_s)\,ds + \mathbf{s}(\pi_s)\cdot d\tZZ_s, &
        d\pi_s &= k(\pi_s,\varphi_s)\,ds + \varsigma(\pi_s)\,d\tZ_s,\\
        a(\pi,\varphi) &= D(\pi) - \lambda|\varphi|^{1+\alpha} - \tfrac{1}{2}\sigma_w^2(\pi), &
        \mathbf{s}(\pi) &= \big(\sigma\pi-\rho\sigma_B,\,-\sigma_B\sqrt{1-\rho^2}\big)^\top,\\
        k(\pi,\varphi) &= K(\pi) + \varphi + \lambda\pi|\varphi|^{1+\alpha}, &
        \varsigma(\pi) &= \sigma\pi(1-\pi).
    \end{align*}
    The coefficients are bounded and uniformly Lipschitz on $[0,1]\times[-M,M]$. For unconstrained solutions, use bounded Lipschitz extensions in $\pi$ that agree with the formulas on $(-1/2,3/2)$. Write $A=\sup |a|$ and $\bar\sigma=\max_{[0,1]}\sigma_w$.
    \item \emph{Payoffs.} Let $\Delta=T-t$, $\xi=\tau\wedge\eta$, $\ell=\beta\mu_B-\frac12\beta(1-\beta)\sigma_B^2$, and $\tilde\delta=\delta-\ell$. For a payoff fixed at $s$ and paid at $T$, use $D_t(s)=e^{-\delta\Delta+\ell(s-t)}=e^{-\tilde\delta(s-t)}e^{-\delta(T-s)}$. For bounded universally measurable $h$, let $F^h(w,\pi)=u(w)+(\kappa w)^\beta h(\pi)$, $\Gamma^h=\max\{F^h,g\}$, and $O(w,t)=D_t(t)g(w)$. Since $g(b)=u(b)$, equation~(7) gives
    \[
        J^h(w,\pi,t;\varphi,\eta)
        =\tE_{t,w,\pi}\!\left[D_t(T)F^h(X_T)\mathbf1_{\{\xi>T\}}
          +D_t(\xi)g(w_\xi)\mathbf1_{\{\xi\le T\}}\right].
    \]
    Evaluate each term only on its indicated event. At $T$, survivors can choose $\Gamma^h$, but liquidation takes priority and pays $u(b)$. Write $v^h=\sup_{\varphi,\eta}J^h$ and $\Phi(h)(\pi)=v^h(1/\kappa,\pi,0)$.
    \item $\mathcal N$ denotes the standard normal c.d.f. Constants $C$ may depend on parameters and fixed payoffs.
\end{itemize}

\section{Moment Bounds and Dynamic Programming}\label{sec:oa_dpp}

\begin{lemma}[Uniform a priori estimates]\label{lem:oa_apriori}
For $p\in\mathbb R$ and $0\le\theta\le T-t$, uniformly over initial states and admissible or weak relaxed controls,
\begin{align*}
    \tE_{t,w,\pi}\Big[\sup_{s\in[t,T]} w_s^p\Big] \le C_p w^p,
    \qquad
    \tE_{t,w,\pi}\Big[\sup_{s\in[t,t+\theta]}\big(|\ln(w_s/w)|^2 + |\pi_s-\pi|^2\big)\Big] \le C\theta.
\end{align*}
\end{lemma}
\begin{proof}
Let $\mathcal E$ be the stochastic exponential of $p\int_t^\cdot\mathbf s(\pi_u)\cdot d\tZZ_u$. Bounded volatility gives $\tE[\mathcal E_T^2]\le e^{p^2\bar\sigma^2T}$. Since $w_s^p\le w^p e^{|p|AT+p^2\bar\sigma^2T/2}\mathcal E_s$, Doob's inequality proves the first bound. The second follows by applying the same inequality to the two martingale increments and bounding the drifts. Relaxed averaging preserves these bounds.
\end{proof}

\begin{proposition}[Measurable selection and dynamic programming]\label{prop:oa_dpp}
Work on the canonical two-dimensional Wiener space with its augmented natural filtration.
\begin{enumerate}[label=(\alph*)]
    \item The admissible pairs have an analytic graph in $(w,\pi,t)$. For bounded upper-semianalytic $h$, the value $v^h$ is upper semianalytic, admits universally measurable $\varepsilon$-optimal selectors, and satisfies
    \begin{equation}\label{eq:oa_localdpp}
        v^h(w,\pi,t)=\sup_{\varphi,\eta}\tE_{t,w,\pi}\!\left[
        e^{-\tilde\delta(\theta-t)}v^h(X_\theta,\theta)\mathbf1_{\{\theta<\xi\}}
        +D_t(\xi)g(w_\xi)\mathbf1_{\{\xi\le\theta\}}\right]
    \end{equation}
    for countably valued stopping times $\theta\in[t,T)$. For arbitrary stopping times in $[t,T)$, the right-hand side bounds $v^h$ from above, with equality if $h$ is continuous.
    \item On the space $\mathcal H$ of bounded upper-semianalytic functions on $[0,1]$, $\Phi$ has a unique fixed point $h^*$. The scaled infinite-horizon value satisfies $v=v^{h^*}$ and $h^*=v(1/\kappa,\cdot,0)$, giving~(6).
\end{enumerate}
\end{proposition}
\begin{proof}
\emph{Measurability.} Use elapsed time on $[0,T]$, zero speeds after $T-t$, and $T+1$ for no exit. Progressive speeds and stopping times form closed subspaces of their Polish $L^0$ spaces. The Burkholder--Davis--Gundy (BDG) and Gronwall inequalities give continuity in probability of the extended state map in the uniform norm. Thus the almost sure weight constraint has a Borel graph.

The hitting time is Borel on continuous paths. The reward is upper semianalytic and dominated in absolute value by $\Xi=C(1+\sup_s w_s^{\alpha_+})$ since $\beta\le\alpha_+$. Add $\Xi$, integrate against the Borel law of state and stopping time, then subtract the finite Borel function $\tE[\Xi]$ (Lemma~\ref{lem:oa_apriori}). Integration and selection \citep{BS,EKT} yield the claims. For conditioning, take predictable versions in the raw filtration $\mathbb F^0$ and $\mathbb F^0_+$-versions of stopping times \citep{DM}.

\emph{Upper bound.} On $\{\theta<\xi\}$, the pseudo-Markov property \citep{CTT} identifies the conditional state law with that driven by the shifted control and fresh increments. The weight constraint holds conditionally a.s. The shifted exit time remains a stopping time by taking sections of $\{\eta<\theta(\omega)+r\}$ at each fixed past $\omega$. Hence continuation is worth at most $v^h(X_\theta,\theta)$.

\emph{Pasting at countably many dates.} Fix a pair and take a Borel version of the $\varepsilon$-optimal selector under the law of $q=(X_\theta,\theta)$ restricted to $\{\theta<\xi\}$. To realize the selected controls jointly in $(q,\omega)$, use Borel choices from a countable dense family of simple progressive controls with summable $L^1$ errors. Similarly, approximate the selected exit time by finitely valued dyadic raw stopping times $\sigma_k(q)$ with $\tE[1\wedge|\sigma_k(q)-\eta^q|]\le4^{-k}$. Their liminf agrees a.s.\ with $\eta^q$ by Borel--Cantelli, and its sublevel set at $r$ belongs to $\bigcap_{a>0}(\mathcal B\otimes\mathcal F^0_{r+a})$.

At each possible date $t_j$, switch on $\{\theta=t_j<\xi\}$ to the selection at $q$, driven by increments after $t_j$. Elsewhere retain the original pair. The pasted exit time is a stopping time by right continuity. Independence of the increments and Fubini's theorem give admissibility and conditional continuation value at least $v^h(q)-\varepsilon$. Let $\varepsilon\downarrow0$ and take the supremum.

\emph{General stopping times.} Set $f(r)=r/(T-r)$ and round $f(\theta)$ up to the nearest multiple of $2^{-n}$. Applying $f^{-1}$ gives countably valued times $\theta_n\downarrow\theta$ with $\theta_n<T$. For continuous $h$, Lemma~\ref{lem:oa_lsc_pa}(a) gives lower semicontinuity independently of dynamic programming. Path continuity bounds the integrand at $\theta$ by the liminf at $\theta_n$. A common lower bound and Fatou's lemma give the reverse inequality.

\emph{Infinite horizon.} Part~(a) and Lemma~\ref{lem:oa_apriori} show that $\Phi$ maps the complete sup-norm space $\mathcal H$ into itself. The supermartingale estimate in Proposition~1(b) gives contraction factor $e^{-(\delta-\nu)T}<1$. Hence $h_n=\Phi^n(0)$ converges uniformly to a unique fixed point $h^*$.

For the value $v^{(n)}$ truncated after $n$ evaluations, condition and paste at $T$ using the reset $B_T=\kappa W_{T-}$ and~(A.1). Induction gives $v^{(n)}=v^{h_{n-1}}$ and $h_n=v^{(n)}(1/\kappa,\cdot,0)$. By the tail and contraction estimates in Proposition~1(a,b), $|v-v^{(n)}|\le Cw^\beta e^{-(\delta-\nu)(n-1)T}$ and $|v^{(n)}-v^{h^*}|\le(\kappa w)^\beta\|h_{n-1}-h^*\|_\infty$. Both bounds vanish.
\end{proof}

\section{Control Transfer, Boundary Limits, and Degenerate Expansion}\label{sec:oa_reg}

\begin{lemma}[Transfer of admissible controls]\label{lem:oa_transfer}
Any admissible $\varphi$ from $(x,\pi,t)$ transfers to an admissible $\varphi'$ from $(x',\pi',t)$ on the same Brownian path, with the following uniform bound for $p\ge2$.
\begin{align*}
    \tE\Big[\sup_{s\in[t,T]}\big(|x'_s-x_s|^p + |\pi'_s-\pi_s|^p\big)\Big]
    \le C_p\big(|x'-x|^p + |\pi'-\pi|^p\big).
\end{align*}
\end{lemma}
\begin{proof}
Reflect the weight driven by $\varphi$ from $P_t=\pi'$ on $[0,1]$ \citep{KLRS}, so $dP_s=k(P_s,\varphi_s)ds+\varsigma(P_s)d\tZ_s+dL_s^0-dL_s^1$. Since $(P-\pi)(dL^0-dL^1)\le0$, It\^o's formula for $|P-\pi|^p$, BDG, and Gronwall give $\tE[\sup_s|P_s-\pi_s|^p]\le C_p|\pi'-\pi|^p$. Applying It\^o's formula to $q(1-q)$ along both paths and subtracting isolates $L^0+L^1$, giving the same bound for $\tE[(L_T^0+L_T^1)^p]$.

The diffusion vanishes linearly at both endpoints, so the occupation formula gives zero local time there. Tanaka's formula yields
\[
 dL_s^0=\mathbf1_{\{P_s=0\}}[-k(0,\varphi_s)]^+ds,\qquad
 dL_s^1=\mathbf1_{\{P_s=1\}}[k(1,\varphi_s)]^+ds.
\]
At $P_s=0$ project $\varphi_s$ onto $[0,\infty)$, at $P_s=1$ onto $I=[-\lambda^{-1/\alpha},0]$, and elsewhere leave it unchanged. The resulting speed $\varphi'$ absorbs both regulators into the drift, so $\pi'=P$. Since $\operatorname{dist}(a,I)\le\max\{1,1/\alpha\} [a+\lambda|a|^{1+\alpha}]^+$, we have $\int_t^T|\varphi'_s-\varphi_s|ds\le C(L_T^0+L_T^1)$. Lipschitz continuity and BDG give the log-wealth estimate.
\end{proof}

\begin{lemma}[Lower semicontinuity and portfolio-boundary accessibility]\label{lem:oa_lsc_pa}
For $h\in C([0,1])$, the value $v^h$ (a) is lower semicontinuous on $Q$ and (b) satisfies \textup{(PA)} in Definition~A.1(1).
\end{lemma}
\begin{proof}
\emph{(a)} Let $z_j\to z$ along a subsequence realizing the liminf. Couple the funds in elapsed time, with horizons $H_j=T-t_j$ and $H=T-t$. Transfer an $\varepsilon$-optimal control from $z$ by Lemma~\ref{lem:oa_transfer}, extending it by zero as needed. Match the original fund's first stop if it occurs by $H$ and before $H_j$. Otherwise choose $\Gamma^h$ at $H_j$ on survival.

Along a further subsequence the unstopped paths converge uniformly a.s. Before the original stop, wealth stays above $b$ on compact subintervals. Hence earlier liquidation can persist only at a limiting contact, where $g(b)=u(b)$. If $H_j<H$, $\Gamma^h\ge g,F^h$ covers both terminal choices. If $H_j>H$, survival with $w_T>b$ persists by continuity. The reward liminf therefore dominates the original reward. Uniform integrability gives $\liminf_jv^h(z_j)\ge v^h(z)-\varepsilon$.

\emph{(b)} At $z=(w,p,t)$, $p\in\{0,1\}$, trade at speed $(1-2p)a$ until leaving a small neighborhood of $p$, then use zero speed. Choose $0<a<\min\{M,\lambda^{-1/\alpha}\}$. Since $\varsigma(p)=0$, the weight equation and BDG give
\[
 \frac{\pi_{t+s}-p}{s}\xrightarrow{L^2}(1-2p)c_z,\qquad
 c_z=a-p\lambda a^{1+\alpha}>0 .
\]
With no voluntary exit before $t+s$, \eqref{eq:oa_localdpp} gives $\tE[Y_s]\le v^h(z)+o(1)$ for $Y_s=e^{-\tilde\delta s}v^h(X_{t+s},t+s)\mathbf1_{\{\tau>t+s\}}$, since $\tP(\tau\le t+s)\to0$. Part~(a) gives $\liminf_{s\downarrow0}Y_s\ge v^h(z)$ a.s. The negative part of $Y_s-v^h(z)$ is bounded and tends to zero, hence $Y_s\to v^h(z)$ in $L^1$. Take a common a.s.\ convergent subsequence for both limits. Any path in this full-measure set with continuous state supplies the interior sequence required by \textup{(PA)}.
\end{proof}

\begin{lemma}[Terminal and Dirichlet limits]\label{lem:oa_term_dir}
Let $h\in C([0,1])$.
\begin{enumerate}[label=(\alph*)]
    \item For $w_0>b$ and $\pi_0\in[0,1]$, $\lim_{(w,\pi,t)\to(w_0,\pi_0,T)}v^h(w,\pi,t)=\Gamma^h(w_0,\pi_0)$.
    \item For $0<r_0\le1$, $0<\theta\le T-t$, and $b<w\le b+r_0/2$, uniformly over admissible pairs,
    \begin{align}\label{eq:oa_dir_split}
        \big|J^h(w,\pi,t;\varphi,\eta) - e^{-\delta(T-t)}u(b)\big|
        &\le C(1+r_0^{-2})\theta + \tE_{t,w,\pi}\Big[\omega_{g,r_0}\Big(\sup_{s\in[t,t+\theta]}|w_s-b|\Big)\Big]\nonumber\\
        &\quad + C\,\tP_{t,w,\pi}(\tau>t+\theta)^{1/2},
    \end{align}
    where $\omega_{g,r_0}(r)=\sup_{b\le y\le b+\min\{r,r_0\}}|g(y)-u(b)|$. If $t_0<T$ and $\sigma_w(\pi_0)>0$, then $v^h(w,\pi,t)\to e^{-\delta(T-t_0)}u(b)$ as $(w,\pi,t)\to(b+,\pi_0,t_0)$. The limit is uniform in $\pi_0$ under Assumption~2.
\end{enumerate}
\end{lemma}
\begin{proof}
\emph{(a)} By Lemma~\ref{lem:oa_apriori}, states converge uniformly in probability to the initial state over the shrinking horizon, uniformly in controls. Liquidation becomes negligible since $w_0>b$. Continuity and uniform integrability bound the limiting value above by $\Gamma^h(w_0,\pi_0)$. Holding without trading until evaluation and resigning immediately give the two matching lower bounds.

\emph{(b)} Put $U=\sup_{[t,t+\theta]}|w_s-b|$. On $\{\xi\le t+\theta,U\le r_0\}$ the payoff differs from $D_t(t)u(b)$ by at most $C\theta+\omega_{g,r_0}(U)$, using $g(b)=u(b)$ and $D_t(t)\le1$. Elsewhere the difference is bounded by $\Xi=C(1+\sup_s w_s^{\alpha_+})$. The wealth equation, BDG, and Lemma~\ref{lem:oa_apriori} give $\tE[\sup_{[t,t+\theta]}|w_s-w|^4]\le C\theta^2$, so $\tP(U>r_0)\le C\theta^2/r_0^4$. Since $\xi\le\tau$, Cauchy--Schwarz gives~\eqref{eq:oa_dir_split}.

Choose a $\delta_0$-neighborhood of $\pi_0$ on which $\sigma_w\ge\sigma_0=\sigma_w(\pi_0)/2>0$. From $|\pi-\pi_0|\le\delta_0/2$ the probability of leaving it by $t+\theta$ is at most $C\theta/\delta_0^2$. Otherwise the martingale part of $x$ accumulates quadratic variation at least $\sigma_0^2\theta$. By Dambis--Dubins--Schwarz and the reflection principle, with $x_0=\log(w/b)$,
\begin{align*}
    \tP(\tau>t+\theta)\le \frac{C\theta}{\delta_0^2} + 2\mathcal{N}\Big(\frac{x_0+A\theta}{\sigma_0\sqrt{\theta}}\Big) - 1.
\end{align*}
First let $(w,\pi,t)\to(b+,\pi_0,t_0)$, then $\theta\downarrow0$. The survival bound vanishes, as does $\tE[\omega_{g,r_0}(U)]$ by the fourth-moment estimate and continuity at $b$. Under Assumption~2, take $\sigma_0=\sigma_*$ and omit the localization term.
\end{proof}

\begin{lemma}[Local expansion at a degenerate hedging weight]\label{lem:oa_degexp}
Let $\sigma_w(\hpi)=0$, $\hat{\mathcal{Z}}_s:=\mathcal{Z}_{t+s}-\mathcal{Z}_t$, and $\hat{\mathcal{Z}}_s^*:=\sup_{r\le s}|\hat{\mathcal{Z}}_r|$. For the unstopped state started at $(b,\hpi)$ and any progressively measurable $|\varphi|\le M$,
\begin{align}\label{eq:oa_degexp}
    \log(w_{t+s}/b) = d_{\hpi} s - \lambda\int_t^{t+s}|\varphi_r|^{1+\alpha}dr
    + \tfrac{1}{2}\sigma^2\hpi(1-\hpi)\hat{\mathcal{Z}}_s^2 + R_s.
\end{align}
On a common short random interval, uniformly over controls,
\[
 |R_s|\le C\big(s\hat{\mathcal Z}_s^*+s^2+
 \mathbf1_{\{0<\hpi<1\}}|\hat{\mathcal Z}_s|^3\big),
 \qquad R_s=o(s^{1+\gamma})\quad\text{a.s. for }0\le\gamma<1/2.
\]
For nearby starts $(w_0,\pi_0)$ with $w_0>b$, at any zero $s$ of $\hat{\mathcal Z}$ an interior hedge satisfies
\[
 \log(w_{t+s}/b)\le \log(w_0/b)+d_{\hpi}s+
 C\big(s|\pi_0-\hpi|+s\hat{\mathcal Z}_s^*+s^2\big).
\]
At an endpoint the bound holds for all small $s$, with $Cs|\pi_0-\hpi|$ replaced by a pathwise error tending to zero uniformly in controls as $(w_0,\pi_0)\to(b,\hpi)$. The estimates also hold under $\tP$ and for weak relaxed controls, with the cost integrand averaged over speeds.
\end{lemma}
\begin{proof}
\emph{Interior hedge.} Here $\rho=1$ and $\sigma_B=\hpi\sigma$. Let $f_{\hpi}(q)=-\hpi\log(q/\hpi)-(1-\hpi)\log((1-q)/(1-\hpi))$. Both $f_{\hpi}$ and its derivative vanish at $\hpi$, and $f''_{\hpi}(\hpi)=1/[\hpi(1-\hpi)]$. For stock and cash holdings $R=\pi W$ and $C=(1-\pi)W$, $\log(w/b)-f_{\hpi}(\pi)$ equals $\hpi\log R+(1-\hpi)\log C-\log B$ up to a constant. The Brownian terms cancel, giving
\begin{align}\label{eq:oa_cancel}
    d\big\{\log(w/b)-f_{\hpi}(\pi)\big\} = \Big[d_{\hpi} - f'_{\hpi}(\pi)\varphi - \lambda\frac{1-\hpi}{1-\pi}|\varphi|^{1+\alpha}\Big]dt.
\end{align}
The log odds $L(q)=\log(q/(1-q))$ satisfy $L(\pi_{t+s})=L(\pi_0)+\sigma\hat{\mathcal Z}_s+O(s)$ uniformly nearby. At $\pi_0=\hpi$, Taylor expansion gives $\pi_{t+s}-\hpi=\sigma\hpi(1-\hpi)\hat{\mathcal Z}_s+O(\hat{\mathcal Z}_s^2+s)$. Expanding $f_{\hpi}$ now gives the quadratic term in~\eqref{eq:oa_degexp}, while the drift error in~\eqref{eq:oa_cancel} is $O(s\hat{\mathcal Z}_s^*+s^2)$ after integration. For a nearby start at a Brownian zero, $\pi_{t+s}-\pi_0=O(s)$, so the increment of $f_{\hpi}$ is $O(s|\pi_0-\hpi|+s^2)$. Dropping the nonpositive cost gives the bound.

\emph{Endpoint hedges.} Locally the logistic flow $F(z,q)=qe^{\sigma z}/(1-q+qe^{\sigma z})$ transforms $\pi_{t+s}=F(\hat{\mathcal Z}_s,y_s)$ into an ordinary differential equation with bounded drift. At $\hpi=0$ this gives $\pi_{t+s}=\int_t^{t+s}\varphi_r\,dr+O(s\hat{\mathcal Z}_s^*+s^2)$. In $\log w=\log(C/B)-\log(1-\pi)$, the linear trade cancels against the drift $r-\mu_B-(\varphi+\lambda|\varphi|^{1+\alpha})/(1-\pi)$ of $\log(C/B)$. At $\hpi=1$, use $1-\pi$ and $d\log(R/B)=(\mu-\mu_B+\varphi/\pi)dt$. This proves~\eqref{eq:oa_degexp} with $d_0=r-\mu_B$ and $d_1=\mu-\mu_B$.

For small $z$ and nearby $q$, the joint flow $(x,q)\mapsto(x+\log(1-q+qe^{\sigma z})-\hpi\sigma z,F(z,q))$ and its inverse have bounded derivatives. Gronwall's inequality for the transformed equation gives uniform dependence on the initial state. The law of the iterated logarithm yields the stated remainder. Equivalent measure changes preserve the pathwise estimates, and averaging the drifts gives the relaxed case.
\end{proof}

\section{One-Period Continuity for All Standing Parameters}\label{sec:oa_cont}

Throughout this section, fix $h\in C([0,1])$. Lemma~\ref{lem:oa_lsc_pa}(a) gives lower semicontinuity. For the upper bound, nearby funds may survive while the limiting path touches $b$. Theorem~\ref{thm:oa_fullC} addresses this in four steps.
\begin{enumerate}[label=(\roman*)]
    \item Allow contact with $b$ under relaxed controls and prove upper semicontinuity by compactness (Lemma~\ref{lem:oa_closedusc}).
    \item Approximate strictly surviving paths by strong policies (Lemma~\ref{lem:oa_recovery}).
    \item Exclude terminal contact at positive volatility and lift wealth away from $b$. Only one endpoint case remains (Lemmas~\ref{lem:oa_atoms}--\ref{lem:oa_zerolift}).
    \item Resolve that case with a short round trip (Lemma~\ref{lem:oa_lottery}).
\end{enumerate}

\paragraph{Closed survival.} On a filtered space carrying $\tZZ$, a relaxed speed is a progressive probability kernel $\mu_s$ on $[-M,M]$. Replace $\varphi_s$ and $|\varphi_s|^{1+\alpha}$ in the drifts by $m_s=\int a\,\mu_s(da)$ and $c_s=\int |a|^{1+\alpha}\mu_s(da)$, keeping $\pi_s\in[0,1]$. In this problem $\xi$ denotes a chosen stopping time in $[t,T]$. We require $w_s\ge b$ for $t\le s\le\xi$ a.s.\ and set
\begin{equation}\label{eq:oa_closedreward}
 R_h=\begin{cases}
      D_t(\xi)g(w_\xi), & \xi<T,\\
      D_t(T)\Gamma^h(X_T), & \xi=T.
     \end{cases}
\end{equation}
The relaxed value $C^h(w,\pi,t)=\sup_{(\mu,\xi)}\tE[R_h]$ dominates $v^h$ since stopping at the first liquidation or resignation, capped at $T$, is feasible and $\Gamma^h\ge g,F^h$.

\subsection{Compactification and Strong Recovery}

\begin{lemma}[Upper semicontinuity of the closed-survival value]\label{lem:oa_closedusc}
$C^h$ is upper semicontinuous on $Q$.
\end{lemma}
\begin{proof}
We use the compactification of \cite{EKNPJ} and \cite{HL}. Write $H=T-t$ and rescale time by $s\mapsto t+Hs$, with $\hat\xi=(\xi-t)/H$.

\emph{Step 1. Canonical space.} The canonical coordinates are a continuous path $\mathbf W$ in $\mathbb R^2$, a continuous state $(x,\pi)$ in $\mathbb R\times[0,1]$, a Young measure $Y\in\mathbb Y$, and $\hat\xi\in[0,1]$, where $\mathbb Y$ is the compact space of measures on $[0,1]\times[-M,M]$ with time marginal $ds$. The filtration observes the paths, $Y$ through $s$, and $\hat\xi\wedge s$, with the usual augmentation. Require $\mathbf W_0=0$, the prescribed initial state, and $x_s\ge x_b$ through $\hat\xi$. For $U=(x,\pi,\mathbf W)$ and $f\in C_c^\infty(\mathbb R^4)$, impose the martingale condition on
\[
 M_s^f=f(U_s)-f(U_0)-\int_0^s\!\!\int\mathfrak L_t^u f(U_r)\,Y(dr,du).
\]
In $\mathfrak L_t^u$ the state drifts are $H a(\pi,u)$ and $H k(\pi,u)$, with diffusion rows $\sqrt H\,\mathbf s(\pi)^\top$ and $\sqrt H\,(\varsigma(\pi),0)$ driven by the same standard Brownian coordinate $\mathbf W$.

\emph{Step 2. Compactness.} For convergent initial data in $\mathcal D$, bounded coefficients, Kolmogorov's criterion, and compactness of $\mathbb Y\times[0,1]$ give tightness. The path constraints are closed. Test each martingale increment against a bounded continuous function of the past. These products are bounded and continuous, including in $t$, since the time marginal of $Y$ has no atoms. Thus the martingale identities pass to weak limits and, by continuity, to the augmented filtration.

Left averages of $Y$ against a countable determining family give a predictable disintegration $Y(ds,du)=ds\,\mu_s(du)$ \citep{EKNPJ}. Localized coordinate and product tests identify $\mathbf W$ as Brownian and determine all covariations. Subtracting the two scaled stochastic integrals from the state martingales leaves zero quadratic variation. Also $\{\hat\xi\le s\}=\{\hat\xi\wedge r\le s\}$ for $r>s$, so $\hat\xi$ is a stopping time. Undoing the time change therefore recovers an admissible weak pair, and every such pair induces a canonical law.

\emph{Step 3. Reward.} Evaluate~\eqref{eq:oa_closedreward} at $\xi=t+H\hat\xi$. The only possible discontinuity occurs as $\hat\xi\uparrow1$, where the limiting early reward $D_t(T)g(w_T)$ is at most $D_t(T)\Gamma^h(X_T)$. Thus the reward is upper semicontinuous. Lemma~\ref{lem:oa_apriori} gives uniform integrability, so Portmanteau along a subsequence of $1/n$-optimal laws attaining the limsup proves the claim.
\end{proof}

\begin{lemma}[Recovery by strong controls]\label{lem:oa_recovery}
Let $(\mu,\xi)$ be a closed-survival pair from $(w,\pi,t)\in Q$. If $w_s>b$ for $s<\xi$ a.s.\ and $w_T>b$ a.s.\ on $\{\xi=T\}$, then $\tE[R_h]\le v^h(w,\pi,t)$. Contact at an early exit $\xi<T$ is allowed.
\end{lemma}
\begin{proof}
Use elapsed time, writing $T$ for the remaining horizon. Set $\Delta_n=T/n$ and $t_k=k\Delta_n$.

\emph{Step 1. Predictable approximation.} On each cell use the preceding cell's average of $\mu$, starting with $\delta_0$. Project onto a grid of $J_n\sim\sqrt n$ speeds with mesh $h_n\to0$. Round weights down to multiples of $1/n$ and distribute the remaining units in fixed order. This gives a finite-valued $\mathcal F_{t_k}$-measurable kernel $\mu^n$ on $[t_k,t_{k+1})$. For continuous $\psi$ with modulus $\omega_\psi$,
\begin{align*}
    \sup_{s\le T}\Big|\int_0^s\!\!\int\psi(r,a)\,(\mu^n_r-\mu_r)(da)\,dr\Big|
    \le T\omega_\psi(2\Delta_n)+T\omega_\psi(h_n)+4\|\psi\|_\infty\Delta_n+2\|\psi\|_\infty TJ_n/n.
\end{align*}

\emph{Step 2. Chattering.} For $\mu^n=\sum_j\theta_j\delta_{a_j}$, use speed $a_j$ for a fraction $\theta_j$ of each of $n$ equal subintervals per cell. Freezing $\pi$ at the left endpoints gives, for $\psi$ Lipschitz in $\pi$,
\begin{align*}
    \sup_{s\le T}\Big|\int_0^s\Big[\psi(\pi_r,\tilde{\varphi}^n_r)-\int\psi(\pi_r,a)\,\mu^n_r(da)\Big]dr\Big|
    \le 2\|\psi\|_\infty\frac{\Delta_n}{n}+2TL_\psi\,\omega_\pi\Big(\frac{\Delta_n}{n}\Big),
\end{align*}
where $\omega_\pi$ denotes the pathwise modulus of continuity. Apply Step~1 to $(r,u)\mapsto\psi(\pi_r,u)$. For $\psi=k,a,f'k$ with $f(q)=q(1-q)$, the errors $R^{n,\psi}_s=\int_0^s[\psi(\pi_r,\tilde\varphi^n_r)-\int\psi(\pi_r,u)\mu_r(du)]dr$ converge uniformly to zero a.s.\ and in every finite $L^p$.

\emph{Step 3. Reflected weights.} Let $P^n$ solve the weight equation under $\tilde\varphi^n$ reflected on $[0,1]$. The target $\pi$ has zero regulators. For $D_n(s)=\tE[\sup_{r\le s}|P_r^n-\pi_r|^2]$, the Lipschitz property of the Skorokhod map \citep{KLRS} and BDG yield $D_n(s)\le C\tE[\sup_r|R_r^{n,k}|^2]+C\int_0^s D_n(r)\,dr$. Gronwall gives $D_n(T)\to0$.

\emph{Step 4. Regulators.} Subtract the It\^o identities for $f(P^n)$ and $f(\pi)$. Since $f'(0)=-f'(1)=1$, the regulator term is $L_T^{0,n}+L_T^{1,n}$. The state differences and $R_T^{n,f'k}$ vanish in $L^1$ by Steps~2--3 and BDG, hence so does the regulator sum.

\emph{Step 5. Feasibility.} Project outward boundary speeds as in Lemma~\ref{lem:oa_transfer}. The admissible speed $\varphi^n$ generates $P^n$ without reflection, with $\int_0^T|\varphi^n_s-\tilde\varphi^n_s|ds\le C(L_T^{0,n}+L_T^{1,n})$. This integral is bounded by $2MT$ and thus tends to zero in $L^2$. Using $R^{n,a}$, Step~3, and BDG in the log-wealth equation gives $\tE[\sup_s|x_s^n-x_s|^2]\to0$.

\emph{Step 6. Rewards.} Round $\xi$ up to $\xi^n=\Delta_n\lceil\xi/\Delta_n\rceil$. On survival, resign if $\xi^n<T$ and choose $\Gamma^h$ otherwise. Along an a.s.\ uniformly convergent subsequence, strict survival through $\xi$ leaves a positive buffer. If $\xi<T$ and $w_\xi=b$, earlier liquidations converge to $\xi$ and pay the same in the limit since $g(b)=u(b)$. Thus the reward liminf dominates $R_h$, also in expectation by Lemma~\ref{lem:oa_apriori}.

\emph{Step 7. Removing randomization.} The finite grid decisions comprise the weights and stop indicators. Sample their successive conditional laws given the Brownian past and earlier decisions using independent uniforms. Fresh Brownian increments are independent of this history, so the joint law is unchanged. Reflection and the boundary correction are nonanticipative. By Fubini, almost every fixed vector of uniforms gives an admissible strong policy, with expected reward at most $v^h(w,\pi,0)$. Average and pass to the limit.
\end{proof}

\subsection{Gaussian Supersolution, Wealth Lift, and Degenerate Contacts}

\begin{lemma}[Gaussian bounds for terminal strips and atoms]\label{lem:oa_atoms}
For any weak relaxed control from $(w,\pi,t)\in Q$, the following statements hold.
\begin{enumerate}[label=(\alph*)]
    \item Under Assumption~2, for every $d>0$ there are $C_d<\infty$ and $\gamma>0$ such that, whenever $T-t\ge d$, $\tP_{t,w,\pi}(|x_T-x_b|\le\varepsilon) \le C_d\varepsilon^{2\gamma}$ for $\varepsilon\in(0,1]$.
    \item In general, $\tP_{t,w,\pi}(x_T=x_b,\,\sigma_w(\pi_T)>0)=0$, and $\tP_{t,w,\pi}(\pi_T=\hpi)=0$ for any interior hedging weight $\hpi\in(0,1)$.
\end{enumerate}
\end{lemma}
\begin{proof}
On $[t,\rho]$ with $\rho\le T$, consider $dY_s=\hat a_s\,ds+\hat\sigma_s\,d\mathcal W_s$ for a Brownian motion $\mathcal W$, where $|\hat a_s|\le\bar A$ and $0<\underline v\le\hat\sigma_s^2\le\bar v$. Put $c=1/(4\bar v)$, $\gamma=\underline v c/2$, and
\begin{align*}
    B_\varepsilon(s,y) := e^c\varepsilon^{2\gamma}e^{C_0(T-s+\varepsilon^2)}(T-s+\varepsilon^2)^{-\gamma}
    \exp\Big(-\frac{c(y-y_0)^2}{T-s+\varepsilon^2}\Big),
\end{align*}
so that $B_\varepsilon(T,y)\ge\mathbf{1}_{\{|y-y_0|\le\varepsilon\}}$. With $r=T-s+\varepsilon^2$ and $z=y-y_0$,
\begin{align*}
    \frac{-\partial_s B_\varepsilon - \hat a_s\partial_y B_\varepsilon - \frac{1}{2}\hat\sigma_s^2\partial_{yy}B_\varepsilon}{B_\varepsilon}
    = C_0 + \frac{\hat\sigma_s^2 c - \gamma}{r} + \frac{c(1-2\hat\sigma_s^2 c)z^2}{r^2} + \frac{2\hat a_s c z}{r} \ge 0
\end{align*}
for $C_0\ge4\bar A^2c$ by Young's inequality, since $\hat\sigma_s^2c\ge2\gamma$ and $1-2\hat\sigma_s^2c\ge1/2$. The stopped process $B_\varepsilon(s\wedge\rho,Y_{s\wedge\rho})$ is a positive supermartingale. Thus
\begin{align}\label{eq:oa_gauss}
    \tP\big(|Y_T-y_0|\le\varepsilon,\,\rho=T\mid\mathcal F_t\big) \le B_\varepsilon(t,Y_t) \le C_{T-t}\varepsilon^{2\gamma}.
\end{align}
For (a), use $Y=x$, $y_0=x_b$, $\rho=T$, and variance bounds $\sigma_*^2,\bar\sigma^2$. For (b), apply~\eqref{eq:oa_gauss} on $[T-a,T]$ up to exit of $\pi$ from a closed interval on which $\sigma_w>0$. Let $\varepsilon\downarrow0$ and take a countable cover by such relative neighborhoods and rational $a>0$. Continuity covers every path with $\sigma_w(\pi_T)>0$. The same argument for $Y=\pi$ near an interior hedge uses $\varsigma(\hpi)>0$.
\end{proof}

For the remainder of this subsection, start at time zero and suppose $\sigma_w(\hpi)=0$. Use $f_{\hpi}$ from Lemma~\ref{lem:oa_degexp}, with $f_0(q)=-\log(1-q)$ and $f_1(q)=-\log q$. For $0<\pi_s<1$, set $y_s=x_s-x_b-f_{\hpi}(\pi_s)$, extending to endpoints where finite. By~\eqref{eq:oa_cancel} and the endpoint identities, locally in the interior,
\begin{align*}
    dy_s = F_{\hpi}(\pi_s,\mu_s)\,ds,
    \qquad
    F_{\hpi}(\pi,a) := d_{\hpi} - f'_{\hpi}(\pi)a - \lambda\frac{1-\hpi}{1-\pi}|a|^{1+\alpha},
\end{align*}
where $F_{\hpi}(\pi,\mu)=\int F_{\hpi}(\pi,a)\mu(da)$ and $F_1(\pi,a)=d_1+a/\pi$. Let $F_*(\pi)=\max_{|a|\le M} F_{\hpi}(\pi,a)$. The unique maximizer is
\begin{align*}
    a_*(\pi) = \begin{cases}
        -a_0, & \hpi=0,\quad a_0:=\min\{M,[\lambda(1+\alpha)]^{-1/\alpha}\},\\
        M, & \hpi=1,\\
        -\operatorname{sgn}(\pi-\hpi)\min\{M,\bar{a}(\pi)\}, & \hpi\in(0,1),\quad \bar{a}(\pi):=\Big(\dfrac{|\pi-\hpi|}{\lambda(1+\alpha)\pi(1-\hpi)}\Big)^{1/\alpha},
    \end{cases}
\end{align*}
with $F_*(\pi)=d_0+c_0/(1-\pi)$, $c_0:=a_0-\lambda a_0^{1+\alpha}>0$, for $\hpi=0$, and $F_*(\pi)=d_1+M/\pi$ for $\hpi=1$.

\begin{lemma}[Exact nonnegative wealth lift]\label{lem:oa_lift}
For any weak relaxed control $\mu$ and $\epsilon\in(0,1)$, there are an equivalent probability $\mathbb Q^\epsilon$ and a weak relaxed control $\mu^\epsilon$ that generate the \emph{same} portfolio path $\pi$ and the lifted log-wealth
\begin{align*}
    x^\epsilon_s = x_s + \epsilon\Lambda_s,
    \qquad
    \Lambda_s := \int_0^s \mathbf{1}_{\{0<\pi_r<1\}}\chi(\pi_r)\big[F_*(\pi_r)-F_{\hpi}(\pi_r,\mu_r)\big]dr
    + \lambda\int_0^s \mathbf{1}_{\{\pi_r\in\{0,1\}\}}c_r\,dr,
\end{align*}
where $\chi(\pi)=\pi^2(1-\pi)^2$. The lift $\Lambda$ is nonnegative, nondecreasing, and bounded by $CT$. Uniformly in $\mu$, the density $L^\epsilon=d\mathbb Q^\epsilon/d\tP$ satisfies $\tE[(L^\epsilon)^2]\le e^{C^2\epsilon^2T}$. Thus $\|\mathbb Q^\epsilon-\tP\|_{\mathrm{TV}}\le C_T\epsilon$ and $|E^{\mathbb Q^\epsilon}[X]-\tE[X]|\le (e^{C^2\epsilon^2T}-1)^{1/2}\|X\|_{L^2(\tP)}$.
\end{lemma}
\begin{proof}
In the interior set $\mu^\epsilon_s=(1-\epsilon\chi(\pi_s))\mu_s+\epsilon\chi(\pi_s)\delta_{a_*(\pi_s)}$. At either endpoint use $(1-\epsilon)\mu_s+\epsilon\delta_0$. As in Lemma~\ref{lem:oa_transfer}, zero local time and Tanaka's formula imply that the averaged drift $\bar k_s=K(\pi_s)+m_s+\lambda\pi_sc_s$ vanishes a.e.\ during boundary occupation. The endpoint mixture preserves this drift and saves $\epsilon\lambda c_s$ in costs.

Write $\bar k^\epsilon$ for the new drift. In the interior let $\vartheta_s=(\bar k^\epsilon_s-\bar k_s)/\varsigma(\pi_s)$ and set $\vartheta_s=0$ at the endpoints. Since the interior drift change is bounded by $C\epsilon\chi(\pi_s)$, we have $|\vartheta_s|\le C\epsilon$. Under $L^\epsilon=\mathcal E(\int\vartheta\,d\tZ)_T$, the Brownian motion $\tZ^\epsilon=\tZ-\int\vartheta\,ds$ drives the same weight path under $\mu^\epsilon$. The identities
\[
 \frac{\sigma\pi-\rho\sigma_B}{\varsigma(\pi)}=f'_{\hpi}(\pi),
 \qquad 1+\pi f'_{\hpi}(\pi)=\frac{1-\hpi}{1-\pi}
\]
give $dx^\epsilon=dx+\epsilon\,d\Lambda$. The factor $\chi$ bounds the integrand at both endpoints. Finally, $(L^\epsilon)^2=\mathcal E(\int 2\vartheta\,d\tZ)_T\exp(\int_0^T\vartheta^2ds)$ gives the second-moment estimate. Both remaining bounds follow by Cauchy--Schwarz.
\end{proof}

\begin{lemma}[Boundary contacts with zero lift]\label{lem:oa_zerolift}
For a closed-survival pair $(\mu,\xi)$ from $w>b$, $\tP(\exists\,s<\xi:\ x_s=x_b,\ \Lambda_s=0)=0$. On $\{\xi=T\}$, terminal contact with $\Lambda_T=0$ requires, up to null sets,
\begin{align}\label{eq:oa_exception}
    \hpi\in\{0,1\},\qquad \pi_s\equiv\hpi,\qquad \mu_s=\delta_0\ (ds\text{-a.e.}),\qquad d_{\hpi}<0,\qquad (x_0-x_b)+d_{\hpi}T=0.
\end{align}
\end{lemma}
\begin{proof}
\emph{Step 0. First contact.} Write $\tau_b=\inf\{s:x_s=x_b\}$. Since $\Lambda$ is nondecreasing, consider only $\tau_b<\xi$ with $\Lambda_{\tau_b}=0$. Positive volatility at $\tau_b$ implies immediate crossing by the Brownian time change and the law of the iterated logarithm. At $\pi_{\tau_b}=\hpi$ with $d_{\hpi}<0$, Lemma~\ref{lem:oa_degexp} gives crossing at arbitrarily small times after $\tau_b$ (use Brownian zeros at an interior hedge). Both contradict closed survival.

It remains to exclude $E_0=\{\tau_b<\xi,\Lambda_{\tau_b}=0,\pi_{\tau_b}=\hpi,d_{\hpi}\ge0\}$. While $\Lambda$ stays zero, its two nonnegative integrands force $\mu_s=\delta_{a_*(\pi_s)}$ in the interior and $\mu_s=\delta_0$ at the endpoints for a.e.\ $s$.

\emph{Step 1. A reference diffusion.} Near an interior hedge the speed cap is slack, so
\begin{align*}
    F_*(\pi) = d_{\hpi} + C(\pi)|\pi-\hpi|^{1+1/\alpha},
    \qquad
    C(\pi) := \tfrac{\alpha}{1+\alpha}\big(\lambda(1+\alpha)(1-\hpi)\big)^{-1/\alpha}\pi^{-1-1/\alpha}(1-\pi)^{-1} > 0.
\end{align*}
Thus $a_*$ and $F_*$ are smooth and $F'_*\ne0$ on $O_*=\{\pi\in(0,1):0<|\pi-\hpi|<\delta_*\}$ for small $\delta_*>0$. For an endpoint hedge take $O_*=(0,1)$ by the explicit formulas above. In either case $F_*>0$ on $O_*$ if $d_{\hpi}\ge0$. On each interval $I$ with rational endpoints and $\bar I\subset O_*$, extend $F_*$, $k(\cdot,a_*(\cdot))$, and $\varsigma$ to $C_b^\infty(\mathbb R)$ functions $\tilde F,\tilde k,\tilde\varsigma$ with $\tilde\varsigma\ge c_I>0$ and $\tilde F'\ne0$. For the last condition, extend $F'_*$ with the same sign and integrable tails. The reference diffusion
\begin{align}\label{eq:oa_refsys}
    d\tilde{y}_s = \tilde{F}(\tilde{\pi}_s)\,ds, \qquad d\tilde{\pi}_s = \tilde{k}(\tilde{\pi}_s)\,ds + \tilde{\varsigma}(\tilde{\pi}_s)\,d\tZ_s
\end{align}
has noise field $X_1=\tilde\varsigma\partial_\pi$ and Stratonovich drift $X_0=\tilde F\partial_y+(\tilde k-\tilde\varsigma\tilde\varsigma'/2)\partial_\pi$. The bracket $[X_1,X_0]$ has nonzero $y$-component $\tilde\varsigma\tilde F'$. H\"ormander's theorem \citep{Hormander,Nu} gives a joint density at every positive time from every deterministic start.

\emph{Step 2. Contact before stopping.} On $E_0$ with an interior hedge, the occupation formula gives zero time at $\hpi$. Just before $\tau_b$, $y$ therefore increases strictly to $y_{\tau_b}=0$. An earlier visit to $\hpi$ in that interval would give $x-x_b=y<0$. At an endpoint hedge, absorption while $\Lambda=0$ (Step~3) and $d_{\hpi}\ge0$ imply that the first contact must coincide with the first visit to $\hpi$. In either case choose rational $u<v<\tau_b$ and an interval $I$ as above with $\pi\in I$ on $[u,v]$ and $\pi\in O_*$ on $[v,\tau_b)$.

For $q\in O_*$, solve the weight equation with feedback $a_*$ from $q$ until exit from its component of $O_*$. Lipschitz extensions on an increasing compact exhaustion and pathwise uniqueness give a measurable solution map $\Pi(q,\omega)$ and exit time $\tau^\Pi$. Define $\Lambda^\Pi(q,\omega)=\int_0^{\tau^\Pi}F_*(\Pi_r)\,dr$ for exit at $\hpi$ in finite time, and $\Lambda^\Pi=+\infty$ otherwise, including $q\notin O_*$.

Start~\eqref{eq:oa_refsys} at $(y_u,\pi_u)$ when $\pi_u\in I$ and at a fixed point otherwise. Denote its state at $v$ by $(\tilde y_v,\tilde\pi_v)$. On the event just described, uniqueness up to exit and $y_{\tau_b}=0$ imply
\[
 \tilde y_v+\Lambda^\Pi(\tilde\pi_v,\theta_v\tZ)=0,
 \qquad \theta_v\tZ=(\tZ_{v+r}-\tZ_v)_{r\ge0}.
\]
Conditionally on $\mathcal F_u$, the reference state at $v$ has a density by Step~1. The increments $\theta_v\tZ$ are independent of $\mathcal F_v$. For each fixed future path $\omega$, the graph $y=-\Lambda^\Pi(q,\omega)$ has planar Lebesgue measure zero by Fubini. Integrating over the independent increments proves that the displayed event is null. This uses the density before imposing zero lift. Taking the countable union over $(u,v,I)$ excludes $E_0$.

\emph{Step 3. Endpoint absorption and terminal contact.} For $\hpi\in\{0,1\}$ let $Z=|\pi-\hpi|$. It satisfies $dZ_s=b_s\,ds+\psi_s Z_s\,d\tZ_s$ with bounded $\psi$. For $L=\mathcal E(\int\psi\,d\tZ)$, the identity $d(Z/L)=b_s\,ds/L_s$ holds pathwise outside a single null set. While $\Lambda=0$, the feedback points toward $\hpi$ near that endpoint, since $k(0,-a_0)<0$ for $\hpi=0$ and $k(1,M)>0$ for $\hpi=1$. At $\hpi$ the drift vanishes. Hence $b_s\le0$ nearby, so absorption holds for as long as the lift stays zero. Applying the same integrating-factor argument to the distance from the opposite endpoint rules out reaching that endpoint from the interior, since $-k(1,-a_0)=c_0>0$ and $k(0,M)=M>0$.

By Lemma~\ref{lem:oa_atoms}(b), terminal contact requires an endpoint hedge with $\pi_T=\hpi$. If the path visits the interior before first hitting $\hpi$, choose $u,v,I$ as in Step~2 before that hit. Absorption gives the same graph condition with $\Lambda^\Pi$ replaced by $\Lambda^\Pi+d_{\hpi}(T-v-\tau^\Pi)$ on paths reaching $\hpi$ by $T$. It is again null. The remaining paths have $\pi\equiv\hpi$, $\mu=\delta_0$ a.e., and $x_0+d_{\hpi}T=x_b$. Since $x_0>x_b$, this is precisely~\eqref{eq:oa_exception}.
\end{proof}

\begin{lemma}[Vanishing round trip with a positive buffer]\label{lem:oa_lottery}
Start at $w>b$ and $\pi=\hpi\in\{0,1\}$. Let $N_s=e^{rs}$ for $\hpi=0$ and $N_s=S_s$ for $\hpi=1$. For a small parameter $\varrho>0$, there are strong policies that, by a deadline $2H_\varrho\downarrow0$, either return to $\hpi$ at a stopping time $s_\varrho$ with $W_{s_\varrho}/N_{s_\varrho}>W_0/N_0$ or resign. The first event has probability tending to one as $\varrho\downarrow0$. Until completion or exit, $w_s\ge(w+b)/2$. The stopped paths approach the corresponding no-trade paths uniformly in probability, with uniformly integrable moments.
\end{lemma}
\begin{proof}
Measure wealth in units of $N$. Then $N/B$ is deterministic, and the price $P$ of the other asset in these units is geometric Brownian motion with volatility magnitude $\sigma$. Set $Y=W/N$, $q=|\pi-\hpi|$, and
\begin{align*}
    \gamma := \tfrac{1}{1+2\alpha},\qquad
    v_\varrho := \varrho^\gamma,\qquad
    H_\varrho := \varrho^{\alpha\gamma/2},\qquad
    A_\varrho := \varrho^{1+\alpha\gamma/2}.
\end{align*}
Then $\varrho/v_\varrho=H_\varrho^4$ and $\varrho v_\varrho^\alpha=\varrho^{1+\alpha\gamma}=o(A_\varrho)$ because $\alpha\gamma>0$. For small $\varrho$, $v_\varrho<M$ and $\lambda v_\varrho^\alpha<1/2$. Resign at the first failure below or when relative wealth hits $(w+b)/2$. Lemma~\ref{lem:oa_apriori} bounds the probability of this safety exit by $o(1)$.

\emph{Open.} Trade inward at speed $v_\varrho$ until $q=\varrho$, allowing $4\varrho/v_\varrho$. Before that hit, the drift of $q$ is at least $v_\varrho/2$ and volatility at most $\sigma\varrho$. Missing the deadline requires a martingale deviation of at least $\varrho$, with probability $O(\varrho/v_\varrho)$.

\emph{Wait.} Hold shares fixed until $\log(P/P_{\rm open})=2H_\varrho$, allowing $H_\varrho$. The reflection principle with bounded log drift gives a timeout probability $O(\sqrt{H_\varrho})$. Throughout, $q\le2\varrho$ for small $\varrho$. At the hit, $Y/Y_{\rm open}=1+\varrho(P/P_{\rm open}-1)\ge1+2A_\varrho$.

\emph{Close.} Trade back at speed $v_\varrho$ until $q=0$, allowing $8\varrho/v_\varrho$. Fail if $q$ reaches $3\varrho$ or time expires. Until stopping, drift is at most $-v_\varrho/2$ and volatility at most $3\sigma\varrho$. Either failure requires a martingale fluctuation of at least $\varrho$, with probability $O(\varrho/v_\varrho)$ by Doob's inequality.

\emph{Gain at completion.} Declare success only if the return to $\hpi$ occurs on time and $Y_{s_\varrho}/Y_0>1+A_\varrho$. Otherwise resign immediately. Opening and closing take at most $12\varrho/v_\varrho=o(H_\varrho)$ in total, so the policy finishes by $2H_\varrho$. Their combined cost in log wealth is at most $12\lambda\varrho v_\varrho^\alpha$. The remaining change in $\log Y$ over these two phases is $O_{\tP}(\varrho\sqrt{\varrho/v_\varrho})=o_{\tP}(A_\varrho)$ by BDG. Thus the probability of returning on time with insufficient gain tends to zero. Lemma~\ref{lem:oa_apriori} gives path convergence and uniform integrability. The gain vanishes with $\varrho$, and failures can incur losses.
\end{proof}

\subsection{Proof of All-Parameter One-Period Continuity}

\begin{theorem}[One-period continuity for all standing parameters]\label{thm:oa_fullC}
For every $h\in C([0,1])$, $v^h=C^h$ on $Q$ and $v^h\in C(Q)$.
\end{theorem}
\begin{proof}
Translate the initial time to zero. Since $v^h\le C^h$, Lemmas~\ref{lem:oa_lsc_pa}(a) and~\ref{lem:oa_closedusc} reduce the proof to $\tE[R_h]\le v^h(w,\pi,0)$ for every closed-survival pair $(\mu,\xi)$.

\emph{Positive volatility.} Under Assumption~2, immediate crossing rules out contact before $\xi$. Lemma~\ref{lem:oa_atoms}(a) excludes terminal contact, so Lemma~\ref{lem:oa_recovery} applies.

\emph{Degenerate hedge.} Under $\mathbb Q^\epsilon$, use the lifted pair $(\mu^\epsilon,\xi)$ of Lemma~\ref{lem:oa_lift}. Its weight is unchanged and $0\le x^\epsilon-x\le\epsilon CT$. Lemma~\ref{lem:oa_zerolift} and equivalence of measures give strict survival before $\xi$ and, on $\{\xi=T\}$, also at $T$ except in~\eqref{eq:oa_exception}. Moreover $E^{\mathbb Q^\epsilon}[R_h^\epsilon]\to\tE[R_h]$ by continuity, the moment bound in Lemma~\ref{lem:oa_apriori}, and the $L^2$ density estimate in Lemma~\ref{lem:oa_lift}.

Unless $\pi=\hpi\in\{0,1\}$, the exception is impossible and Lemma~\ref{lem:oa_recovery} gives the bound for each $\epsilon$. In the remaining case fix $\epsilon$, call the lifted fund the shadow fund, and put $\theta=\inf\{s:\pi_s\ne\hpi\}$. Right continuity makes $\theta$ a stopping time and $\{\theta=0\}$ observable at time zero. Use the following policy under $\mathbb Q^\epsilon$.
\begin{itemize}
    \item If $\theta=0$, follow the shadow fund. The exceptional path cannot occur. If $\xi=0$, stop immediately.
    \item Otherwise start the round trip in Lemma~\ref{lem:oa_lottery} with the $\mathbb Q^\epsilon$-Brownian motion. Stop on failure or if $\theta\wedge\xi$ occurs before or at completion. The probability of $0<\theta\le2H_\varrho$ tends to zero.
    \item On success at $s_\varrho<\theta\wedge\xi$, copy the shadow control and stopping time. Both weights equal $\hpi$ at $s_\varrho$. The shadow fund's wealth in units of $N$ can only decrease while it stays at $\hpi$. Thus the actual fund has strictly more wealth. Since the coefficients are independent of log wealth, the weights coincide thereafter and the wealth ratio stays constant above one.
\end{itemize}
The safety exit and the strict wealth advantage ensure the survival required by Lemma~\ref{lem:oa_recovery}, even on~\eqref{eq:oa_exception}. Hence the policy's expected reward is at most $v^h(w,\pi,0)$. As $\varrho\downarrow0$ the wealth ratio on success tends to one in probability, and failures and interruptions with $0<\theta\wedge\xi\le2H_\varrho$ have vanishing probability. Continuity and uniform integrability give $E^{\mathbb Q^\epsilon}[R_h^\epsilon]\le v^h(w,\pi,0)$. Let $\epsilon\downarrow0$.
\end{proof}

\section{\texorpdfstring{A Direct Continuity Proof under Assumption~2}{A Direct Continuity Proof under Assumption 2}}\label{sec:oa_contUR}

Fix $h\in C([0,1])$. Under Assumption~2 we compare funds on the same Brownian path using strong controls. The payoff growth bounds and Lemma~\ref{lem:oa_apriori} give the following bound on absolute rewards,
\begin{align}\label{eq:oa_Xi}
    \Xi:=C\Big(1+\sup_{s\in[t,T]}w_s^{\alpha_+}\Big),
    \qquad
    \tE_{t,w,\pi}[\Xi^2]\le C(1+w^{2\alpha_+}),
\end{align}
uniformly over admissible pairs. In particular, $-C\le O\le v^h\le C(1+w^{\alpha_+})$.

\begin{lemma}[Uniform bounds near liquidation and evaluation]\label{lem:oa_unifUR}
\leavevmode
\begin{enumerate}[label=(\alph*)]
    \item For $0<\theta\le1/4$, let $\varepsilon_0(\theta)$ be the supremum of $|J^h(w,\pi,s;\varphi,\eta)-D_s(s)u(b)|$ over all admissible pairs and states with $0<\log(w/b)\le\theta$ and $s\le T-\theta$. Then $\varepsilon_0(\theta)\to0$ as $\theta\downarrow0$.
    \item Let $\gamma$ be as in Lemma~\ref{lem:oa_atoms}(a). For every $d>0$ there is $C_d<\infty$ such that, for all $(w,\pi,t)\in Q$, admissible controls, $T'\in[t+d,T)$, and $\theta\in(0,T-T']$,
    \begin{align*}
        \tP_{t,w,\pi}\Big(x_{T'}>x_b,\ \min_{u\in[T',T'+\theta]}x_u\le x_b\Big)\le C_d\big(\theta^{\gamma/2}+\theta^{1/2}\big).
    \end{align*}
\end{enumerate}
\end{lemma}
\begin{proof}
\emph{(a)} Since $w-b\le b(e^\theta-1)\le2\theta\le1/2$, use~\eqref{eq:oa_dir_split} with $r_0=1$. The fourth-moment bound there gives $\tP(\sup_{[s,s+\theta]}|w_u-w|>\theta^{1/4})\le C\theta$. The reflection estimate with $\sigma_0=\sigma_*$ now yields
\begin{align*}
    \varepsilon_0(\theta)\le C\theta+\omega_{g,1}\big(2\theta+\theta^{1/4}\big)+C\big[2\mathcal{N}\big((1+A)\sqrt{\theta}/\sigma_*\big)-1\big]^{1/2}\longrightarrow0.
\end{align*}
\emph{(b)} A crossing requires either $|x_{T'}-x_b|\le\varepsilon$ or $\sup_{[T',T'+\theta]}|x_u-x_{T'}|\ge\varepsilon$. Lemma~\ref{lem:oa_atoms}(a) at $T'$ bounds the first probability by $C_d\varepsilon^{2\gamma}$, and BDG bounds the second by $C\theta/\varepsilon^2$. Take $\varepsilon=\theta^{1/4}$ for $\theta\le1$, enlarging $C_d$ for larger $\theta$.
\end{proof}

\begin{theorem}[One-period continuity under Assumption~2]\label{thm:oa_contUR}
Under Assumption~2, $v^h\in C(Q)$ for every $h\in C([0,1])$. Consequently, $\Phi$ maps $C([0,1])$ into itself, $h^*\in C([0,1])$, and $v=v^{h^*}\in C(Q)$.
\end{theorem}
\begin{proof}
By Lemma~\ref{lem:oa_lsc_pa}(a) it suffices to prove upper semicontinuity along $z_j=(w_j,\pi_j,t_j)\to z=(w,\pi,t)\in Q$.

\emph{Step 1. Common date $t_j=t$.} Choose a $1/j$-optimal pair $(\varphi^j,\eta^j)$ from $z_j$, with state $X^j$ and first stop $\sigma^j=\tau^j\wedge\eta^j$. Transfer the control to $z$ by Lemma~\ref{lem:oa_transfer}. Denote the resulting state and liquidation time by $X'$ and $\tau'$. Then
\[
 \Delta_j=\sup_{s\in[t,T]}\bigl(|x'_s-x^j_s|+|\pi'_s-\pi^j_s|\bigr)
 \longrightarrow0\quad\text{in }L^2.
\]
If still alive, the fund from $z$ resigns at $\sigma^j$ when $\sigma^j\le T$ and chooses $\Gamma^h$ at $T$ otherwise. Let $P_j,P'_j$ be the rewards and put $B_j=\{\tau'\le T,\ \tau'<\sigma^j\}$. By~\eqref{eq:oa_Xi}, $\sup_j\tE[(|P_j|+|P'_j|)^2]<\infty$.

On $B_j^c$ the payoffs can be compared at a common date. At a stop use $g(b)=u(b)$, and on survival use $\Gamma^h\ge F^h$. The positive part of $(P_j-P'_j)\mathbf1_{B_j^c}$ tends to zero in probability by tightness of wealth and uniform continuity of $F^h,g$ on compact sets, hence also in $L^1$.

On $B_j$, the fund from $z$ is liquidated first and receives $D_t(\tau')u(b)$. Fix $0<\theta\le\min\{1/4,(T-t)/2\}$ and put $d=(T-t)/2$. Split $B_j$ into three events.
\begin{enumerate}[label=(\roman*)]
    \item If $\tau'\le T-\theta$ and $x^j_{\tau'}\le x_b+\theta$, condition at $\tau'$. The shifted pair is admissible by the pseudo-Markov property \citep{CTT}. Lemma~\ref{lem:oa_unifUR}(a) bounds the conditional expected difference by $e^{|\tilde\delta|T}\varepsilon_0(\theta)$.
    \item If $\tau'\le T-\theta$ and $x^j_{\tau'}>x_b+\theta$, then $\Delta_j>\theta$. The expected contribution is $o_j(1)$ by Cauchy--Schwarz.
    \item If $\tau'>T-\theta$, the fund from $z$ crosses the boundary in the last $\theta$ units of time. Lemma~\ref{lem:oa_unifUR}(b) bounds this probability by $C_d(\theta^{\gamma/2}+\theta^{1/2})$.
\end{enumerate}
Since $v^h(z_j)-v^h(z)\le1/j+\tE[P_j-P'_j]$, another application of Cauchy--Schwarz gives
\[
 \limsup_j\big(v^h(z_j)-v^h(z)\big)
 \le e^{|\tilde\delta|T}\varepsilon_0(\theta)
       +C_d(\theta^{\gamma/2}+\theta^{1/2})^{1/2}.
\]
Let $\theta\downarrow0$.

\emph{Step 2. Earlier dates $t_j<t$.} Use~\eqref{eq:oa_localdpp} at $t$ and choose $1/j$-optimal pairs for the right-hand side. Along a subsequence realizing the limsup, Lemma~\ref{lem:oa_apriori} gives a further subsequence with uniform a.s.\ state convergence to $(w,\pi)$ on $[t_j,t]$. Liquidation eventually disappears. On paths with early resignation the limiting payment is $O(w,t)\le v^h(z)$, and Step~1 bounds the limsup of continuation values by $v^h(z)$. The growth estimate and Lemma~\ref{lem:oa_apriori} give uniform integrability, so reverse Fatou yields the desired bound.

\emph{Step 3. Later dates $t_j>t$.} For each compact $K\subset(b,\infty)\times[0,1]$, we show that some modulus $\omega_K(\epsilon)\to0$ satisfies
\begin{align}\label{eq:oa_timeshift}
    v^h(w',\pi',t+\epsilon)\le v^h(w',\pi',t)+\omega_K(\epsilon),\qquad(w',\pi')\in K,\ \epsilon\in(0,(T-t)/2].
\end{align}
This and Step~1 give the desired limsup. Let the fund starting at $t$ copy a policy from $t+\epsilon$ in elapsed time. If the later fund stops by its evaluation date, match its stop. The payment changes by a factor $e^{-\delta\epsilon}$. If it continues through evaluation, the earlier fund holds without trading for the remaining $\epsilon$ and chooses $\Gamma^h$ at $T$ if alive.

By Lemma~\ref{lem:oa_unifUR}(b), the probability of surviving to $T-\epsilon$ and then being liquidated by $T$ is at most $C_d(\epsilon^{\gamma/2}+\epsilon^{1/2})$, with $d=(T-t)/2$. On survival the earlier reward is at least $D_t(T)F^h(X_T)$, and Lemma~\ref{lem:oa_apriori} bounds the mean-square increment of $(x,\pi)$ by $C\epsilon$. Tightness, continuity of $F^h$ on compact sets, and~\eqref{eq:oa_Xi} make the expected shortfall $o(1)$ uniformly on $K$. Taking suprema gives~\eqref{eq:oa_timeshift}.

Thus $v^h\in C(Q)$. Since $1/\kappa>b$, $\Phi$ preserves continuity. Proposition~1(b) gives uniform convergence of $\Phi^n(0)$ to $h^*$, and Proposition~\ref{prop:oa_dpp}(b) gives $v=v^{h^*}\in C(Q)$.
\end{proof}

\begin{remark}[Where Assumption~2 enters]\label{rem:oa_contUR}
Assumption~2 controls the loss from earlier liquidation in Step~1 and of liquidation in the extra interval in Step~3. At a degenerate hedge, the survival term in~\eqref{eq:oa_dir_split} can remain large.
\end{remark}

\section{Additional Numerical Experiments}\label{sec:oa_extra_num}
Plots use central differences to recover the feedback in~(9). Tables use the piecewise-upwind control of Algorithm~B.1 and the simulation protocol of Appendix~B.2.

\subsection{Constant Benchmark (\texorpdfstring{$\mu_B=\sigma_B=0$}{mu\_B = sigma\_B = 0})}\label{sec:oa_const}
\begin{figure}[htbp!]
    \centering
    \includegraphics[width=0.33\textwidth]{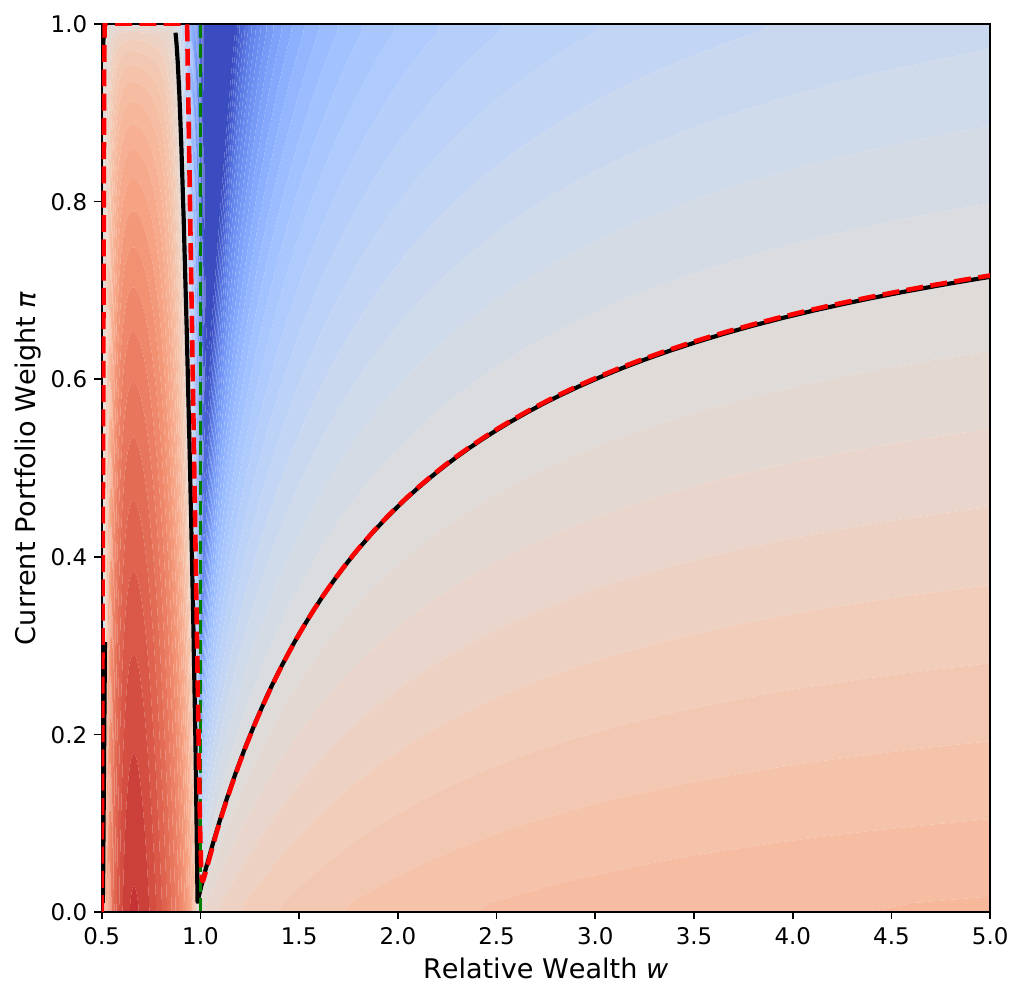}
    \includegraphics[width=0.40\textwidth]{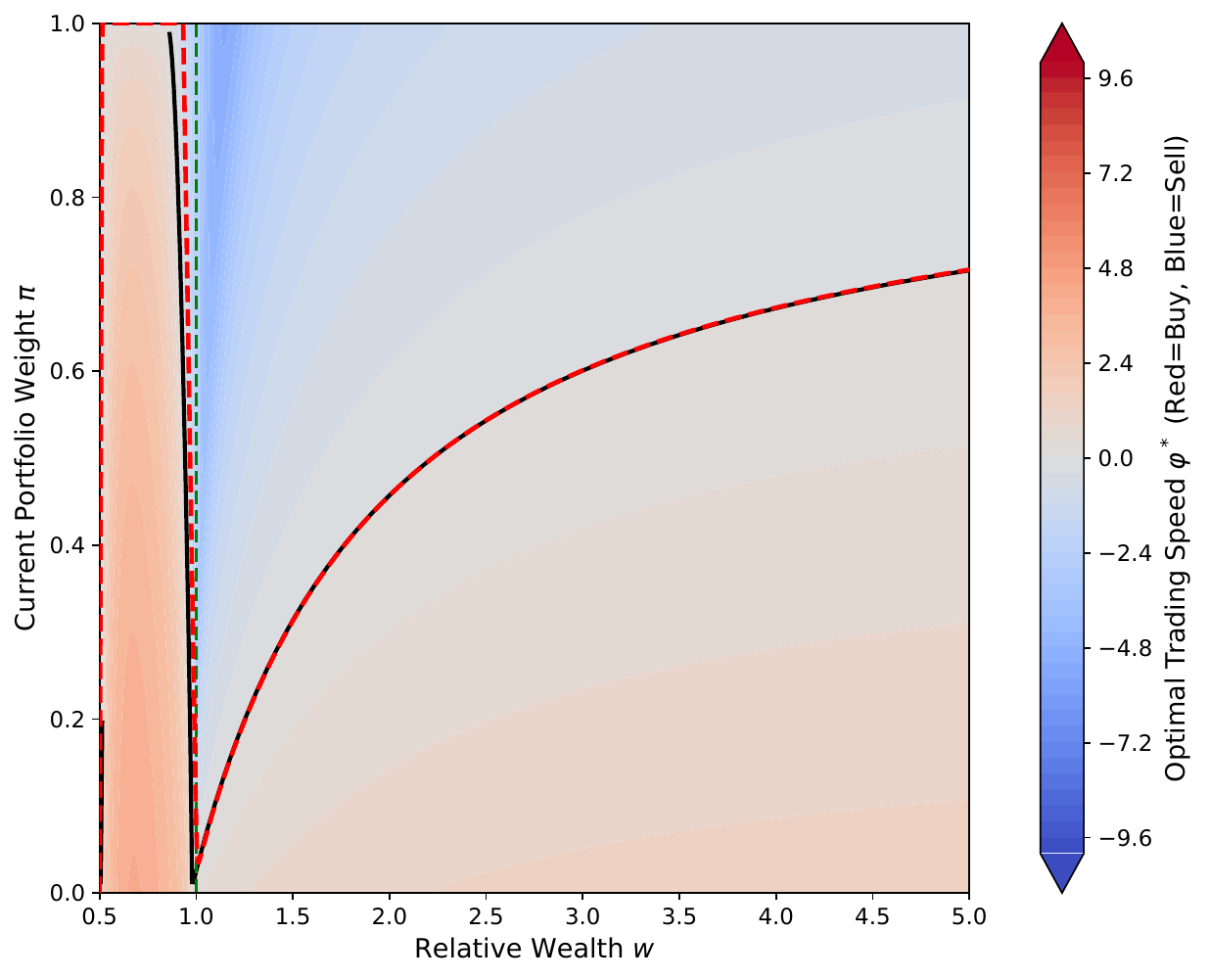}\\[0.3em]
    \includegraphics[width=0.33\textwidth]{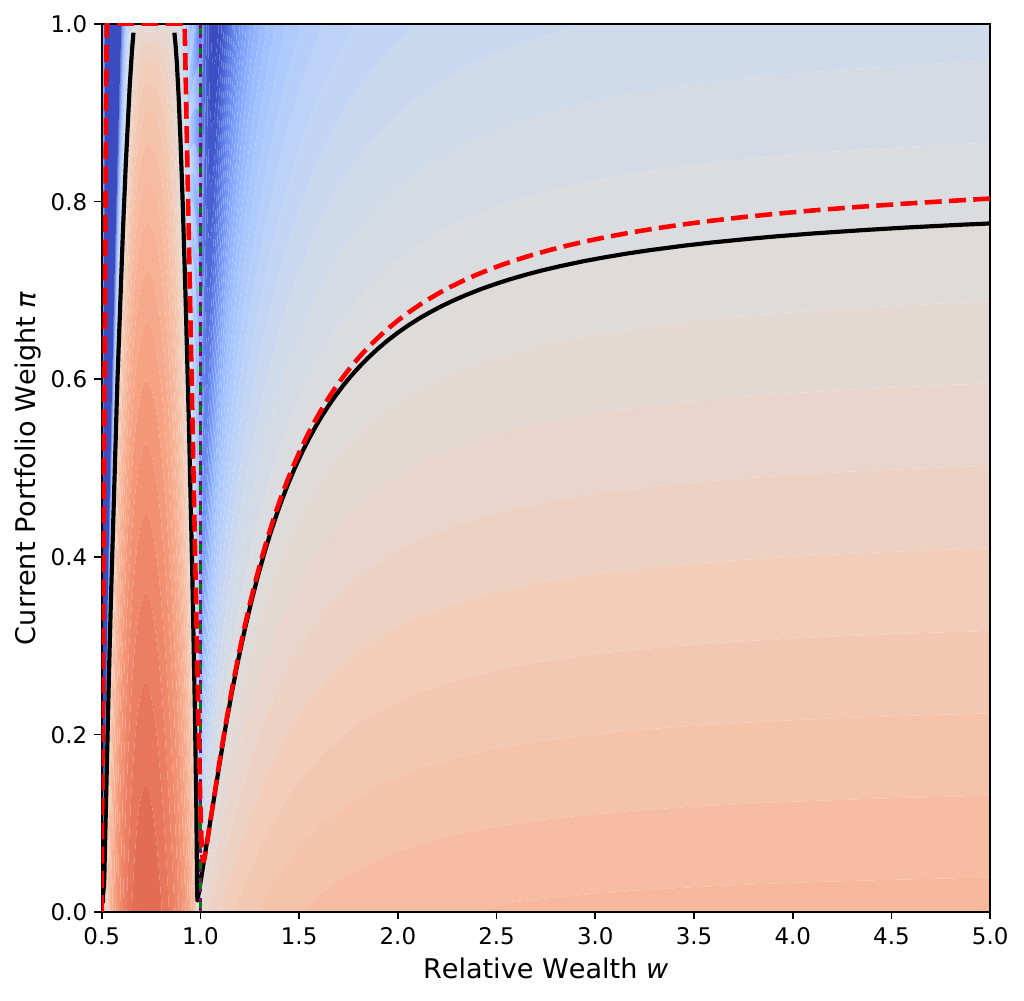}
    \includegraphics[width=0.40\textwidth]{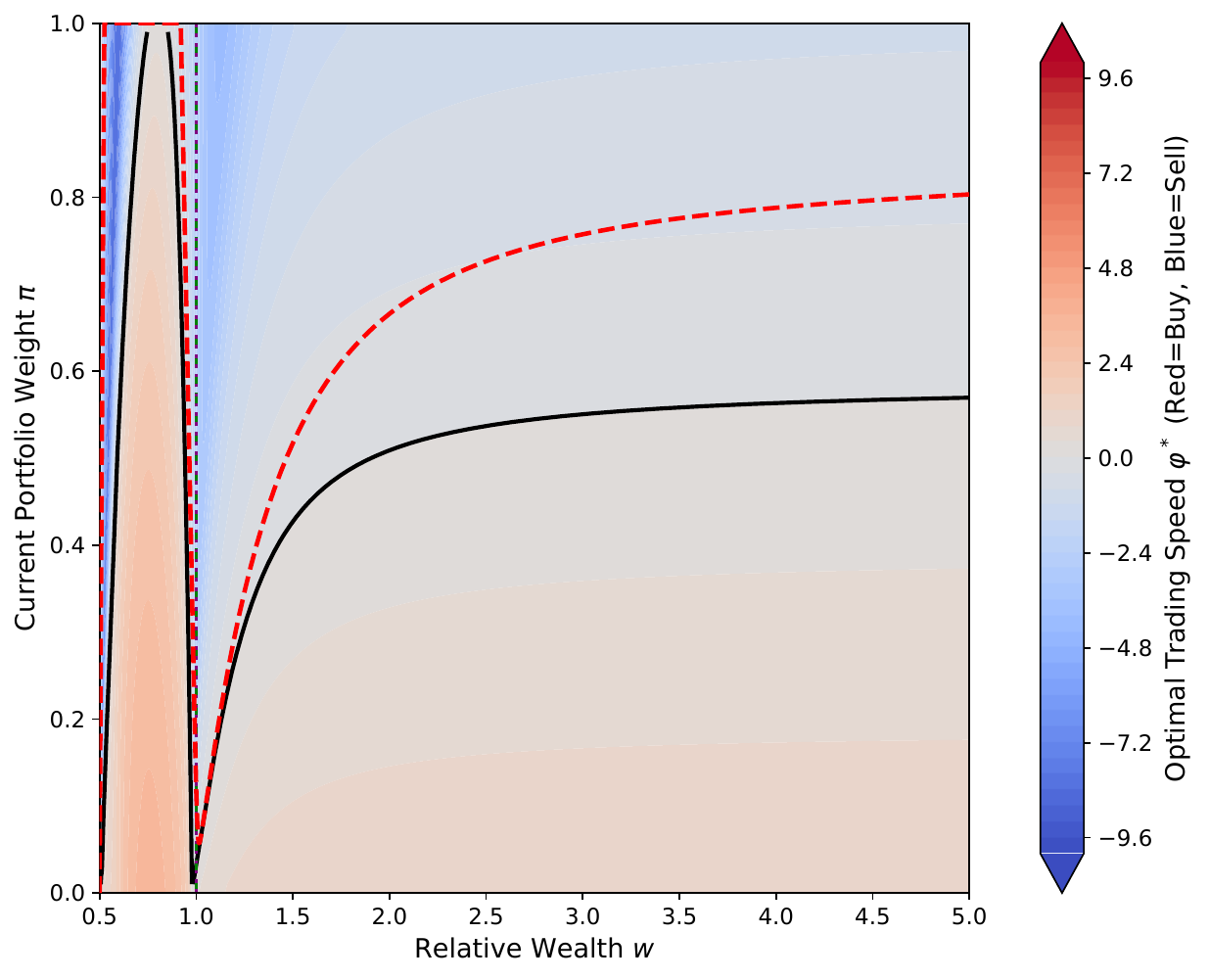}
    \caption{Trading speeds with a constant benchmark ($t=0$, $\kappa=1$). Rows show one period ($h\equiv0$) and multiple periods, respectively. Columns show $\lambda=0.002$ and $0.01$.}\label{fig:oa_const}
\end{figure}

With a riskless benchmark, $\pi_{\mathrm{base}}$ falls almost to zero near $w=1$ and approaches the Merton weight $(\mu-r)/[(1-\alpha_+)\sigma^2]=8/9$ at high wealth. Figure~\ref{fig:oa_const} shows no pre-positioning in the one-period problem. Across periods, managers reduce exposure near $b$ and, at $\lambda=0.01$, hold less stock than the frictionless target at high wealth.

Here $\hpi=0$ and $d_0=r-\mu_B=0.03>0$. At $(b,0)$ we use the interior upwind equation with $\mathcal A_b(0)$ (Proposition~2(b), Remarks~A.2 and~B.1). Since $\ell=0$, waiting weakly dominates early resignation under $g\equiv u(b)$ by Proposition~4(a), and no voluntary exit region appears in Figure~\ref{fig:oa_const}. Because relative-wealth volatility vanishes at $\pi=0$, a uniform $w$-grid incurs pure-advection numerical diffusion across the steep kink at $w=1$; we therefore use a $\sinh$-graded $1000$-node $w$-grid centered at an exact node $w=1$ (scale $0.02$, minimum spacing $\Delta w_{\min}\approx 2.1\times 10^{-4}$), with $N_\pi=N_t=100$. All inner iterations converge ($\max R^{\mathrm{ctrl}},\max|R^{\mathrm{VI}}|\le 7.6\times 10^{-9}$), the speed cap never binds, $h^*(0)$ exceeds the exact all-cash value $(e^{rT}-1)^{\alpha_+}/(e^{\delta T}-e^{\beta rT})\approx 5.4064$, and forward Monte Carlo agrees with $h^*_{\mathrm{PDE}}$ within $0.06\%$ across $\pi_0\in\{0,0.03,0.2,0.5\}$. The multi-period estimates are
\begin{center}\small\singlespacing
\begin{tabular}{@{}ccccc@{}}
\toprule
$\lambda$ & Range of $h^*$ & Span & $\Pi^*$ & $\pi^*(5,0)$ \\
\midrule
$0.002$ & $[5.3641,5.4578]$ & $0.0937$ & $0.030$ & $0.7782$ \\
$0.01$  & $[5.2346,5.4569]$ & $0.2222$ & $0.030$ & $0.5646$ \\
\bottomrule
\end{tabular}
\end{center}

\subsection{Square-Root Price Impact (\texorpdfstring{$\alpha=0.5$}{alpha = 0.5})}\label{sec:oa_sqrt}
\begin{figure}[htbp!]
    \centering
    \includegraphics[width=0.33\textwidth]{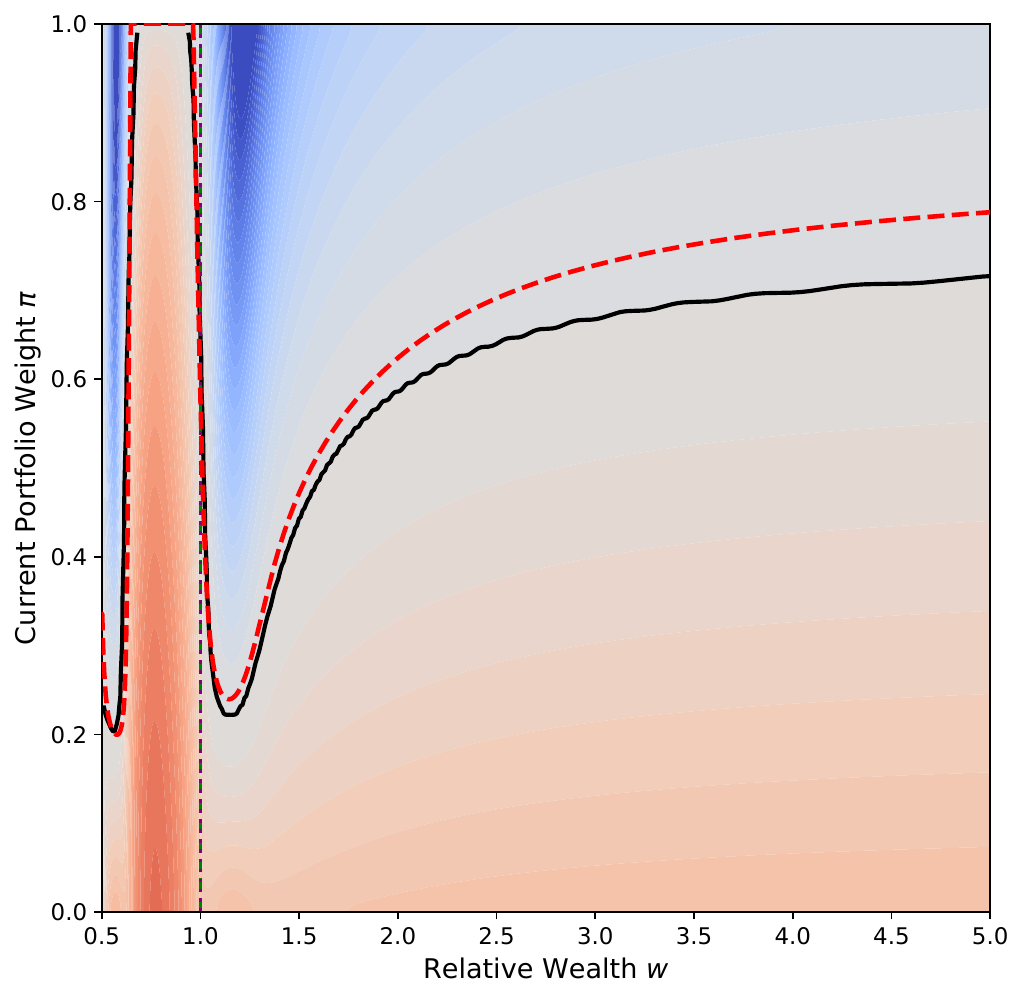}
    \includegraphics[width=0.40\textwidth]{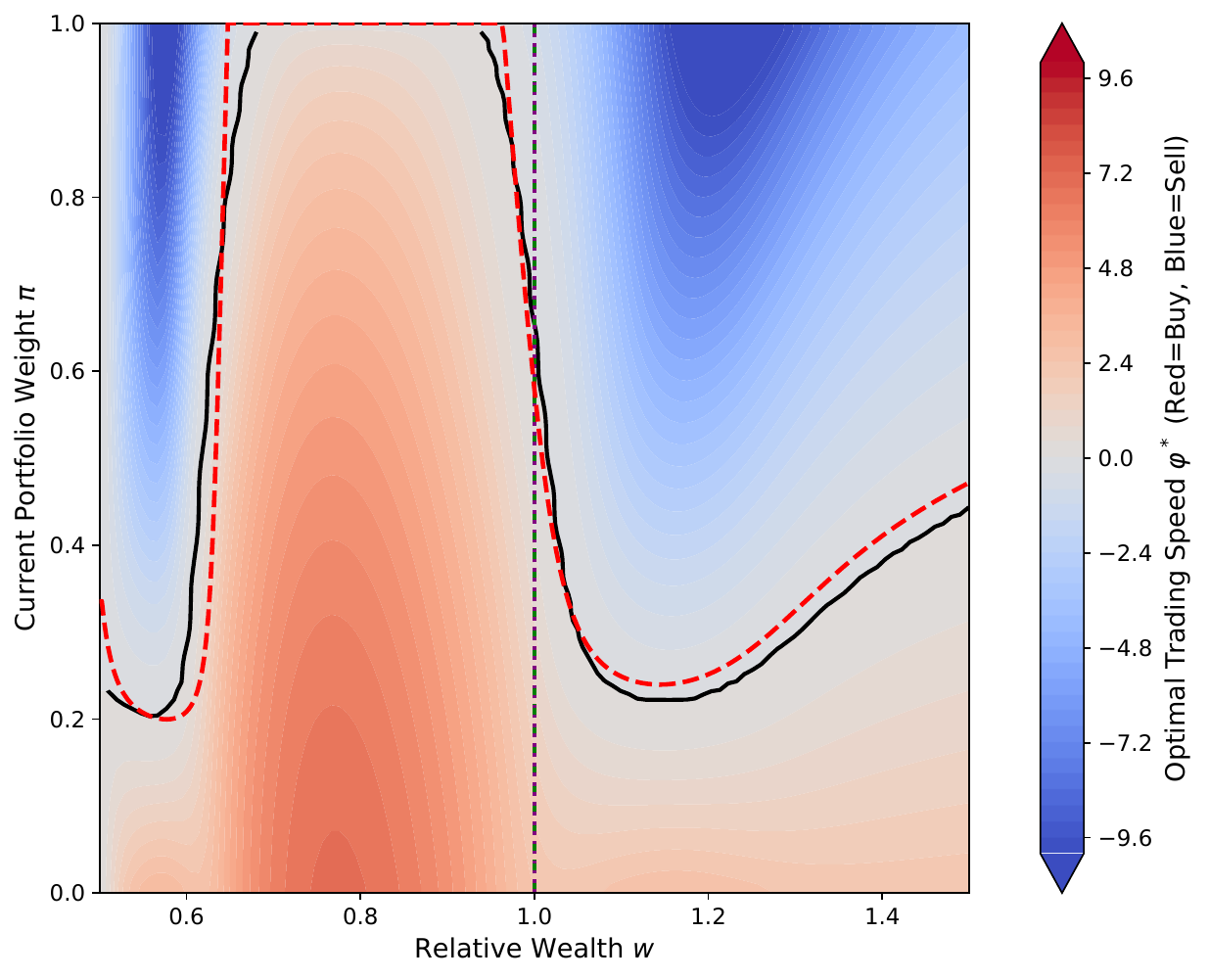}
    \caption{Square-root impact at $t=0$ with $\alpha=0.5$, $\lambda=0.01$, $\mu_B=0.04$, $\sigma_B=0.1$, $\rho=0.5$, $\kappa=1$, and $\iota=1.5$. The panels cover $w\in[0.5,5]$ (left) and $[0.5,1.5]$ (right).}\label{fig:oa_sqrt}
\end{figure}

With $\alpha=0.5$, the cost rate $\lambda|\varphi|^{1.5}W$ matches the quadratic rate at $|\varphi|=1$ and is lower at higher speeds. At $\lambda=0.01$ and $\kappa=1$, $\lambda M^{0.5}=0.05\le1$. Figure~\ref{fig:oa_sqrt} shows sharper transitions but the same four patterns as under quadratic costs. Managers reduce risk near $b$, take more risk at intermediate losses, sell just below $w=1$, and remain underexposed at high wealth.

All inner iterations converged, with maximum residual $1.2\times10^{-9}$. We obtain $h^*\in[0.5987,0.6323]$ (span $0.0336$), $\Pi^*=0.646$, and $\pi^*(5,0)=0.7180$.

\subsection{Degenerate Constant-Mix Benchmark (\texorpdfstring{$\rho=1$}{rho = 1})}\label{sec:oa_constmix}
This example illustrates Proposition~2(a) and Theorem~1(b). A continuously rebalanced benchmark holds one-third in stock and two-thirds in cash. With $\rho=1$, $\sigma_B=\sigma/3=0.1$, and $\mu_B=r+(\mu-r)/3=0.05$, we have $\hpi=1/3$ and $d_{1/3}=-\frac12(0.3)^2(1/3)(2/3)=-0.01$. Assumption~2 fails. We use $\lambda=0.01$, $\alpha=1$, $\kappa=1$, and $\iota=1.5$.

\emph{Boundary treatment.} Bounded speeds cannot maintain $\pi\equiv1/3$. Since $d_{1/3}<0$, the Dirichlet limit~(11) holds along the entire liquidation boundary. A frictionless manager can replicate the benchmark from any $w>b$. The frictionless solver thus uses the right limit $V_{\mathrm{base}}(b+,0)=e^{-\tilde\delta T}(u(b)+b^\beta c_{\mathrm{fric}})\approx1.890$, with $c_{\mathrm{fric}}=3.778964$, distinct from immediate liquidation at $b$. The first interior node gives $V_{\mathrm{base}}(b+\Delta w,0)\approx1.896$.

\begin{figure}[htbp!]
    \centering
    \includegraphics[width=0.33\textwidth]{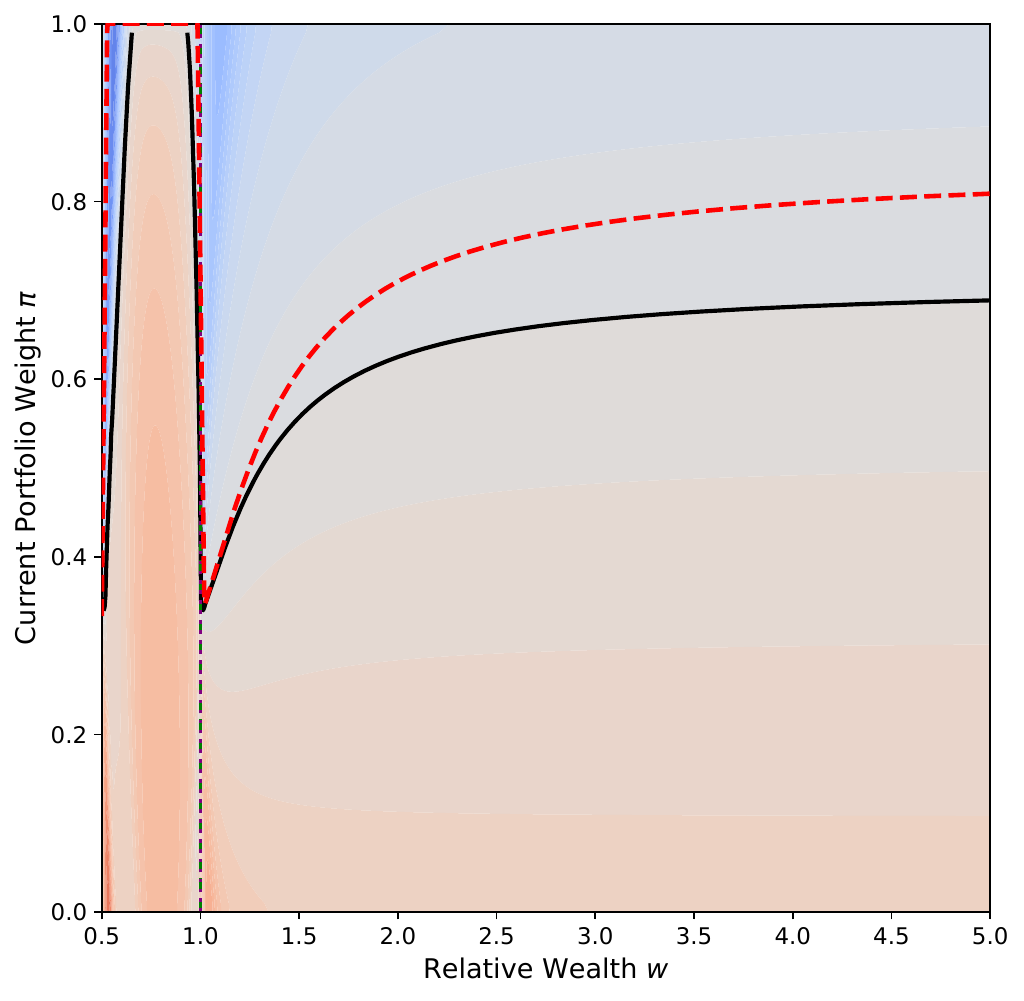}
    \includegraphics[width=0.40\textwidth]{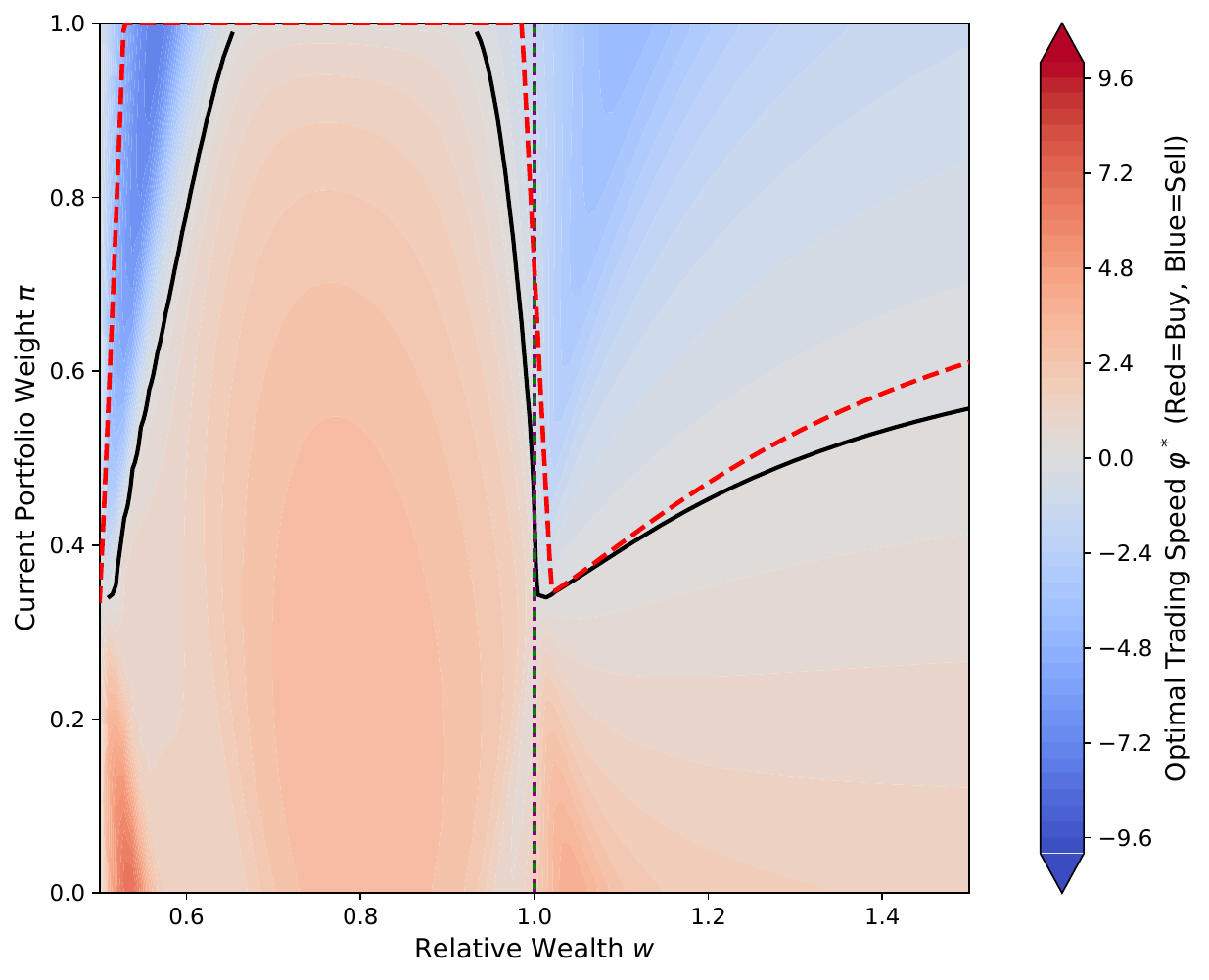}
    \caption{Constant-mix benchmark at $t=0$ with $\hpi=1/3$, $\rho=1$, and $d_{1/3}=-0.01$. The panels cover $w\in[0.5,5]$ (left) and $[0.5,1.5]$ (right).}\label{fig:oa_rho1}
\end{figure}

\emph{Results.} In Figure~\ref{fig:oa_rho1}, managers trade toward $1/3$ from both sides near $b$ and just above $1$. They hedge earlier than the frictionless policy and remain below $\pi_\infty=13/15\approx0.8667$ at high wealth. On the $(1000,100,100)^*$ grid, $h^*\in[2.1887,2.2753]$ (span $0.0866$), $\Pi^*=0.424$, and $\pi^*(5,0)=0.6863$.

Across grids from $(250,25,25)$ to $(1000,100,100)$, the centered profile discrepancy $\delta_c$ falls from $0.0406$ to zero relative to the finest grid, and $\pi^*(5,0)$ ranges from $0.675$ to $0.708$. Monte Carlo estimates agree with $h^*_{\mathrm{PDE}}$ within $0.64\%$ despite the nonmonotone seven-point stencil along $D_{ww}=0$.

\subsection{\texorpdfstring{Exit Contracts and Time-Grid Refinement}{Exit Contracts and Time-Grid Refinement}}\label{sec:oa_zeta}
\emph{Exit contracts.} Table~\ref{tab:oa_zeta_sweep} varies the retention rate $\zeta$ in $g_\zeta(w)=u(b+\zeta(w-b))$ under the stress calibration of Section~4.3 ($\mu_B=0.09$, $\sigma_B=0.1$, $\kappa=1$, $\iota=2.25$). At $T$ a surviving manager strictly prefers resignation when
\[
 h^*(\pi)<-\frac{u(w)-g_\zeta(w)}{(\kappa w)^\beta}.
\]
First-period survival is nonmonotone in $\zeta$. For both cost rates it reaches its lowest reported level at $\zeta=0.85$, rebounds at $0.95$, then falls at full payout. The upper exit interval narrows sharply as $\zeta$ rises from $0.90$ to $0.95$ and $\max h^*$ turns positive. At $\zeta=0.95$ and $w=1.10$, the threshold is $-0.047067$. At $\lambda=0.002$, $\min h^*=0.00022$ and all weights favor continuation. At $\lambda=0.01$, managers with $\pi\in[0,0.131]$ prefer to resign even after a $10\%$ gain.

The rebound persists on the nonuniform grid with $200$ dates clustered quadratically toward $T$. At $\lambda=0.01$ and $\pi_0=0.5$, as $\zeta$ rises from $0.85$ to $0.90$ and $0.95$, early resignation falls from $92.49\%$ to $91.72\%$ and $81.12\%$. Resignation at $T$ falls from $1.32\%$ to $0.47\%$ and $0.00\%$. Survival rises from $6.19\%$ to $7.81\%$ and $18.40\%$, with respective ranges $[5.18,7.41]$, $[6.31,9.70]$, and $[16.86,21.69]$ in percent across the three initial weights.

\begin{table}[htbp!]
\centering\singlespacing
\caption{Exit regions and first-period outcomes by retention rate $\zeta$.}\label{tab:oa_zeta_sweep}
\medskip
\footnotesize
\setlength{\tabcolsep}{2pt}
\begin{tabular*}{\linewidth}{@{\extracolsep{\fill}}ccccccccc@{}}
\toprule
\multicolumn{9}{@{}l}{\textbf{Panel A.} Exit regions at $t=0$ and voluntary exits before $T$}\\
\midrule
$\lambda$ & $\zeta$ & $w_{\mathrm{kink}}$ & Range of $h^*$ & $w_{\mathrm{dist}}$ & $[w_L,w_R]$ & Early & Upper & Lower\\
\midrule
$0.002$ & $0.00$ & $\infty$ & $[-1.082,-1.044]$ & $0.557$ & --- & $28.6\%$ & $0.0\%$ & $28.6\%$ \\
 & $0.70$ & $1.214$ & $[-0.720,-0.649]$ & $0.595$ & $[1.223,3.163]$ & $50.3\%$ & $26.8\%$ & $23.5\%$ \\
 & $0.75$ & $1.167$ & $[-0.615,-0.534]$ & $0.586$ & $[1.175,3.039]$ & $57.2\%$ & $37.7\%$ & $19.5\%$ \\
 & $0.80$ & $1.125$ & $[-0.490,-0.400]$ & $0.576$ & $[1.137,2.934]$ & $64.6\%$ & $49.1\%$ & $15.5\%$ \\
 & $0.85$ & $1.088$ & $[-0.347,-0.252]$ & $0.567$ & $[1.099,2.839]$ & $72.0\%$ & $60.5\%$ & $11.5\%$ \\
 & $0.90$ & $1.056$ & $[-0.189,-0.094]$ & $0.557$ & $[1.061,2.754]$ & $79.3\%$ & $71.0\%$ & $8.2\%$ \\
 & $0.95$ & $1.026$ & $[+0.000,+0.078]$ & $0.510$ & $[1.033,1.156]$ & $81.6\%$ & $81.6\%$ & $0.0\%$ \\
 & $1.00$ & $1.000$ & $[+0.200,+0.238]$ & $0.500$ & $[1.004,1.061]$ & $90.9\%$ & $90.9\%$ & $0.0\%$ \\
\midrule
$0.01$ & $0.00$ & $\infty$ & $[-1.228,-1.148]$ & $0.595$ & --- & $30.2\%$ & $0.0\%$ & $30.2\%$ \\
 & $0.70$ & $1.214$ & $[-0.830,-0.665]$ & $0.662$ & $[1.223,3.724]$ & $53.3\%$ & $29.3\%$ & $24.1\%$ \\
 & $0.75$ & $1.167$ & $[-0.728,-0.542]$ & $0.652$ & $[1.175,3.572]$ & $58.4\%$ & $39.1\%$ & $19.3\%$ \\
 & $0.80$ & $1.125$ & $[-0.607,-0.403]$ & $0.643$ & $[1.128,3.448]$ & $63.7\%$ & $48.4\%$ & $15.3\%$ \\
 & $0.85$ & $1.088$ & $[-0.467,-0.252]$ & $0.633$ & $[1.099,3.334]$ & $69.7\%$ & $58.5\%$ & $11.3\%$ \\
 & $0.90$ & $1.056$ & $[-0.301,-0.094]$ & $0.624$ & $[1.061,3.239]$ & $77.9\%$ & $69.9\%$ & $8.0\%$ \\
 & $0.95$ & $1.026$ & $[-0.076,+0.078]$ & $0.548$ & $[1.033,1.185]$ & $80.7\%$ & $80.7\%$ & $0.0\%$ \\
 & $1.00$ & $1.000$ & $[+0.189,+0.238]$ & $0.500$ & $[1.004,1.071]$ & $91.9\%$ & $91.9\%$ & $0.0\%$ \\
\bottomrule
\end{tabular*}
\par\medskip
\begin{tabular*}{\linewidth}{@{\extracolsep{\fill}}cccccc@{}}
\toprule
\multicolumn{6}{@{}l}{\textbf{Panel B.} First-period outcomes and mean tenure}\\
\midrule
$\lambda$ & $\zeta$ & $\mathbb P(\mathrm{vol}\le T)$ & $\mathbb P(\mathrm{liq})$ & $\mathbb P(\mathrm{surv})$ & $\mathbb E[\tau\wedge\eta\wedge T]$\\
\midrule
$0.002$ & $0.00$ & $40.4\%$ {\scriptsize $[40.2,41.0]$} & $0.00\%$ & $59.6\%$ {\scriptsize $[59.0,59.8]$} & $0.960$ \\
 & $0.70$ & $73.4\%$ {\scriptsize $[71.7,74.5]$} & $0.00\%$ & $26.6\%$ {\scriptsize $[25.5,28.3]$} & $0.823$ \\
 & $0.75$ & $81.9\%$ {\scriptsize $[80.7,83.2]$} & $0.00\%$ & $18.1\%$ {\scriptsize $[16.8,19.3]$} & $0.750$ \\
 & $0.80$ & $88.8\%$ {\scriptsize $[87.8,89.8]$} & $0.00\%$ & $11.2\%$ {\scriptsize $[10.2,12.2]$} & $0.668$ \\
 & $0.85$ & $93.1\%$ {\scriptsize $[92.6,93.8]$} & $0.00\%$ & $\mathbf{6.9\%}$ {\scriptsize $[6.2,7.4]$} & $0.574$ \\
 & $0.90$ & $92.5\%$ {\scriptsize $[91.8,93.3]$} & $0.00\%$ & $7.5\%$ {\scriptsize $[6.7,8.2]$} & $0.462$ \\
 & $0.95$ & $81.6\%$ {\scriptsize $[79.9,81.8]$} & $0.50\%$ & $\mathbf{17.9\%}$ {\scriptsize $[17.7,19.7]$} & $0.331$ \\
 & $1.00$ & $90.9\%$ {\scriptsize $[89.6,92.2]$} & $0.06\%$ & $9.0\%$ {\scriptsize $[7.8,10.3]$} & $0.177$ \\
\midrule
$0.01$ & $0.00$ & $46.1\%$ {\scriptsize $[45.6,48.3]$} & $0.00\%$ & $53.9\%$ {\scriptsize $[51.7,54.4]$} & $0.960$ \\
 & $0.70$ & $81.2\%$ {\scriptsize $[79.6,83.2]$} & $0.00\%$ & $18.8\%$ {\scriptsize $[16.8,20.4]$} & $0.838$ \\
 & $0.75$ & $87.1\%$ {\scriptsize $[85.4,88.1]$} & $0.00\%$ & $12.9\%$ {\scriptsize $[11.9,14.6]$} & $0.777$ \\
 & $0.80$ & $91.0\%$ {\scriptsize $[89.7,92.4]$} & $0.00\%$ & $9.0\%$ {\scriptsize $[7.6,10.3]$} & $0.708$ \\
 & $0.85$ & $93.5\%$ {\scriptsize $[92.0,94.5]$} & $0.00\%$ & $\mathbf{6.5\%}$ {\scriptsize $[5.5,8.0]$} & $0.621$ \\
 & $0.90$ & $92.0\%$ {\scriptsize $[89.8,93.1]$} & $0.00\%$ & $8.0\%$ {\scriptsize $[6.9,10.2]$} & $0.498$ \\
 & $0.95$ & $80.7\%$ {\scriptsize $[76.7,81.9]$} & $0.52\%$ & $\mathbf{18.8\%}$ {\scriptsize $[17.4,23.0]$} & $0.357$ \\
 & $1.00$ & $91.9\%$ {\scriptsize $[89.9,92.6]$} & $0.10\%$ & $8.0\%$ {\scriptsize $[7.3,9.8]$} & $0.169$ \\
\bottomrule
\end{tabular*}
\par\smallskip
\begin{minipage}{\linewidth}\footnotesize
\emph{Notes.} Panel A uses $w\in[0.5,10]$ and all weights. The exit payoff changes slope at $w_{\mathrm{kink}}=b+(1-b)/\zeta$ for $\zeta>0$. The highest distressed exit node is $w_{\mathrm{dist}}$, and $[w_L,w_R]$ spans the upper exit region. Upper and Lower split early resignations by region. Percentages use all simulated paths under $\mathbb P$ from $w_0=1$, $\pi_0=0.5$, on the uniform $100$-date grid. Brackets in Panel B give percentage ranges over $\pi_0\in\{0.2,0.5,0.8\}$. Tenure is in years. All inner iterations converged.
\end{minipage}
\end{table}
\clearpage
\emph{Time-grid refinement.} Under $g\equiv u(b)$, the share of all simulated paths ending in resignation exactly at $T$ falls from $11.82\%$ to $1.18\%$ at $\lambda=0.002$ and from $15.94\%$ to $1.73\%$ at $\lambda=0.01$ (Table~\ref{tab:oa_nt_conv}). The nonuniform $200$-date grid shortens the final interval from about $3.7$ days to $13$ minutes. More resignations occur in the final week, while survival varies by at most $0.3$ percentage points relative to the uniform $100$-date grid. This pattern is consistent with Proposition~4(b).

\begin{table}[htbp!]
\centering\singlespacing
\caption{First-period exits under $g\equiv u(b)$ as the time grid is refined.}\label{tab:oa_nt_conv}
\medskip
\footnotesize
\setlength{\tabcolsep}{2pt}
\begin{tabular*}{\linewidth}{@{\extracolsep{\fill}}llcccccccc@{}}
\toprule
$\lambda$ & Grid & $\Delta t_{\mathrm{last}}$ & Before $T$ & Last wk. & Last mo. & At $T$ & By $T$ & Survival & PDE / MC \\
\midrule
$0.002$ & $N_t=100^*$ & $1.01\times 10^{-2}$ & $28.56\%$ & $2.40\%$ & $12.40\%$ & $11.82\%$ & $40.38\%$ & $59.62\%$ & $-1.0556$ / $-1.0511$ \\
 & $N_t=400$ & $2.51\times 10^{-3}$ & $34.25\%$ & $6.04\%$ & $15.96\%$ & $6.06\%$ & $40.32\%$ & $59.68\%$ & $-1.0524$ / $-1.0485$ \\
 & Nonunif.\ $N_t=200$ & $2.53\times 10^{-5}$ & $39.13\%$ & $10.33\%$ & $21.33\%$ & $\mathbf{1.18\%}$ & $\mathbf{40.31\%}$ & $\mathbf{59.69\%}$ & $-1.0527$ / $-1.0475$ \\
\midrule
$0.01$ & $N_t=100^*$ & $1.01\times 10^{-2}$ & $30.21\%$ & $3.05\%$ & $13.99\%$ & $15.94\%$ & $46.15\%$ & $53.85\%$ & $-1.1707$ / $-1.1648$ \\
 & $N_t=400$ & $2.51\times 10^{-3}$ & $37.86\%$ & $7.55\%$ & $19.26\%$ & $8.59\%$ & $46.45\%$ & $53.55\%$ & $-1.1685$ / $-1.1676$ \\
 & Nonunif.\ $N_t=200$ & $2.53\times 10^{-5}$ & $44.44\%$ & $13.60\%$ & $26.21\%$ & $\mathbf{1.73\%}$ & $\mathbf{46.17\%}$ & $\mathbf{53.83\%}$ & $-1.1688$ / $-1.1654$ \\
\bottomrule
\end{tabular*}
\par\smallskip
\begin{minipage}{\linewidth}\footnotesize
\emph{Notes.} The calibration and simulation protocol match Table~4 of the main paper, with $\pi_0=0.5$. The star marks the baseline grid. The nonuniform $200$-date grid uses $t_k=1-(1-k/199)^2$, $k=0,\ldots,199$. Percentages refer to all paths. The last week and month count resignations strictly before $T$. Forced liquidation is $0.00\%$ throughout. The final column reports $h^*_{\mathrm{PDE}}(0.5)$ and $\widehat J_{\mathrm{MC}}$.
\end{minipage}
\end{table}

\subsection{Validation Diagnostics}\label{sec:oa_val}
\emph{Monte Carlo validation for $g_{0.95}$.}
At $\lambda=0.01$, the reference-grid MC estimates in Table~6 of the main paper are about $6.0$ and $4.9$ standard errors below the PDE values at $\pi_0=0.2$ and $0.5$, respectively.
Above $w_{\mathrm{kink}}$, strict concavity of $g_{0.95}$ causes bilinear interpolation of $V^n$ to fall slightly below the exact obstacle $O^n(w)$ even where $V^n\equiv O^n$.
Checks at PDE dates can miss brief visits to the stopping region.
In Panel~A of Table~\ref{tab:oa_z095}, refining the time grid to $N_t=400$ sharply reduces the gap, and on the kink-aligned $(1084,100,400)$ grid both gaps fall within two standard errors with threshold $10^{-4}$.
Panel~B shows that monitoring the interpolated nonnegative gap $\max\{0,V-O\}\le 10^{-4}$ at every MC substep brings all six gaps across the three grids within two standard errors.

\begin{table}[htbp!]
\centering\singlespacing
\caption{MC--PDE gap $\Delta$ for $g_{0.95}$ ($\lambda=0.01$, $\mu_B=0.09$, $\iota=2.25$; simulation protocol of Appendix~B.2).}\label{tab:oa_z095}
\medskip
\footnotesize
\setlength{\tabcolsep}{2.5pt}
\begin{tabular*}{\linewidth}{@{\extracolsep{\fill}}lcccccc@{}}
\toprule
Grid & $h^*_{\mathrm{PDE}}(0.2)$ & $\Delta(0.2)\pm\mathrm{SE}$ & $h^*_{\mathrm{PDE}}(0.5)$ & $\Delta(0.5)\pm\mathrm{SE}$ & $\mathbb{P}(\mathrm{surv}_{0.5})$ & $\mathbb{E}[\eta\mid\mathrm{vol}{<}T]$ \\
\midrule
\multicolumn{7}{@{}l}{\emph{Panel A: Exit checked at PDE dates, $\mathrm{bilinear}(V^n)-O^n(w)\le 10^{-4}$}} \\
$(1000,100,100)^*$ & $-0.0329$ & $-0.0186\pm 0.0031$ & $+0.0269$ & $-0.0147\pm 0.0030$ & $18.76\%$ & $0.204$ \\
$(1000,100,400)$ & $-0.0319$ & $-0.0082\pm 0.0030$ & $+0.0276$ & $-0.0048\pm 0.0028$ & $16.54\%$ & $0.187$ \\
$(1084,100,400)$ {\scriptsize ($k{=}3$)} & $-0.0318$ & $-0.0039\pm 0.0030$ & $+0.0303$ & $-0.0047\pm 0.0029$ & $17.00\%$ & $0.196$ \\
\midrule
\multicolumn{7}{@{}l}{\emph{Panel B: Nonnegative gap $\max\{0,V-O\}\le 10^{-4}$, checked at every MC substep}} \\
$(1000,100,100)^*$ & $-0.0329$ & $\mathbf{-0.0054\pm 0.0030}$ & $+0.0269$ & $\mathbf{-0.0013\pm 0.0029}$ & $17.01\%$ & $0.192$ \\
$(1000,100,400)$ & $-0.0319$ & $\mathbf{-0.0035\pm 0.0030}$ & $+0.0276$ & $\mathbf{-0.0056\pm 0.0029}$ & $16.81\%$ & $0.188$ \\
$(1084,100,400)$ {\scriptsize ($k{=}3$)} & $-0.0318$ & $\mathbf{-0.0027\pm 0.0030}$ & $+0.0303$ & $\mathbf{-0.0055\pm 0.0028}$ & $16.74\%$ & $0.190$ \\
\bottomrule
\end{tabular*}
\par\smallskip
\begin{minipage}{\linewidth}\footnotesize
\emph{Notes.} Panel~A interpolates $V^n$ before subtracting the exact obstacle at PDE dates.
Panel~B interpolates the nodal gap $\max\{0,V^n-O^n\}$ bilinearly in $(w,\pi)$ and linearly in time and tests it at every MC substep. Bold entries indicate substep monitoring.
\end{minipage}
\end{table}

\emph{Trading-speed cap.} In the baseline runs ($\mu_B=0.04$, $\kappa=1$, $\iota=1.5$), the cap $M=25$ never binds. Elsewhere, as a share of the $9.88\times10^6$ interior nodes before $T$, saturated continuation nodes make up $1.23\%$ and $0.27\%$ in the high-hurdle runs ($\lambda=0.002$ and $0.01$), $2.22\%$ and $1.28\%$ in the exit runs with $g\equiv u(b)$, and $0.14\%$ with $g_{0.95}$. With square-root impact, $0.46\%$ of interior nodes saturate. Between $79\%$ and $100\%$ of these saturated nodes lie in the terminal layer $t_n\ge0.91$. Before $t_n=0.91$, saturated continuation nodes make up at most $0.15\%$ of interior nodes and lie almost entirely within $10^{-3}$ of the exit obstacle.

Re-solving the exit runs with $g\equiv u(b)$ at $M=100$ (still $\lambda M^\alpha\le1$) has negligible effects on initial values and target weights. At $\lambda=0.002$ ($0.01$), $\max|\Delta h^*|=5.79\times10^{-9}$ ($2.93\times10^{-9}$), $\max|\Delta V^0|=4.17\times10^{-5}$ ($9.14\times10^{-6}$), and $\pi^*(1.5,0)=0.30154$ ($0.30958$) to five decimals. Counting all interior nodes, saturation drops to $9{,}456$ ($0.10\%$) and $8{,}750$ ($0.09\%$) nodes, from $219{,}475$ and $126{,}674$ continuation nodes at $M=25$. In these two calibrations, trading speeds near evaluation remain sensitive to $M$.

\end{document}